\documentclass[12pt]{article}
\usepackage{amsmath,amsthm,amssymb,mathtools}
\usepackage{graphicx,framed,cite}
\usepackage[T1]{fontenc}
\usepackage{lmodern}
\usepackage[utf8]{inputenc}
\usepackage{xcolor}
\usepackage[colorlinks=true, linkcolor=blue, urlcolor=blue, citecolor=blue]{hyperref}
\graphicspath{{images/}}

\makeatletter
\newlength{\boxskip}
\newsavebox{\stmtbox}
\renewenvironment{framed}%
 {\par\addvspace{\boxskip}\noindent\begin{lrbox}{\stmtbox}\begin{minipage}{\dimexpr\textwidth-2\FrameSep-2\FrameRule\relax}%
  \setlength{\parindent}{0.4cm}\setlength{\parskip}{0.6ex}}%
 {\end{minipage}\end{lrbox}%
  \setlength{\fboxsep}{\FrameSep}\setlength{\fboxrule}{\FrameRule}\fbox{\usebox{\stmtbox}}\par\addvspace{\boxskip}}
\renewenvironment{proof}[1][\proofname]{\par
  \pushQED{\qed}\normalfont \topsep4\p@\@plus2\p@\@minus1\p@\relax
  \trivlist
  \item[\hskip\labelsep\itshape #1\@addpunct{.}]\ignorespaces
}{\popQED\endtrivlist\@endpefalse}
\DeclareRobustCommand{\qed}{\ifmmode\mathqed\else\leavevmode\unskip\nobreak\hfill\quad\hbox{\qedsymbol}\fi}
\g@addto@macro\normalsize{%
  \abovedisplayskip 7\p@ \@plus2.5\p@ \@minus2\p@
  \belowdisplayskip \abovedisplayskip
  \abovedisplayshortskip 3\p@ \@plus2\p@ \@minus1\p@
  \belowdisplayshortskip 6\p@ \@plus2.5\p@ \@minus2\p@}
\renewcommand\section{\@startsection{section}{1}{\z@}{-3.5ex \@plus -1ex \@minus -.2ex}%
  {2.3ex \@plus.2ex}{\normalfont\Large\bfseries\raggedright\hyphenpenalty\@M}}
\makeatother
\theoremstyle{remark}
\newtheorem{theorem}{Theorem}[section]
\newtheorem{corollary}[theorem]{Corollary}
\newtheorem{lemma}[theorem]{Lemma}
\newtheorem{proposition}[theorem]{Proposition}
\newtheorem{definition}[theorem]{Definition}
\newtheorem{problem}[theorem]{Problem}
\renewcommand{\thetheorem}{\arabic{section}.\arabic{theorem}}
\numberwithin{equation}{section}
\renewcommand{\theequation}{\arabic{section}.\arabic{equation}}
\renewcommand{\cline}{{\mathbb C}}
\newcommand{\nline}{{\mathbb N}}
\newcommand{\rline}{{\mathbb R}}
\newcommand{\dd}{{\rm d}\hbox{\hskip 0.5pt}}
\newcommand{\Lscr}{{\cal L}}
\renewcommand{\Re}{{\rm Re\,}}
\renewcommand{\Im}{{\rm Im\,}}
\newcommand{\e}{{\varepsilon}}
\newcommand{\FORALL}{\qquad\forall\,}
\newcommand{\bbm}[1]{\left[\begin{matrix} #1 \end{matrix}\right]}
\newcommand{\sbm}[1]{\left[\begin{smallmatrix} #1 \end{smallmatrix}\right]}
\newcommand{\ip}[2]{\langle #1,#2\rangle}
\newcommand{\Ran}{\operatorname{Ran}}
\newcommand{\essran}{\operatorname{ess\,ran}}

\newcommand{\Ltwo}{L^2(\Omega)}
\newcommand{\Hone}{H_0^1(\Omega)}
\newcommand{\Htwo}{H^2(\Omega)\cap H_0^1(\Omega)}
\newcommand{\cA}{\mathcal A}
\newcommand{\Dm}{M_{d+ic}}
\newcommand{\M}{\mathsf M}
\newcommand{\Tb}{\mathbb T}
\newcommand{\Cp}[1]{\cline^+_{#1}}
\newcommand{\clCp}[1]{\overline{\cline}{}^+_{#1}}
\newcommand{\ph}{{\rm ph}}

\newtheorem{rem}{Remark}
\newcounter{algo}
\newcommand{\condref}[1]{\hyperlink{cond:#1}{(#1)}}
\newcommand{\pref}[2]{\hyperref[#1]{(#2)}}
\newenvironment{condlist}{\begin{list}{}{\setlength{\labelwidth}{2.6em}\setlength{\leftmargin}{3.2em}\setlength{\labelsep}{0.6em}\setlength{\itemsep}{2pt}\setlength{\parsep}{0pt}}}{\end{list}}
\hypersetup{pdftitle={Output feedback stabilization of Ginzburg-Landau fields coupled to a nondiffusive gain reservoir},pdfauthor={B. P. K. Sistla}}

\begin{document}
\renewcommand{\thefootnote}{\fnsymbol{footnote}}
\makeatletter
\def\blfootnote{\gdef\@thefnmark{}\@footnotetext}
\makeatother

\begin{center}
{\Large \bf Output feedback stabilization of Ginzburg-Landau fields coupled to a nondiffusive gain reservoir}\\[2ex]
Bhargav Pavan Kumar Sistla \vspace{2mm}
\blfootnote{Bhargav Pavan Kumar Sistla (pavan2101995@gmail.com) is with Tel Aviv University, Tel Aviv, Israel.}
\end{center}

\begin{center}
  {\bf Abstract}\vspace{2mm}

\parbox{6in}{{\noindent
This paper studies the output feedback stabilization of stationary states of a Ginzburg-Landau equation. The equation describes a complex field that is amplified by a reservoir without diffusion. The inputs act only on the reservoir, and only the intensity of the field is measured. The problem is not trivial for three reasons. First, without diffusion, each point of the reservoir relaxes at its own rate. So the spectrum of the linearized model contains a whole interval, and finitely many inputs cannot move it. Second, the intensity does not show the phase of the field, so a state can be stabilized only up to a phase shift. Third, the reservoir is not measured and must be estimated. It is proved that no linear compensator of the class studied here makes the linearized model decay faster than the reservoir relaxes. A slower rate can be reached if and only if, apart from the phase shift, the inputs act on every mode that decays too slowly and the intensity shows every such mode of the field. The compensator is constructed explicitly. It combines a copy of the reservoir equation, a finite dimensional observer for the field and a gain that moves only finitely many eigenvalues. This compensator also stabilizes the nonlinear model near the stationary state. A similar necessary and sufficient condition is proved for finitely many detectors. As an example, the method is applied to a polariton condensate, a fluid of light and matter. In simulations, the compensator stabilizes an unstable vortex.
}}
\end{center}

\section{Introduction}\label{sec:intro}
\ \ \ Consider a complex field that obeys a Ginzburg-Landau equation and is amplified by a reservoir. The input, called the pump, fills the reservoir and does not act directly on the field. The output is the intensity of the field, called the image. The stationary states of this system can be unstable. This paper shows when and how they can be stabilized by output feedback, although the reservoir is not measured.

Let $\Omega_\zeta\subset\rline^2$ be a bounded connected domain with $C^2$ boundary. The model is, for a.e.\ $\zeta\in\Omega_\zeta$ and $\tau>0$,
\begin{align}
\Psi_\tau&=(\Lambda+i\Upsilon)\Delta_\zeta\Psi+\tfrac12\big(RN-\gamma\big)\Psi-i\big(V+g_c|\Psi|^2+g_RN\big)\Psi,\label{eq:physicalfield}\\
N_\tau&=\sum_jB_jU_j-\big(\gamma_R+R|\Psi|^2\big)N,\label{eq:physicalreservoir}
\end{align}
with $\Psi(\zeta,\tau)=0$ for $\zeta\in\partial\Omega_\zeta$ and $\tau>0$. Here $\Psi=\Psi(\zeta,\tau)$ is the complex field, $N=N(\zeta,\tau)$ the real reservoir density, $\zeta$ the position and $\tau$ the time. The pump is shaped through real bounded functions $B_j$, $j=1,\dots,m$, with inputs $U_j$, and the output is the image $|\Psi(\zeta,\tau)|^2$. The parameters satisfy $\Lambda,\gamma,\gamma_R,R>0$, $\Upsilon\in\rline$, $g_c\ge0$ and $g_R\in\rline$, and $V$ is a real bounded potential.

In \eqref{eq:physicalfield}, the reservoir amplifies the field through the term $RN$, and $\gamma$ is the loss rate of the intensity. The coefficient $\Upsilon$ describes diffraction, and $\Lambda$ describes energy relaxation or gain dispersion. The terms $V$, $g_c|\Psi|^2$ and $g_RN$ shift the frequency. The reservoir empties at the rate $\gamma_R$ by relaxation and at the rate $R|\Psi|^2$ by amplifying the field.

The goal is to stabilize a nonzero stationary state of \eqref{eq:physicalfield}--\eqref{eq:physicalreservoir} up to a phase shift. The feedback is designed for the linearized model, see Section~\ref{sec:model}. Three properties make this problem difficult. First, the reservoir does not diffuse, so each of its points relaxes at its own rate. Therefore the spectrum of the linearized model contains a whole interval, the essential spectrum. Finitely many inputs cannot move this interval, so it limits the decay rate. Second, the image does not change when the field is multiplied by a constant phase factor. So a phase shift can be neither seen nor corrected. Third, the pump acts only through the reservoir, which is not measured and must be estimated.

The main example is an exciton polariton condensate, a fluid of light and matter in a semiconductor. Its model in \cite{WoutersCarusotto}, with linear gain and the energy relaxation of \cite{Estrecho}, is \eqref{eq:physicalfield}--\eqref{eq:physicalreservoir}. The pump is laser light, $N$ is the density of excitons, and a camera records the image. For broad area semiconductor lasers, $N$ is the density of carriers, whose diffusion is neglected here, see \cite{MarcianteAgrawal}. Camera feedback through a shaped pump is demonstrated for polariton lattices in \cite{Topfer}, at update rates far below $\gamma_R$. Shaped pumps create polariton vortices, see \cite{Dall}.

The three properties above distinguish the problem from earlier work. For Schr\"odinger and Ginzburg-Landau equations, boundary control is developed in \cite{KrsticGuoSmyshlyaev} and \cite{AamoSmyshlyaevKrstic}, and sensor placement in \cite{ChenRowley}. There the spectrum is discrete and the field itself is measured. The feedback for Ginzburg-Landau spiral waves in \cite{SchneiderdeWolffDai} also uses the complex field. The monodomain equations, like the model here, couple a partial differential equation to an ordinary differential equation at each point. Riccati feedback and compensators for them are developed in \cite{BreitenKunisch2014} and \cite{BreitenKunisch2017}. Such an ordinary differential equation can limit the decay rate, see \cite{ChowdhuryDuttaMajumdar}. In \cite{SistlaIMA}, whose strategy is used here, the limit is a single accumulation point of the spectrum. Here it is a whole interval, and the images do not show the phase.

Finite dimensional compensators for distributed systems are designed for finitely many modes, see \cite{Curtain1984}, \cite{KatzFridman} and \cite{LhachemiPrieur}. The input also acts on the remaining stable modes, and \cite{GruneMeurer} accounts for this with a small gain approach. Such a system can be stabilized if and only if its finite dimensional unstable part can, see \cite[Corollary~6.2]{Triggiani} and \cite[Theorem~5.2.6]{CurtainZwart}, and the gain and the observer can be designed separately, see \cite[Section~5.3]{CurtainZwart}. These results give no limit on the decay rate. The limit in \cite[Proposition~5.1]{Triggiani} is for compact static feedback, and compact perturbations cannot stabilize the semigroups of \cite{Triggiani1989} uniformly. The limit in this paper holds for compensators of any order, even if the whole field is measured.

Finite dimensional feedback for parabolic equations is built in \cite{BadraTakahashi}, and feedback gains with a prescribed decay rate are built from Gramians in \cite{Komornik}. The gain in this paper is of this type, as in \cite{Armstrong} for matrices. It needs only finitely many eigenvectors or generalized eigenvectors of the adjoint operator and a matrix Lyapunov equation.

Time is scaled so that the reservoir relaxes at the rate $1$. For $0<\omega<1$, the aim is a compensator with which every solution of the linearized closed loop converges to a pure phase shift at a rate above $\omega$. The contributions are the following.
\begin{enumerate}
\item \emph{Limit on the decay rate.} If the pump consists of finitely many spots, or if only the field is measured, then no linear compensator with bounded couplings makes the closed loop decay faster than the reservoir relaxes, see Corollary~\ref{cor:limit}. It cannot change how the single points of the reservoir relax. A distributed pump with a reservoir sensor can, see Theorem~\ref{thm:limit}.
\item \emph{Rates that can be reached.} For $\omega<1$, a compensator with a rate above $\omega$ exists if and only if two conditions hold, see Theorems~\ref{thm:stabilizability} and \ref{thm:sep}. A mode is slow if it does not decay faster than at the rate $\omega$. First, the pump acts on every slow mode. Second, the image shows every slow mode of the field except the phase shift. With diffraction, the second condition holds under a simple condition on the stationary field, see Proposition~\ref{prop:C2}. Without diffraction it can fail.
\item \emph{Observer for the reservoir.} Besides the reservoir density, the reservoir equation contains only the measured image and the known pump. So a copy of this equation is an observer for the reservoir, as for systems linear up to output injection, see \cite{KrenerIsidori}. Its error decays at the rate $1$ for every input, also in the nonlinear model. For the linearized model, no linear observer with bounded couplings that measures only the field is faster, see Theorem~\ref{thm:replica}.
\item \emph{Design of the compensator.} The gain is given by an explicit formula and moves only the finitely many slow eigenvalues. Among all inputs that make the slow modes decay at a prescribed rate, it uses the least weighted input energy, see Theorem~\ref{thm:mirror}. An observer for the field is built in the same way, and the gain and the observer can be designed separately, see Theorem~\ref{thm:sep}. The observer is then reduced to finite order, and a small gain condition shows whether a given order is large enough, see Theorem~\ref{thm:fd}. The compensator also works for the nonlinear model near the stationary state, see Theorem~\ref{thm:nl}, by the principle of linearized stability of \cite{PrussSimonettZacher}.
\item \emph{Photodetectors.} If finitely many photodetectors replace the camera, a finite dimensional compensator exists if and only if the pump acts on every slow mode and the detectors see all of them, see Theorem~\ref{thm:detect}.
\item \emph{Example.} The method is applied to a polariton condensate. Computations on three grids check the hypotheses for the discrete models, and in simulations the compensator stabilizes an unstable vortex, see Section~\ref{sec:num}.
\end{enumerate}

\noindent\textbf{Notations and definitions}. For $\omega\in\rline$, let $\Cp{\omega}=\{\lambda\in\cline\,|\,\Re\lambda>\omega\}$, with closure $\clCp{\omega}$, and let $\nline$ be the set of positive integers. Function spaces are complex valued unless stated otherwise. Product spaces carry the sum of the component inner products. For operators and matrices, $\|\cdot\|$ is the induced operator norm. For a bounded measurable function $f$, $\essran(f)$ is its essential range. On the complexification of a real Hilbert space, an element is real if complex conjugation fixes it, a subspace is real if conjugation leaves it invariant, and an operator $A$ is real if conjugation leaves $D(A)$ invariant and commutes with $A$.

Let $\Lscr(E,F)$ be the space of bounded linear operators from $E$ to $F$ and $\Lscr(E)=\Lscr(E,E)$. For a closed operator $A$ on $E$, $\sigma(A)$ and $\rho(A)$ are its spectrum and resolvent set, and $D(A)$ carries the graph norm $(\|x\|_E^2+\|Ax\|_E^2)^{1/2}$. The operator $A$ is Fredholm if $\Ran(A)$ is closed and $\ker(A)$ and $E/\Ran(A)$ are finite dimensional. Its index is then $\dim\ker(A)-\dim(E/\Ran(A))$. The essential spectrum is $\sigma_{\rm ess}(A)=\{\lambda\in\cline\,|\,\lambda I-A\text{ is not Fredholm}\}$.

Let $\lambda$ be isolated in $\sigma(A)$ and $0<r<\operatorname{dist}(\lambda,\sigma(A)\setminus\{\lambda\})$. The Riesz projection of $A$ at $\lambda$ is $\Pi_\lambda=\frac1{2\pi i}\oint_{|z-\lambda|=r}(zI-A)^{-1}\,\dd z$, which is nonzero by \cite[Chapter~III, Theorem~6.17]{Kato}. If it has finite rank, then $\lambda$ is an eigenvalue of algebraic multiplicity $\dim\Ran(\Pi_\lambda)$, and $\Ran(\Pi_\lambda)=\bigcup_{k\in\nline}\ker((\lambda I-A)^k)$, see \cite[Chapter~III, Section~6.5]{Kato}.

Let $A$ generate a strongly continuous semigroup $e^{At}$ on a Hilbert space $E$ and let $f\in L^2_{\rm loc}([0,\infty),E)$. The mild solution of $\dot x=Ax+f$ is $x(t)=e^{At}x(0)+\int_0^te^{A(t-s)}f(s)\,\dd s$. By \cite[Remark~4.2.6]{TucsnakWeiss} with control operator $I$, $\ip{x(t)}{x^*}_E$ is locally absolutely continuous for $x^*\in D(A^*)$, and for a.e.\ $t>0$
\begin{equation}\label{eq:weak}
\tfrac{\dd}{\dd t}\ip{x(t)}{x^*}_E=\ip{x(t)}{A^*x^*}_E+\ip{f(t)}{x^*}_E.
\end{equation}

\section{Normalized model, linearization and problem statement}\label{sec:model}
\subsection{Normalized model and stationary states}\label{sec:normalized}
\ \ \ Fix a length $L>0$ and let $\xi=\zeta/L$, $t=\gamma_R\tau$ and $\Omega=L^{-1}\Omega_\zeta$, which is again bounded and connected with $C^2$ boundary. For a function $f$ of $(\xi,t)$ let $f(t)=f(\cdot,t)$. The inner product on $L^2(\Omega)$ and $L^2(\Omega)^2$ is $\ip{f}{g}=\int_\Omega\overline g^\top f\,\dd\xi$ with norm $\|\cdot\|$, where $\top$ denotes transpose. The normalized field and reservoir density are
\begin{align}
\psi(\xi,t)&=\sqrt{R/\gamma_R}\,\Psi(L\xi,t/\gamma_R),\label{eq:scaling}\\
n(\xi,t)&=(R/\gamma)\,N(L\xi,t/\gamma_R)\label{eq:scalingn}
\end{align}
for $\xi\in\Omega$ and $t\ge0$, and the normalized constants, potential, pump shapes and inputs are
\begin{equation*}
\begin{gathered}
d=\frac{\Lambda}{\gamma_RL^2},\ \ c=\frac{\Upsilon}{\gamma_RL^2},\ \ \kappa=\frac{\gamma}{\gamma_R},\ \ \alpha_c=\frac{g_c}{R},\ \ \alpha_R=\frac{g_R\gamma}{R\gamma_R},\\
W(\xi)=\frac{V(L\xi)}{\gamma_R},\ \ \ b_j(\xi)=\frac{R\,B_j(L\xi)}{\gamma\gamma_R},\ \ \ u_j(t)=U_j\Big(\frac{t}{\gamma_R}\Big)
\end{gathered}
\end{equation*}
for $\xi\in\Omega$, $t\ge0$ and $1\le j\le m$. Thus $d,\kappa>0$, $\alpha_c\ge0$, $c,\alpha_R\in\rline$, and $W,b_1,\ldots,b_m\in L^\infty(\Omega)$ are real. Substituting \eqref{eq:scaling} and \eqref{eq:scalingn} into \eqref{eq:physicalfield}--\eqref{eq:physicalreservoir}, with $\Delta_\zeta=L^{-2}\Delta$ and $\partial_\tau=\gamma_R\partial_t$, gives the normalized model: for $\xi\in\Omega$ and $t>0$,
\begin{align}
\psi_t&=(d+ic)\Delta\psi+\tfrac\kappa2(n-1)\psi-i\big(W+\alpha_c|\psi|^2+\alpha_Rn\big)\psi,\label{eq:psi}\\
n_t&=\sum_{j=1}^mb_ju_j-\big(1+|\psi|^2\big)n,\label{eq:n}
\end{align}
with the boundary condition
\begin{equation}\label{eq:bc}
\psi(\cdot,t)=0\ \ \text{on }\partial\Omega\FORALL t>0,
\end{equation}
and the measured camera image
\begin{equation}\label{eq:image}
\mathcal I(\xi,t)=|\psi(\xi,t)|^2\quad\text{for a.e.\ }\xi\in\Omega,\ t>0.
\end{equation}

A related polariton model is well posed in one space dimension, see \cite{AntonelliPolariton}. For the planar model, let $u\in L^2_{\rm loc}([0,\infty),\rline^m)$, $\psi(0)\in\Hone$ and let $n(0)\in L^\infty(\Omega)$ be real. Then Proposition~\ref{prop:wp} in the Appendix gives a unique global solution. It satisfies $\psi(t)\in\Hone$ and $n(t)\in L^\infty(\Omega)$.

A stationary state is a quadruple $(u_*,\mu,\phi,n_*)$ with $u_*\in\rline^m$, $P_*=\sum_jb_ju_{*,j}\ge0$ a.e.\ in $\Omega$, $\mu\in\rline$, $\phi\in\Htwo$, $\phi\neq0$, and $n_*=P_*/a$ with $a=1+|\phi|^2$, such that
\begin{equation}\label{eq:ss1}
(d+ic)\Delta\phi+\tfrac\kappa2(n_*-1)\phi+i\big(\mu-W-\alpha_c|\phi|^2-\alpha_Rn_*\big)\phi=0.
\end{equation}
\begin{framed}
\begin{lemma}\label{lem:ss}
For a stationary state, $0\le n_*\le P_*$, $a\in C(\overline\Omega)$, $a|_{\partial\Omega}=1$ and $\essran(a)=[1,a_{\max}]$, $a_{\max}=1+\|\phi\|_{L^\infty}^2>1$.
\end{lemma}
\end{framed}
\begin{proof}
By Lemma~\ref{lem:lin}\pref{lem:lin}{iv} and \cite[Theorem~9.17]{Brezis}, $a\in C(\overline\Omega)$ and $a=1$ on $\partial\Omega$, which is not empty. As $\overline\Omega$ is compact and connected and $a\ge1$, $a(\overline\Omega)=[1,a_{\max}]$, and $a_{\max}>1$ as $\phi\neq0$. Since $a$ is continuous and nonempty open sets have positive measure, $\essran(a)=a(\overline\Omega)$. Finally $a\ge1$ and $P_*\ge0$ give $0\le n_*\le P_*$. This proves the lemma.
\end{proof}

For a stationary state, $\psi(t)=e^{-i\mu t}\phi$ and $n(t)=n_*$ solve \eqref{eq:psi}--\eqref{eq:bc} with $u\equiv u_*$, since $P_*=an_*$ and \eqref{eq:psi} reduces to \eqref{eq:ss1}. The following is assumed throughout the paper.
\begin{condlist}
\item[{\raisebox{2\baselineskip}[0pt][0pt]{\hypertarget{cond:H1}{}}(H1)}] A stationary state $(u_*,\mu,\phi,n_*)$ exists and is fixed.
\end{condlist}
Stationary states exist, for example, for one uniform pump. Let $m=1$, $b_1=1$ and $W=0$. Let $\lambda_1>0$ be the smallest eigenvalue of $-\Delta$ with Dirichlet conditions, let $\mathsf e_1$ be a real eigenfunction for $\lambda_1$ with $\|\mathsf e_1\|=1$, and let $u_0=1+2d\lambda_1/\kappa$ and $\mu_0=c\lambda_1+\alpha_Ru_0$. Then for every small $s>0$ there is a stationary state with $\phi=s(\mathsf e_1+z)$, where $z\in\Htwo$ and $\ip{z}{\mathsf e_1}=0$. As $s\to0$, $u_*\to u_0$, $\mu\to\mu_0$ and $z\to0$ in $H^2(\Omega)$.

To prove this, $\phi=s(\mathsf e_1+z)$ and $n_*=u_*/(1+|\phi|^2)$ are inserted into \eqref{eq:ss1}, and the equation is divided by $s$. This gives $\Xi(s,u_*,\mu,z)=0$ with
\[
\Xi(s,u_*,\mu,z)=(d+ic)\Delta(\mathsf e_1+z)+\Big[\tfrac\kappa2(n_*-1)+i\big(\mu-\alpha_c|\phi|^2-\alpha_Rn_*\big)\Big](\mathsf e_1+z).
\]
Let $\mathsf Z$ be the space of all $z\in\Htwo$ with $\ip{z}{\mathsf e_1}=0$. As $H^2(\Omega)\subset C(\overline\Omega)$, $\Xi$ is a $C^1$ map from $\rline^3\times\mathsf Z$ to $\Ltwo$, both regarded as real spaces. At $(0,u_0,\mu_0,0)$, $\phi=0$ and $n_*=u_0$, so
\[
\Xi(0,u_0,\mu_0,0)=\Big[-(d+ic)\lambda_1+\tfrac\kappa2(u_0-1)+i(\mu_0-\alpha_Ru_0)\Big]\mathsf e_1=0.
\]
The derivative of $\Xi$ in $(u_*,\mu,z)$ at this point maps $(u',\mu',z')$ to
\[
\Big[\big(\tfrac\kappa2-i\alpha_R\big)u'+i\mu'\Big]\mathsf e_1+(d+ic)(\Delta+\lambda_1)z'.
\]
As $\kappa>0$, the bracket takes every complex value for exactly one real pair $(u',\mu')$. As $\Omega$ is connected, $\lambda_1$ is a simple eigenvalue. So $\Delta+\lambda_1$ maps $\mathsf Z$ one to one onto the orthogonal complement of $\mathsf e_1$ in $\Ltwo$. Hence the derivative is an isomorphism, and the implicit function theorem gives $u_*$, $\mu$ and $z$ as $C^1$ functions of small $s$. As $u_0>1$, the pump $P_*=u_*$ is positive for small $s$. This proves the claim. For other pumps and potentials \condref{H1} is an assumption. In Section~\ref{sec:num} it is checked numerically for the discrete models.
\subsection{Linearization and the abstract control system}\label{sec:lin}
\ \ \ Now \eqref{eq:psi}--\eqref{eq:n} are linearized at the stationary state of \condref{H1}. Let $\psi=e^{-i\mu t}(\phi+\eta)$, $n=n_*+\rho$ and $u=u_*+v$. Here $\eta$ and $\rho$ are the deviations of the field and of the reservoir in the frame that rotates at the frequency $\mu$, and $v$ is the pump modulation. Then $\psi_t=e^{-i\mu t}(\eta_t-i\mu(\phi+\eta))$, $\sum_jb_ju_j=P_*+\sum_jb_jv_j$, $|\phi+\eta|^2=|\phi|^2+2\Re(\overline\phi\eta)+|\eta|^2$ and $2\Re(\overline\phi\eta)\phi=|\phi|^2\eta+\phi^2\overline\eta$. This is inserted into the equations, and each product is expanded. The gain term is
\[
\tfrac\kappa2(n-1)(\phi+\eta)=\tfrac\kappa2(n_*-1)(\phi+\eta)+\tfrac\kappa2\phi\rho+\tfrac\kappa2\rho\eta.
\]
The cubic term is
\[
|\phi+\eta|^2(\phi+\eta)=|\phi|^2\phi+2|\phi|^2\eta+\phi^2\overline\eta+2\Re(\overline\phi\eta)\eta+|\eta|^2\phi+|\eta|^2\eta.
\]
The term with $\alpha_R$ is
\[
n(\phi+\eta)=n_*(\phi+\eta)+\phi\rho+\rho\eta,
\]
and the loss term of the reservoir is
\[
\big(1+|\phi+\eta|^2\big)n=an_*+a\rho+2n_*\Re(\overline\phi\eta)+2\Re(\overline\phi\eta)\rho+|\eta|^2(n_*+\rho).
\]
Multiplying \eqref{eq:psi} by $e^{i\mu t}$, subtracting \eqref{eq:ss1} and using $P_*=an_*$ in \eqref{eq:n} gives
\begin{align*}
\eta_t&=(d+ic)\Delta\eta+q\eta-i\alpha_c\phi^2\overline\eta+\big(\tfrac\kappa2-i\alpha_R\big)\phi\rho+\mathcal R_\eta,\\
\rho_t&=-a\rho-2n_*\Re(\overline\phi\eta)+\sum_jb_jv_j+\mathcal R_\rho,
\end{align*}
where $q=\tfrac\kappa2(n_*-1)+i\big(\mu-W-2\alpha_c|\phi|^2-\alpha_Rn_*\big)$ and $\mathcal R_\eta$, $\mathcal R_\rho$ collect the terms of order two and three in $(\eta,\rho)$, that is,
\begin{align*}
\mathcal R_\eta&=\big(\tfrac\kappa2-i\alpha_R\big)\rho\eta-i\alpha_c\big(2\Re(\overline\phi\eta)\eta+|\eta|^2\phi+|\eta|^2\eta\big),\\
\mathcal R_\rho&=-2\Re(\overline\phi\eta)\rho-|\eta|^2(n_*+\rho).
\end{align*}
These terms are dropped here and treated in Section~\ref{sec:nl}.

The remaining equations contain $\overline\eta$ and $\Re(\overline\phi\eta)$, so they are linear over $\rline$ but not over $\cline$. Therefore a complex number or function is identified with the pair of its real and imaginary parts, and the symbols are kept. Then $\Re(\overline zw)=z^\top w$, and multiplication by $z$ is the matrix $M_z=\sbm{\Re z&-\Im z\\ \Im z&\Re z}$. For a bounded measurable $f$, $M_f$ is multiplication by the matrix $M_{f(\xi)}$, which is $f(\xi)I$ for real $f$, and $\|f\|_{L^\infty}$ is the essential supremum of $|f|$. Products such as $\phi^2$, $|\phi|^2$ and $i\phi$ are still taken in $\cline$. Let $\beta=M_{\kappa/2-i\alpha_R}\phi$ and
\begin{equation*}
Q=M_q+\alpha_c\bbm{\Im(\phi^2)&-\Re(\phi^2)\\-\Re(\phi^2)&-\Im(\phi^2)}.
\end{equation*}
For $\eta=\eta_1+i\eta_2$,
\[
-i\phi^2\overline\eta=\Im(\phi^2)\eta_1-\Re(\phi^2)\eta_2-i(\Re(\phi^2)\eta_1+\Im(\phi^2)\eta_2).
\]
So the pairs of $(d+ic)\Delta\eta$, $q\eta-i\alpha_c\phi^2\overline\eta$ and $(\frac\kappa2-i\alpha_R)\phi\rho$ are $\Dm\Delta\eta$, $Q\eta$ and $\beta\rho$, where
\[
\Dm\Delta\eta=\bbm{d\Delta\eta_1-c\Delta\eta_2\\c\Delta\eta_1+d\Delta\eta_2}.
\]
By Lemma~\ref{lem:ss} and Lemma~\ref{lem:lin}\pref{lem:lin}{iv}, $Q$, $\beta$, $a$ and $n_*\phi$ are real valued and bounded. With $b=(b_1,\ldots,b_m)^\top$, the linearized equations are
\begin{align}
\eta_t&=\Dm\Delta\eta+Q\eta+\beta\rho,\label{eq:lin1}\\
\rho_t&=-a\rho-2n_*\phi^\top\eta+b^\top v\label{eq:lin2}
\end{align}
for $\xi\in\Omega$ and $t>0$, with $\eta(\cdot,t)=0$ on $\partial\Omega$.

Since $|e^{-i\mu t}|=1$, the image \eqref{eq:image} is $\mathcal I=|\phi+\eta|^2$, so for a.e.\ $\xi\in\Omega$ and all $t>0$
\begin{equation}\label{eq:imageexp}
\mathcal I(\xi,t)-|\phi(\xi)|^2=2\phi(\xi)^\top\eta(\xi,t)+|\eta(\xi,t)|^2.
\end{equation}
As $|\phi|^2$ is known, the camera gives $\mathcal I-|\phi|^2$. Its linear part is the linearized output $y=2\phi^\top\eta$, which the linear system uses. Section~\ref{sec:nl} treats the term $|\eta|^2$.

A physical state $x=\sbm{\eta\\ \rho}$, also written $(\eta,\rho)$, has the real components $\Re\eta$, $\Im\eta$ and $\rho$ and lies in the real Hilbert space $X_\rline=L^2(\Omega;\rline)^2\times L^2(\Omega;\rline)$. The spectral analysis uses its complexification $X=X_\rline+iX_\rline=\Ltwo^2\times\Ltwo$. On $X$, the scalar $i$ multiplies all three components. It must not be confused with the multiplication of the field by $i$, which is the real matrix $M_i$. On $X$, \eqref{eq:lin1}--\eqref{eq:lin2} and $y$ form the abstract control system
\begin{equation}\label{eq:abs}
\dot x(t)=\cA x(t)+\mathcal Bv(t),\quad y(t)=\mathcal C_Ix(t)\quad\text{for a.e.\ }t>0.
\end{equation}
Here the state operator $\cA$ is
\begin{equation}\label{eq:A}\cA=\bbm{A_F&M_\beta\\-M_{n_*}\mathcal C_F&-M_a},\ D(\cA)=D(A_F)\times\Ltwo,\end{equation}
where $A_F=\Dm\Delta+Q$ with $D(A_F)=(\Htwo)^2$, $M_\beta:\rho\mapsto\beta\rho$ maps $\Ltwo$ to $\Ltwo^2$ and $\mathcal C_F\in\Lscr(\Ltwo^2,\Ltwo)$ is $\mathcal C_F\eta=2\phi^\top\eta$. Then $\|\mathcal C_F\|\le2\|\phi\|_{L^\infty}$ and, as the pair $\phi$ is real, $\mathcal C_F^*w=2w\phi$ for $w\in\Ltwo$. The control operator $\mathcal B\in\Lscr(\cline^m,X)$ and the output operator $\mathcal C_I\in\Lscr(X,\Ltwo)$ are
\begin{equation}\label{eq:BC}\mathcal Bv=\bbm{0\\ b^\top v},\qquad \mathcal C_I\bbm{\eta\\ \rho}=\mathcal C_F\eta\end{equation}
for $v\in\cline^m$ and $\sbm{\eta\\ \rho}\in X$, and $\cA$, $\mathcal B$ and $\mathcal C_I$ are real.
By Theorem~\ref{thm:semigroup} below, $\cA$ generates an analytic semigroup $\Tb$ on $X$. For $v\in L^2_{\rm loc}([0,\infty),\cline^m)$ and $x^0\in X$, the mild solution of \eqref{eq:abs} is $x(t)=\Tb(t)x^0+\int_0^t\Tb(t-s)\mathcal Bv(s)\,\dd s$. It satisfies \eqref{eq:weak} with $A=\cA$ and $f=\mathcal Bv$, and $y=\mathcal C_Ix\in C([0,\infty),\Ltwo)$.

\subsection{Problem statement}\label{sec:problem}
\ \ \ A compensator for \eqref{eq:abs} is a system
\begin{equation}\label{eq:gencomp}
\dot x_c=Fx_c+Gy,\qquad v=Hx_c+H_0y,
\end{equation}
on the complexification $X_c$ of a real Hilbert space of any dimension, where $F$ generates a strongly continuous semigroup on $X_c$, $G\in\Lscr(\Ltwo,X_c)$, $H\in\Lscr(X_c,\cline^m)$ and $H_0\in\Lscr(\Ltwo,\cline^m)$, and $F$, $G$, $H$ and $H_0$ are real. The closed loop generator on $X\times X_c$ is
\begin{equation}\label{eq:genAcl}
\cA_{cl}=\bbm{\cA+\mathcal BH_0\mathcal C_I&\mathcal BH\\G\mathcal C_I&F},
\end{equation}
with $D(\cA_{cl})=D(\cA)\times D(F)$. As a bounded perturbation of $\operatorname{diag}(\cA,F)$, $\cA_{cl}$ generates a strongly continuous semigroup $\Tb_{cl}$ by \cite[Chapter~III, Theorem~1.3]{EngelNagel}, and $\Tb_{cl}(t)\sbm{x(0)\\ x_c(0)}$ is the closed loop solution.

Equations \eqref{eq:psi}--\eqref{eq:image} are invariant under $\psi\mapsto e^{i\theta}\psi$ for ${\theta\in\rline}$. So every $(u_*,\mu,e^{i\theta}\phi,n_*)$ is a stationary state with the same image. The derivative of $e^{i\theta}\phi$ at $\theta=0$ is $i\phi$, which is the pair $M_i\phi$. Let
\begin{equation}\label{eq:phase}
\phi_\ph=M_i\phi,\qquad x_\ph=\bbm{\phi_\ph\\ 0}.
\end{equation}
\begin{framed}
\begin{lemma}\label{lem:phase}
The vector $x_\ph$ in \eqref{eq:phase} is a nonzero element of $D(\cA)$ with $\cA x_\ph=0$ and $\mathcal C_Ix_\ph=0$.
\end{lemma}
\end{framed}
\begin{proof}
Since $\phi\in\Htwo$ and $\phi\neq0$, $x_\ph$ is a nonzero element of $D(\cA)$. By \eqref{eq:A}, the first row of $\cA x_\ph$ is $A_F\phi_\ph$. As in \eqref{eq:lin1}, it is the pair of $(d+ic)\Delta(i\phi)+q\,i\phi-i\alpha_c\phi^2\,\overline{i\phi}$. By \eqref{eq:ss1} and the definition of $q$, $(d+ic)\Delta\phi+q\phi=-i\alpha_c|\phi|^2\phi$, so the first two terms add up to
\[
(d+ic)\Delta(i\phi)+q\,i\phi=i\big((d+ic)\Delta\phi+q\phi\big)=\alpha_c|\phi|^2\phi.
\]
Since $\phi^2\,\overline{i\phi}=-i|\phi|^2\phi$, the last term is $-\alpha_c|\phi|^2\phi$, and the sum is $0$. Finally
\[
\phi^\top\phi_\ph=\Re(\overline\phi\,i\phi)=0.
\]
So the second row $-M_{n_*}\mathcal C_F\phi_\ph$ of $\cA x_\ph$ and $\mathcal C_Ix_\ph=2\phi^\top\phi_\ph$ vanish. This proves the lemma.
\end{proof}

By Lemma~\ref{lem:phase} and \eqref{eq:genAcl}, $\sbm{x_\ph\\0}$ is a constant closed loop solution with output $y=0$ for every compensator. So $x(t)$ cannot tend to zero for all initial states. The aim is that $x(t)$ converges to a multiple of $x_\ph$, and $x_c(t)$ to some limit.
\begin{framed}
\begin{problem}\label{prob:stab}
Given $\omega\in(0,1)$, find a compensator \eqref{eq:gencomp} such that, for some $\mathsf M>0$ and $\e>0$, for every closed loop solution there exist $\theta_\infty\in\cline$ and $x_{c,\infty}\in X_c$ with, for all $t\ge0$,
\begin{equation}\label{eq:goal}
\|x(t)-\theta_\infty x_\ph\|_X+\|x_c(t)-x_{c,\infty}\|_{X_c}\le \mathsf Me^{-(\omega+\e)t}\big(\|x(0)\|_X+\|x_c(0)\|_{X_c}\big).
\end{equation}
\end{problem}
\end{framed}

Condition \eqref{eq:goal} expresses linearized orbital stability with asymptotic phase. By Corollary~\ref{cor:limit} it cannot hold for $\omega\ge1$. With $\mathsf Jz=\overline z$, $\mathsf J\Tb_{cl}(t)\mathsf J$ is a semigroup with the generator $\mathsf J\cA_{cl}\mathsf J=\cA_{cl}$, so $\Tb_{cl}$ is real, see \cite[Chapter~1, Theorem~2.6]{Pazy}. Hence real data give real solutions and a real $\theta_\infty$, the limit of $\ip{x(t)}{x_\ph}_X/\|x_\ph\|_X^2$.

\section{Spectrum, decay rate and stabilizability}\label{sec:spec}

The essential spectrum of $\cA$ limits the decay rate. This section computes it and finds the rates that state feedback can reach.
\subsection{Semigroup and spectrum of \texorpdfstring{$\cA$}{A}}\label{sec:spectral}
\begin{framed}
\begin{lemma}\label{lem:AF}
The operator $\cA$ is closed and densely defined, with graph norm equivalent to the norm of $H^2(\Omega)^2\times\Ltwo$. The operator $A_F$ generates an analytic semigroup on $\Ltwo^2$ and has compact resolvent. Moreover
\begin{align}
\cA^*&=\bbm{A_F^*&-\mathcal C_F^*M_{n_*}\\M_\beta^*&-M_a},\quad D(\cA^*)=D(\cA),\label{eq:Astar}\\
A_F^*&=M_{d-ic}\Delta+Q^\top\ \text{on }D(A_F),\quad M_\beta^*z=\beta^\top z.\label{eq:AFstar}
\end{align}
\end{lemma}
\end{framed}
\begin{proof}
The operator $(d+ic)\Delta$ on $\Htwo$ is a generator by Lemma~\ref{lem:lin}\pref{lem:lin}{i}, so $D(\cA)$ is dense. Let $x=\sbm{\eta\\ \rho}\in D(\cA)$. By \eqref{eq:A}, the first row of $\cA x$ is $\Dm\Delta\eta+Q\eta+\beta\rho$. As $|M_zw|=|z||w|$, Lemma~\ref{lem:lin}\pref{lem:lin}{i} with its constant $\mathsf C_1$ gives
\[
\|\eta\|_{H^2}\le\mathsf C_1\|\Delta\eta\|\le\tfrac{\mathsf C_1}{|d+ic|}\big(\|\cA x\|_X+\|Q\eta\|+\|\beta\rho\|\big).
\]
So the graph norms of $\cA$ and $A_F$ are equivalent to the norms of $H^2(\Omega)^2\times\Ltwo$ and $H^2(\Omega)^2$. In these norms the domains are complete, so $\cA$ and $A_F$ are closed.

The unitary map $w\mapsto2^{-1/2}(w_1+iw_2,w_1-iw_2)$ of $\cline^2$ turns $M_z$ into $\operatorname{diag}(z,\overline z)$, as $(M_zw)_1\pm i(M_zw)_2$ are $z(w_1+iw_2)$ and $\overline z(w_1-iw_2)$. Applied pointwise, it preserves $D(A_F)$ and turns $\Dm\Delta$ into $\operatorname{diag}((d+ic)\Delta,(d-ic)\Delta)$. Lemma~\ref{lem:lin}\pref{lem:lin}{i} holds for every real $c$. So $\Dm\Delta$ generates an analytic semigroup on $\Ltwo^2$, with adjoint $M_{d-ic}\Delta$ on $D(A_F)$. As $Q$ is bounded, $A_F$ also generates one by \cite[\mbox{Chapter~3}, Corollary~2.2]{Pazy}. It has compact resolvent, as $D(A_F)$ embeds compactly in $\Ltwo^2$ by \cite[Theorem~9.16]{Brezis}. Finally $\cA-\operatorname{diag}(\Dm\Delta,0)$ is bounded with the entries $Q$, $M_\beta$, $-M_{n_*}\mathcal C_F$ and $-M_a$. As all coefficients are real, these entries have the adjoints $Q^\top$, $z\mapsto\beta^\top z$, $-\mathcal C_F^*M_{n_*}$ and $-M_a$. With the adjoint of $\Dm\Delta$ this gives \eqref{eq:Astar} and \eqref{eq:AFstar}. This proves the lemma.\end{proof}

Fix a real $\lambda_F\in\rho(A_F)$, which exists as $A_F$ generates a semigroup. Then also $\lambda_F\in\rho(A_F^*)$. Let $\lambda\in\cline\setminus[-a_{\max},-1]$. By Lemma~\ref{lem:ss}, $\lambda I+M_a$ is invertible on $\Ltwo$. Eliminating $\rho$ from $(\lambda I-\cA)x=f$ gives the Schur complement
\begin{equation}\label{eq:S}
S(\lambda)=\lambda I-A_F+M_\beta(\lambda I+M_a)^{-1}M_{n_*}\mathcal C_F
\end{equation}
with $D(S(\lambda))=D(A_F)$.
\begin{framed}
\begin{theorem}\label{thm:ess}
The essential spectrum of $\cA$ is $\sigma_{\rm ess}(\cA)=-\essran(a)$, which is $[-a_{\max},-1]$ by Lemma~\ref{lem:ss}, and $\lambda I-\cA$ is Fredholm of index zero for every $\lambda\in\cline\setminus[-a_{\max},-1]$.
\end{theorem}
\end{framed}

\begin{proof}
Let $\lambda\notin-\essran(a)$. By the definition of the essential range, $|\lambda+a|$ is bounded away from zero a.e., so $\lambda I+M_a$ is invertible on $\Ltwo$. The first step is to show that $S(\lambda)$ in \eqref{eq:S} is Fredholm of index zero. It is closed, as $S(\lambda)-(\lambda_F I-A_F)$ is bounded.
Indeed, this difference is $(\lambda-\lambda_F)I+M_\beta(\lambda I+M_a)^{-1}M_{n_*}\mathcal C_F$, and $\lambda_F I-A_F$ is closed by Lemma~\ref{lem:AF}. As $(\lambda_F I-A_F)^{-1}$ is compact, $S(\lambda)(\lambda_F I-A_F)^{-1}$ is the identity plus a compact operator, hence Fredholm of index zero by \cite[Chapter~IV, Theorem~5.26]{Kato}.
Indeed,
\[
S(\lambda)(\lambda_F I-A_F)^{-1}-I=\big(S(\lambda)-(\lambda_F I-A_F)\big)(\lambda_F I-A_F)^{-1}
\]
is a bounded operator times a compact one. So $S(\lambda)$ is Fredholm of index zero, since $\lambda_F I-A_F$ is an isomorphism from $D(A_F)$ onto $\Ltwo^2$.
Here $S(\lambda)$ and $S(\lambda)(\lambda_F I-A_F)^{-1}$ have the same range, and their kernels have the same dimension. By \eqref{eq:S}, multiplying out gives
\begin{equation}\label{eq:schurfact}
\lambda I-\cA=\mathcal T_1(\lambda)\bbm{S(\lambda)&0\\0&\lambda I+M_a}\mathcal T_2(\lambda),
\end{equation}
where
\[
\mathcal T_1(\lambda)=\bbm{I&-M_\beta(\lambda I+M_a)^{-1}\\0&I},\qquad\mathcal T_2(\lambda)=\bbm{I&0\\(\lambda I+M_a)^{-1}M_{n_*}\mathcal C_F&I}.
\]
Both matrices are inverted by changing the sign of the off diagonal entry. So $\mathcal T_1(\lambda)$ is an isomorphism of $X$. The operator $\mathcal T_2(\lambda)$ and its inverse leave the field component unchanged, so $\mathcal T_2(\lambda)$ is an isomorphism of $X$ and of $D(\cA)=D(A_F)\times\Ltwo$. The middle factor has the kernel $\ker(S(\lambda))\times\{0\}$ and the range $\Ran(S(\lambda))\times\Ltwo$, so it is Fredholm with the index of $S(\lambda)$. Hence $\lambda I-\cA:D(\cA)\to X$ is Fredholm of index zero and $\lambda\notin\sigma_{\rm ess}(\cA)$.

Conversely, let $\lambda_0\in-\essran(a)$. Now vectors $x_k\in D(\cA)$ are constructed that tend to zero weakly but not in norm, with $(\lambda_0I-\cA)x_k\to0$. For $k\in\nline$ the set $\Omega_k=\{\xi\in\Omega\,|\,|a(\xi)+\lambda_0|<1/k\}$ has positive measure by the definition of the essential range. As Lebesgue measure is atomless, $L^2(\Omega_k)$ is infinite dimensional. So, inductively, there is an orthonormal sequence $(\rho_k)_{k\in\nline}$ in $\Ltwo$ with $\rho_k$ supported in $\Omega_k$.
Here $\rho_k$ can be any unit vector of $L^2(\Omega_k)$ that is orthogonal to $\rho_1,\ldots,\rho_{k-1}$. Then $\rho_k\rightharpoonup0$ weakly in $\Ltwo$. Let $\eta_k=(\lambda_F I-A_F)^{-1}M_\beta\rho_k$. Since $(\lambda_F I-A_F)^{-1}M_\beta$ is compact, $\eta_k\to0$.
The reason is that a compact operator maps weakly null sequences to null sequences, see \cite[Chapter~6, Remark~2]{Brezis}. The vectors $x_k=\sbm{\eta_k\\ \rho_k}\in\nobreak D(\cA)$ satisfy $1\le\|x_k\|_X\to1$, $x_k\rightharpoonup0$ and
\[
(\lambda_0 I-\cA)x_k=\bbm{(\lambda_0-\lambda_F)\eta_k\\ M_{n_*}\mathcal C_F\eta_k+(\lambda_0+a)\rho_k}\to0,
\]
since $(\lambda_F I-A_F)\eta_k=M_\beta\rho_k$ and $\|(\lambda_0+a)\rho_k\|\le1/k$.
The last bound holds as $\rho_k$ vanishes outside $\Omega_k$, and $\|x_k\|_X\to1$ holds as $\|x_k\|_X^2=\|\eta_k\|^2+1$. Moreover $\|\cA x_k\|_X\le|\lambda_0|\|x_k\|_X+\|(\lambda_0 I-\cA)x_k\|_X$. So $(x_k)_{k\in\nline}$ is bounded in the graph norm.

Suppose that $\lambda_0 I-\cA$ is Fredholm. Let $\Pi_{\ker}$ be a bounded projection of $D(\cA)$ onto the finite dimensional space $\ker(\lambda_0 I-\cA)$. As $\Ran(\lambda_0 I-\cA)$ is closed, the open mapping theorem gives a constant $\mathsf C_8$ with $\|x-\Pi_{\ker}x\|_{D(\cA)}\le \mathsf C_8\|(\lambda_0 I-\cA)x\|_X$ for $x\in D(\cA)$.
Indeed, $\lambda_0 I-\cA$ maps $\ker(\Pi_{\ker})$ bijectively onto the Banach space $\Ran(\lambda_0 I-\cA)$, and $x-\Pi_{\ker}x\in\ker(\Pi_{\ker})$ has the same image as $x$. Hence $x_k-\Pi_{\ker}x_k\to0$. As $(x_k)_{k\in\nline}$ is bounded in the Hilbert space $D(\cA)$ and $x_k\rightharpoonup0$ in $X$, also $x_k\rightharpoonup0$ in $D(\cA)$.
Indeed, every subsequence has a further subsequence that converges weakly in $D(\cA)$ by \cite[Theorem~3.18]{Brezis}, and its limit is $0$ as $x_k\rightharpoonup0$ in $X$. Since $\Pi_{\ker}$ has finite rank, $\Pi_{\ker}x_k\to0$. So $x_k\to0$ in $X$, which contradicts ${\|x_k\|_X\ge1}$. Therefore $\lambda_0\in\sigma_{\rm ess}(\cA)$. This argument uses only that $\cA$ is closed, so it applies to every closed operator on a Hilbert space with such a sequence. This proves the theorem.
\end{proof}

\begin{framed}
\begin{theorem}\label{thm:semigroup}
The operator $\cA$ in \eqref{eq:A} generates an analytic semigroup $\Tb$ on $X$ with $\|\Tb(t)\|_{\Lscr(X)}\le e^{k_0t}$ for all $t\ge0$, where $k_0=\|Q\|_{L^\infty}+(\|\beta\|_{L^\infty}+2\|n_*\phi\|_{L^\infty})^2/4$ and $\|Q\|_{L^\infty}$ is the essential supremum of the spectral norm of $Q(\xi)$.
\end{theorem}
\end{framed}
\begin{proof}
By Lemma~\ref{lem:AF}, $\operatorname{diag}(A_F,0)$ generates an analytic semigroup on $X$, and so does its bounded perturbation $\cA$, by \cite[Chapter~3, Corollary~2.2]{Pazy}. Let $x=\sbm{\eta\\ \rho}\in D(\cA)$. The matrix $\Dm-dI=M_{ic}$ is real and skew, so $\overline w^\top M_{ic}w$ is imaginary for $w\in\cline^2$. With Green's formula this gives $\Re\ip{\Dm\Delta\eta}{\eta}=-d\|\nabla\eta\|^2\le0$.
Indeed, with $\Dm=dI+M_{ic}$,
\[
\ip{\Dm\Delta\eta}{\eta}=-d\|\nabla\eta\|^2-\sum_k\int_\Omega(\partial_k\overline\eta)^\top M_{ic}\,\partial_k\eta\,\dd\xi,
\]
and the last sum is imaginary. Let $\mathsf C_9=\|\beta\|_{L^\infty}+2\|n_*\phi\|_{L^\infty}$. As $a\ge1$,
\[
\Re\ip{\cA x}{x}_X\le\|Q\|_{L^\infty}\|\eta\|^2+\mathsf C_9\|\eta\|\|\rho\|-\|\rho\|^2.
\]
Young's inequality gives $\mathsf C_9\|\eta\|\|\rho\|\le\frac14\mathsf C_9^2\|\eta\|^2+\|\rho\|^2$. As $k_0=\|Q\|_{L^\infty}+\frac14\mathsf C_9^2$, the right side is at most $k_0\|\eta\|^2\le k_0\|x\|_X^2$. Hence $\frac{\dd}{\dd t}\|\Tb(t)x\|_X^2\le2k_0\|\Tb(t)x\|_X^2$. The bound follows by density. This proves the theorem.
\end{proof}
\begin{framed}
\begin{corollary}\label{cor:finite}
(i) $\sigma(\cA)\setminus[-a_{\max},-1]$ contains $0$ and consists of isolated eigenvalues of finite algebraic multiplicity, which can accumulate only at points of $[-a_{\max},-1]$ or at infinity. (ii) For every $\omega\in(0,1)$, $\sigma(\cA)\cap\clCp{-\omega}$ is finite.
\end{corollary}
\end{framed}
\begin{proof}
By Theorem~\ref{thm:ess}, $\lambda I-\cA\in\Lscr(D(\cA),X)$ is Fredholm of index zero for all $\lambda$ in the open connected set $\cline\setminus[-a_{\max},-1]$, which meets $\rho(\cA)$ by Theorem~\ref{thm:semigroup}. By \cite[Chapter~XVII, Theorem~2.1]{GGK}, the points of this set where $\lambda I-\cA$ is not invertible have no accumulation point in it, and their Riesz projections have finite rank. So these points are isolated eigenvalues of finite algebraic multiplicity. With Lemma~\ref{lem:phase} this gives \pref{cor:finite}{i}. For \pref{cor:finite}{ii}, let $k_1>k_0$ be large. By Theorem~\ref{thm:semigroup} and \cite[Chapter~2, Theorem~5.2]{Pazy} applied to $e^{-k_1t}\Tb(t)$, there is $\vartheta_1\in(0,\pi/2)$ such that every $\lambda\neq k_1$ with $|\arg(\lambda-k_1)|<\pi/2+\vartheta_1$ lies in $\rho(\cA)$. A point $\lambda=k_1+re^{i\vartheta}$ of $\sigma(\cA)$ with $\Re\lambda\ge-\omega$ then satisfies $r\sin\vartheta_1\le k_1+\omega$, so these points form a bounded set. Hence, for $\omega<1$, $\sigma(\cA)\cap\clCp{-\omega}$ is a compact subset of $\cline\setminus[-a_{\max},-1]$, and it is finite by \pref{cor:finite}{i}. This proves the corollary.
\end{proof}

The next lemma gives the eigenvectors of $\cA^*$.
\begin{framed}
\begin{lemma}\label{lem:schur}
Let $\lambda\notin[-a_{\max},-1]$ and $\varrho_{z^*}(\lambda)=(\beta^\top z^*)/(\overline\lambda+a)$ for $z^*\in\Ltwo^2$. The map $z^*\mapsto(z^*,\varrho_{z^*}(\lambda))$ is a bijection from $\ker(S(\lambda)^*)$ onto $\ker(\overline\lambda I-\cA^*)$.
\end{lemma}
\end{framed}
\begin{proof}
The operators $\mathcal T_1(\lambda)$ and $\mathcal T_2(\lambda)$ in \eqref{eq:schurfact} are bounded with bounded inverses. So the adjoint of \eqref{eq:schurfact} is
\[
\overline\lambda I-\cA^*=\mathcal T_2(\lambda)^*\operatorname{diag}(S(\lambda)^*,\overline\lambda I+M_a)\mathcal T_1(\lambda)^*,
\]
and
\[
\ker(\overline\lambda I-\cA^*)=(\mathcal T_1(\lambda)^*)^{-1}(\ker(S(\lambda)^*)\times\{0\}).
\]
Here $\mathcal T_1(\lambda)^*$ is lower triangular with the diagonal entries $I$ and the lower left entry $-(\overline\lambda I+M_a)^{-1}M_\beta^*$, and $M_\beta^*z^*=\beta^\top z^*$ by \eqref{eq:AFstar}. So
\[
(\mathcal T_1(\lambda)^*)^{-1}(z^*,0)=(z^*,(\overline\lambda I+M_a)^{-1}\beta^\top z^*)=(z^*,\varrho_{z^*}(\lambda)),
\]
and the map is a bijection. This proves the lemma.
\end{proof}

\subsection{Removing the phase shift}\label{sec:semigroup}
\ \ \ The image does not see the direction $x_\ph$ of a phase shift. So it is removed, and \eqref{eq:abs} is reduced to $X_1=\{x_\ph\}^\perp$.
\begin{framed}
\begin{lemma}\label{lem:riesz}
Let $X_1=\{x_\ph\}^\perp$, let $\Pi_1$ be the orthogonal projection of $X$ onto $X_1$, let $\cA_1=\Pi_1\cA$ with $D(\cA_1)=D(\cA)\cap X_1$, and let $\ell_\ph x=\ip{x}{\cA^*x_\ph}_X/\|x_\ph\|_X^2$ for $x\in X$. Then $X_1$ and $\Pi_1$ are real, $\Ran(\mathcal B)\subset X_1$, and, in the coordinates $(\theta,x_1)$ of $x=\theta x_\ph+x_1\in\operatorname{span}\{x_\ph\}\oplus X_1$,
\begin{equation}\label{eq:block}
\cA=\bbm{0&\ell_\ph\\0&\cA_1}.
\end{equation}
The operator $\cA_1$ generates the analytic semigroup
\[
\Tb_1(t)=\Pi_1\Tb(t)|_{X_1}
\]
on $X_1$, $\Pi_1\Tb(t)=\Tb_1(t)\Pi_1$ for $t\ge0$, and $\cA_1^*=\cA^*|_{D(\cA^*)\cap X_1}$. Moreover $\sigma(\cA_1)\subset\sigma(\cA)$. Every isolated eigenvalue $\lambda\neq0$ of $\cA$ of finite algebraic multiplicity is an eigenvalue of $\cA_1$ with the same algebraic multiplicity. The algebraic multiplicity of $0$, which is finite by Corollary~\ref{cor:finite}, is one less for $\cA_1$ than for $\cA$, where multiplicity zero means $0\in\rho(\cA_1)$. For every mild solution of \eqref{eq:abs}, $x_1=\Pi_1x$ is the mild solution of $\dot x_1=\cA_1x_1+\mathcal Bv$, $x_1(0)=\Pi_1x(0)$, and the phase $\theta(t)=\ip{x(t)}{x_\ph}_X/\|x_\ph\|_X^2$ satisfies
\begin{equation}\label{eq:reduced}
\theta(t)=\theta(0)+\int_0^t\ell_\ph x_1(s)\,\dd s,\quad y(t)=\mathcal C_Ix_1(t).
\end{equation}
\end{lemma}
\end{framed}
\begin{proof}
\emph{Block form.} Since $x_\ph$ is real, so are $X_1$ and $\Pi_1$. Moreover $\ip{\mathcal Bv}{x_\ph}_X=0$ for $v\in\cline^m$, since $\mathcal Bv$ has no field component and $x_\ph$ has no reservoir component. By \eqref{eq:Astar}, $x_\ph\in D(\cA^*)$, so $\ell_\ph$ is bounded, and $\ell_\ph x_\ph=\ip{\cA x_\ph}{x_\ph}_X/\|x_\ph\|_X^2=0$. Let $x\in D(\cA)$. Then $\Pi_1x\in D(\cA)$, and $\cA x=\cA \Pi_1x$ as $\cA x_\ph=0$. Also
\[
(I-\Pi_1)\cA \Pi_1x=\ip{\Pi_1x}{\cA^*x_\ph}_Xx_\ph/\|x_\ph\|_X^2=\ell_\ph(\Pi_1x)x_\ph.
\]
This is \eqref{eq:block}.

\emph{Semigroup and resolvent.} As $\Tb(t)x_\ph=x_\ph$, $\Pi_1\Tb(t)=\Pi_1\Tb(t)\Pi_1$. So $\Tb_1$ is a strongly continuous semigroup with $\Pi_1\Tb(t)=\Tb_1(t)\Pi_1$.
Indeed, for $x\in X_1$ and $s,t\ge0$,
\[
\Tb_1(t)\Tb_1(s)x=\Pi_1\Tb(t)\Pi_1\Tb(s)x=\Pi_1\Tb(t)\Tb(s)x=\Tb_1(t+s)x.
\]
The generator of $\Tb_1$ extends $\cA_1$, since
\[
t^{-1}(\Tb_1(t)x-x)=\Pi_1t^{-1}(\Tb(t)x-x)\to \Pi_1\cA x
\]
for $x\in D(\cA_1)$. Let $\lambda\in\rho(\cA)\setminus\{0\}$. Suppose that $(\lambda I-\cA_1)x_1=0$ with $x_1\in D(\cA_1)$. By \eqref{eq:block}, $(\lambda I-\cA)x_1=-\ell_\ph(x_1)x_\ph$, and $(\lambda I-\cA)x_\ph=\lambda x_\ph$. So
\[
(\lambda I-\cA)\big(x_1+\lambda^{-1}\ell_\ph(x_1)x_\ph\big)=0.
\]
As $\lambda\in\rho(\cA)$, the vector in the bracket is $0$, so $x_1=0$. If $f\in X_1$ and $x=(\lambda I-\cA)^{-1}f$, then $(\lambda I-\cA_1)\Pi_1x=\Pi_1(\lambda I-\cA)x=f$. Hence $\lambda\in\rho(\cA_1)$ with $(\lambda I-\cA_1)^{-1}=\Pi_1(\lambda I-\cA)^{-1}|_{X_1}$, and $\sigma(\cA_1)\subset\sigma(\cA)\cup\{0\}=\sigma(\cA)$. A large real $\lambda$ lies in $\rho(\cA_1)$ and in the resolvent set of the generator of $\Tb_1$. As this generator extends $\cA_1$, it is $\cA_1$. Finally, the extension $\Tb(z)$ of $\Tb$ to a sector satisfies $\Tb(z)x_\ph=x_\ph$ by analytic continuation. So $\Pi_1\Tb(z)|_{X_1}$ is an analytic semigroup that extends $\Tb_1$.

\emph{Adjoint.} Let $x^*\in D(\cA^*)\cap X_1$. For $x_1\in D(\cA_1)$,
\[
\ip{\cA_1x_1}{x^*}_X=\ip{\Pi_1\cA x_1}{x^*}_X=\ip{\cA x_1}{x^*}_X=\ip{x_1}{\cA^*x^*}_X.
\]
Moreover
\[
\ip{x_\ph}{\cA^*x^*}_X=\ip{\cA x_\ph}{x^*}_X=0,
\]
so $\cA^*x^*\in X_1$. Hence $x^*\in D(\cA_1^*)$ with $\cA_1^*x^*=\cA^*x^*$. Conversely, let $x^*\in D(\cA_1^*)$. For $x\in D(\cA)$, \eqref{eq:block} gives
\[
\ip{\cA x}{x^*}_X=\ip{\cA_1\Pi_1x}{x^*}_X=\ip{x}{\cA_1^*x^*}_X,
\]
so $x^*\in D(\cA^*)$.

\emph{Multiplicities.} Let $\lambda$ be an isolated point of $\sigma(\cA)$ whose Riesz projection $\Pi_\lambda$ has finite rank. A small disc around $\lambda$, without its center, lies in $\rho(\cA)\setminus\{0\}$. The identity $(zI-\cA_1)^{-1}=\Pi_1(zI-\cA)^{-1}|_{X_1}$ is integrated over a circle in it around $\lambda$. So the Riesz projection of $\cA_1$ at $\lambda$ is $\Pi_1\Pi_\lambda|_{X_1}$, and it is zero exactly if $\lambda\in\rho(\cA_1)$, see \cite[Chapter~III, Theorem~6.17]{Kato}.
So the algebraic multiplicity of $\lambda$ for $\cA_1$ is the dimension of the range of $\Pi_1\Pi_\lambda|_{X_1}$. Since $(zI-\cA)^{-1}x_\ph=z^{-1}x_\ph$, it follows that $\Pi_\lambda x_\ph=x_\ph$ if $\lambda=0$ and $\Pi_\lambda x_\ph=0$ otherwise.
Indeed, $\Pi_\lambda x_\ph$ is $x_\ph$ times $\frac1{2\pi i}\oint z^{-1}\,\dd z$ over the circle, which is $1$ if $\lambda=0$ and $0$ otherwise, as $0$ is not inside the circle for $\lambda\neq0$. Hence $\Pi_1\Pi_\lambda=\Pi_1\Pi_\lambda \Pi_1$, and the range of $\Pi_1\Pi_\lambda|_{X_1}$ is $\Pi_1\Ran(\Pi_\lambda)$. Moreover $\ker(\Pi_1)\cap\Ran(\Pi_\lambda)$ is $\operatorname{span}\{x_\ph\}$ if $\lambda=0$ and $\{0\}$ otherwise.
Indeed, $\ker(\Pi_1)=\operatorname{span}\{x_\ph\}$, and $x_\ph\in\Ran(\Pi_\lambda)$ if and only if $\Pi_\lambda x_\ph=x_\ph$. So $\Pi_1$ reduces the dimension of $\Ran(\Pi_\lambda)$ by one if $\lambda=0$ and keeps it otherwise. This gives the multiplicities.

\emph{Solutions.} Now $\Pi_1$ is applied to the mild solution of \eqref{eq:abs}. As $\Pi_1\mathcal B=\mathcal B$, this is the equation for $x_1$. By \eqref{eq:weak} with $A=\cA$ and $x^*=x_\ph$, $\dot\theta=\ell_\ph x+\ip{\mathcal Bv}{x_\ph}_X/\|x_\ph\|_X^2=\ell_\ph x_1$ a.e. With $\mathcal C_Ix_\ph=0$ this is \eqref{eq:reduced}. This proves the lemma.
\end{proof}


\subsection{Limit on the decay rate}\label{sec:limitation}
\ \ \ Let $\Pi_F$ and $\Pi_R$ be the coordinate projections of $X$ onto $\Ltwo^2$ and $\Ltwo$, so that $\Pi_R^*\rho=\sbm{0\\ \rho}$. To cover other pumps and sensors, let $\mathcal B_\star\in\Lscr(U,X)$ and $\mathcal C_\star\in\Lscr(X,\mathcal Y)$ replace $\mathcal B$ and $\mathcal C_I$ in \eqref{eq:gencomp}--\eqref{eq:genAcl}, where $U$ and $\mathcal Y$ are Hilbert spaces. Then $G\in\Lscr(\mathcal Y,X_c)$, $H\in\Lscr(X_c,U)$ and $H_0\in\Lscr(\mathcal Y,U)$. These operators need not be real here, which only enlarges the class of compensators.
\begin{framed}
\begin{theorem}\label{thm:limit}
Let $\cA_{cl}$ be given by \eqref{eq:genAcl} with $\mathcal B_\star$, $\mathcal C_\star$ in place of $\mathcal B$, $\mathcal C_I$. (i) If $\Pi_R\mathcal B_\star$ or $\mathcal C_\star \Pi_R^*$ is compact, then $[-a_{\max},-1]\subset\sigma_{\rm ess}(\cA_{cl})$. (ii) For the distributed pump $\mathcal B_dv=\sbm{0\\ v}$, $v\in\Ltwo$, the reservoir measurement $\mathcal C_Rx=\rho$ and $k_R>0$, $\sigma_{\rm ess}(\cA-k_R\mathcal B_d\mathcal C_R)=[-a_{\max}-k_R,-1-k_R]$.
\end{theorem}
\end{framed}

\begin{proof}
Fix $\lambda_0\in[-a_{\max},-1]$ and let $(\rho_k)_{k\in\nline}$ be the orthonormal sequence of the proof of Theorem~\ref{thm:ess}, with $\rho_k$ supported in $\{|a+\lambda_0|<1/k\}$.
It exists, as $[-a_{\max},-1]=-\essran(a)$ by Lemma~\ref{lem:ss}. The idea is that a compact coupling cannot act on this sequence in the limit. Assume first that $\mathcal C_\star \Pi_R^*$ is compact. Let $\eta_k=(\lambda_F I-A_F)^{-1}M_\beta\rho_k$, $z_k=(\eta_k,\rho_k)$ and $x_k=(z_k,0)\in D(\cA_{cl})$. As in the proof of Theorem~\ref{thm:ess}, $\eta_k\to0$, $\|x_k\|_{X\times X_c}\ge1$, $x_k\rightharpoonup0$ and $(\lambda_0 I-\cA)z_k\to0$. As $\rho_k\rightharpoonup0$, $\mathcal C_\star z_k=\mathcal C_\star \Pi_F^*\eta_k+\mathcal C_\star \Pi_R^*\rho_k\to0$, so that
\[
(\lambda_0 I-\cA_{cl})x_k=\bbm{(\lambda_0 I-\cA)z_k-\mathcal B_\star H_0\mathcal C_\star z_k\\ -G\mathcal C_\star z_k}\to0.
\]
Here $\mathcal C_\star\Pi_R^*\rho_k\to0$, as the compact operator $\mathcal C_\star\Pi_R^*$ maps the weakly null sequence $(\rho_k)_{k\in\nline}$ to a null sequence. The operator $\cA_{cl}$ is closed, as it is a generator, see \cite[Chapter~1, Corollary~2.5]{Pazy}, and $(x_k)_{k\in\nline}$ has the properties of the sequence used in the second part of the proof of Theorem~\ref{thm:ess}. So by that proof, $\lambda_0 I-\cA_{cl}$ is not Fredholm.

Assume now that $\Pi_R\mathcal B_\star$ is compact. The adjoint is used in the same way. Let $\tilde\eta_k=-(\lambda_F I-A_F^*)^{-1}\mathcal C_F^*M_{n_*}\rho_k$, $\tilde z_k=(\tilde\eta_k,\rho_k)$ and $\tilde x_k=(\tilde z_k,0)$. As $\cA_{cl}-\operatorname{diag}(\cA,F)$ is bounded, $\tilde x_k\in D(\cA_{cl}^*)=D(\cA^*)\times D(F^*)$.
Here $\tilde z_k\in D(\cA^*)$ by \eqref{eq:Astar}, as $A_F^*$ has the domain $D(A_F)$. As $(\lambda_F I-A_F^*)^{-1}=((\lambda_F I-A_F)^{-1})^*$ is compact and $\rho_k\rightharpoonup0$, $\tilde\eta_k\to0$.
The adjoint of a compact operator is compact by \cite[Theorem~6.4]{Brezis}. This also applies to $(\Pi_R\mathcal B_\star)^*$ below. By the definition of $\tilde\eta_k$, $A_F^*\tilde\eta_k=\lambda_F\tilde\eta_k+\mathcal C_F^*M_{n_*}\rho_k$. By \eqref{eq:Astar},
\[
(\lambda_0 I-\cA^*)\tilde z_k=((\lambda_0-\lambda_F)\tilde\eta_k,(\lambda_0+a)\rho_k-M_\beta^*\tilde\eta_k)\to0.
\]
Also
\[
\mathcal B_\star^*\tilde z_k=\mathcal B_\star^*\Pi_F^*\tilde\eta_k+(\Pi_R\mathcal B_\star)^*\rho_k\to0.
\]
By \eqref{eq:genAcl},
\[
\cA_{cl}^*\tilde x_k=(\cA^*\tilde z_k+\mathcal C_\star^*H_0^*\mathcal B_\star^*\tilde z_k,H^*\mathcal B_\star^*\tilde z_k).
\]
So $(\lambda_0 I-\cA_{cl}^*)\tilde x_k\to0$, and as in the first case, $\lambda_0 I-\cA_{cl}^*$ is not Fredholm. As $\lambda_0$ is real, this operator is $(\lambda_0 I-\cA_{cl})^*$. So $\lambda_0 I-\cA_{cl}$ is not Fredholm either, by \cite[Chapter~IV, Corollary~5.14]{Kato}, which proves \pref{thm:limit}{i}.

For \pref{thm:limit}{ii}, $\mathcal B_d\mathcal C_Rx=\sbm{0\\ \rho}$, so $\cA-k_R\mathcal B_d\mathcal C_R$ is $\cA$ with $a+k_R$ in place of $a$. The proof of Theorem~\ref{thm:ess} applies, as it uses about $a$ only that it is real and bounded, and $\essran(a+k_R)=\essran(a)+k_R$. This proves the theorem.
\end{proof}

\begin{framed}
\begin{corollary}\label{cor:limit}
Under the hypothesis of Theorem~\ref{thm:limit}\pref{thm:limit}{i}, if a compensator achieves \eqref{eq:goal} for some $\omega\ge0$, $\mathsf M>0$ and $\e>0$, then $\omega+\e\le1$.
\end{corollary}
\end{framed}
\begin{proof}
If \eqref{eq:goal} holds, then $\Tb_{cl}(t)z$ converges to a limit $\Pi_\infty z$ with
\[
\|\Tb_{cl}(t)z-\Pi_\infty z\|_{X\times X_c}\le2\mathsf Me^{-(\omega+\e)t}\|z\|_{X\times X_c}.
\]
So $\|\Tb_{cl}(t)-\Pi_\infty\|\le2\mathsf Me^{-(\omega+\e)t}$. By the semigroup law, $\Tb_{cl}(s)\Pi_\infty=\Pi_\infty\Tb_{cl}(s)=\Pi_\infty$ and $\Pi_\infty^2=\Pi_\infty$. Hence $\cA_{cl}$ is $0$ on $\Ran(\Pi_\infty)$, and on $\ker(\Pi_\infty)$ its semigroup decays at the rate $\omega+\e$. So $\sigma(\cA_{cl})\subset\{0\}\cup\{\Re\lambda\le-(\omega+\e)\}$ by \cite[Chapter~1, Remark~5.4]{Pazy}. As $-1\in\sigma(\cA_{cl})$ by Theorem~\ref{thm:limit}, $\omega+\e\le1$. This proves the corollary.
\end{proof}

\begin{rem}
Theorem~\ref{thm:limit}\pref{thm:limit}{i} applies to $\mathcal B$, as $\Pi_R\mathcal B$ has finite rank, and to $\mathcal C_I$, as $\mathcal C_I\Pi_R^*=0$. So it covers finitely many pump shapes with any sensor. It also covers any measurement of the field alone, such as pixel averages, photodetectors or $\eta$, with any pump. By \pref{thm:limit}{ii}, the feedback $v=-k_R\mathcal C_Rx$ moves the essential spectrum, as $\mathcal B_d$ and $\mathcal C_R$ violate both conditions.
\end{rem}


\subsection{State feedback stabilizability}\label{sec:stab}
\ \ \ Fix $\omega\in(0,1)$ and let $\cA_{\omega,1}=\cA_1+\omega I$. By Lemma~\ref{lem:riesz}, $\mathcal B\in\Lscr(\cline^m,X_1)$, and every $K\in\Lscr(X,\cline^m)$ acts on $X_1$ by restriction. Let $\sigma_c(\omega)=\sigma(\cA_1)\cap\clCp{-\omega}$. This is the set of slow modes. By Corollary~\ref{cor:finite} and Lemma~\ref{lem:riesz}, it consists of finitely many eigenvalues of $\cA_1$ of finite multiplicity. It is invariant under complex conjugation since $\cA_1$ is real. It contains $0$ exactly when $0$ is not an algebraically simple eigenvalue of $\cA$. Let $\Pi_u$ be the sum of the Riesz projections of $\cA_1$ at the points of $\sigma_c(\omega)$, $X_u=\Ran(\Pi_u)$ and $X_s=\ker(\Pi_u)$. By Lemma~\ref{lem:schur}, the $z^*$ in the following condition are the first components of the eigenvectors of $\cA^*$ at $\overline\lambda$.
\begin{condlist}
\item[{\raisebox{2\baselineskip}[0pt][0pt]{\hypertarget{cond:C1}{}}(C1)}] For all $\lambda\in\sigma_c(\omega)$ and all nonzero $z^*\in\ker(S(\lambda)^*)$, with $\ip{z^*}{\phi_\ph}=0$ if $\lambda=0$, there is $j\le m$ with
\[
\int_\Omega\frac{b_j\,(\beta^\top\overline{z^*})}{\lambda+a}\,\dd\xi\neq0.
\]
\end{condlist}
In words, every slow mode is excited by at least one pump shape. As the integral is conjugate linear in $z^*$, \condref{C1} needs $m\ge\dim\ker(S(\lambda)^*)$ for $\lambda\in\sigma_c(\omega)\setminus\{0\}$. Symmetries of $\Omega$, $W$ and $P_*$ can make this dimension exceed $m$.
\begin{framed}
\begin{theorem}\label{thm:stabilizability}
Let $\omega\in(0,1)$. There is $K\in\Lscr(X,\cline^m)$ with $Kx_\ph=0$ such that $\cA_{\omega,1}+\mathcal BK$ generates an exponentially stable semigroup on $X_1$ if and only if \condref{C1} holds, and then $K$ can be taken real.
\end{theorem}
\end{framed}

\begin{proof}
\emph{Splitting.} The space $X_u$ is finite dimensional and $X_1=X_u\oplus X_s$. Both spaces are invariant under $\Tb_1(t)$, as $\Pi_u$ commutes with $\cA_1$, see \cite[Chapter~III, Theorem~6.17]{Kato}.
Indeed, for $x\in D(\cA_1)$ and $t>0$, the function $s\mapsto\Tb_1(t-s)\Pi_u\Tb_1(s)x$ has the derivative $\Tb_1(t-s)\big(\Pi_u\cA_1-\cA_1\Pi_u\big)\Tb_1(s)x=0$ on $(0,t)$, so $\Pi_u\Tb_1(t)=\Tb_1(t)\Pi_u$ by density. The spectrum of $\cA_1|_{X_s}$ is $\sigma(\cA_1)\setminus\sigma_c(\omega)$. By Corollary~\ref{cor:finite} with some $\omega'\in(\omega,1)$ and Lemma~\ref{lem:riesz}, there is $\omega''>\omega$ with $\sigma(\cA_1|_{X_s})\subset\{\Re\lambda<-\omega''\}$.
Indeed, only finitely many points of $\sigma(\cA_1|_{X_s})$ satisfy $\Re\lambda\ge-\omega'$, and all of them satisfy $\Re\lambda<-\omega$. As $\Tb_1|_{X_s}$ is analytic, its growth bound equals its spectral bound by \cite[Chapter~IV, Corollary~3.12]{EngelNagel}, which is at most~$-\omega''$.

\emph{\condref{C1} as a Hautus criterion.} By Lemma~\ref{lem:riesz}, $\ker(\overline\lambda I-\cA_1^*)=\ker(\overline\lambda I-\cA^*)\cap X_1$. For $\lambda\neq0$ this is $\ker(\overline\lambda I-\cA^*)$, since every $x^*$ in the latter satisfies $\lambda\ip{x_\ph}{x^*}_X=\ip{\cA x_\ph}{x^*}_X=0$. By Lemma~\ref{lem:schur}, every element of $\ker(\overline\lambda I-\cA^*)$ has the form $(z^*,\varrho_{z^*}(\lambda))$ with $z^*\in\ker(S(\lambda)^*)$. It lies in $X_1$ if and only if $\ip{z^*}{\phi_\ph}=0$, and
\begin{equation*}
\mathcal B^*\big(z^*,\varrho_{z^*}(\lambda)\big)=\bigg[\int_\Omega\frac{b_j\,(\beta^\top z^*)}{\overline\lambda+a}\,\dd\xi\bigg]_{j=1}^m.
\end{equation*}
After complex conjugation, this vector vanishes if and only if \condref{C1} fails for $z^*$.
Here $(\mathcal B^*(\eta,\rho))_j=\int_\Omega b_j\rho\,\dd\xi$, and $b_j$, $\beta$ and $a$ are real. Thus, for $\lambda\in\sigma_c(\omega)$, \condref{C1} means $\ker(\overline\lambda I-\cA_1^*)\cap\ker(\mathcal B^*)=\{0\}$.

\emph{Sufficiency.} Let \condref{C1} hold and choose $\omega_K\in[\omega,1)$ such that $\sigma_c(\omega_K)=\sigma_c(\omega)$ and no eigenvalue of $\cA_1$ has real part $-\omega_K$. Theorem~\ref{thm:mirror} below, whose proof uses only the facts above, gives a real stabilizing $K$ with $Kx_\ph=0$.
The semigroup of $\cA_{\omega,1}+\mathcal BK$ is $e^{(\omega-\omega_K)t}$ times that of $\cA_1+\omega_KI+\mathcal BK$, and $\omega_K\ge\omega$.

\emph{Necessity.} Let \condref{C1} fail. Then there are $\lambda\in\sigma_c(\omega)$ and $0\neq x^*\in X_1$ with $\cA^*x^*=\overline\lambda x^*$ and $\mathcal B^*x^*=0$. For every $K$, $(\cA_{\omega,1}+\mathcal BK)^*x^*=(\overline\lambda+\omega)x^*$ by Lemma~\ref{lem:riesz}.
Indeed, as $\omega I+\mathcal BK$ is bounded, this adjoint is $\cA_1^*+\omega I+(K|_{X_1})^*\mathcal B^*$, and $\mathcal B^*x^*=0$. So by \eqref{eq:weak}, ${\mathsf q}(t)=\ip{x_1(t)}{x^*}_X$ satisfies $\dot {\mathsf q}=(\lambda+\omega){\mathsf q}$ along solutions of $\dot x_1=(\cA_{\omega,1}+\mathcal BK)x_1$. For $x_1(0)=x^*$, $|{\mathsf q}(t)|=e^{(\Re\lambda+\omega)t}\|x^*\|_X^2$ does not decay, as $\Re\lambda+\omega\ge0$. Exponential stability would give $|{\mathsf q}(t)|\le\|x_1(t)\|_X\|x^*\|_X\to0$. So no $K$ stabilizes. This proves the theorem.
\end{proof}


\section{Modal design of the gain}\label{sec:modal}
\ \ \ This section constructs the gain of Theorem~\ref{thm:stabilizability} explicitly. By the proof of that theorem, it suffices to move the eigenvalues of $\cA_1$ in $\sigma_c(\omega)$ into $\Re\lambda<-\omega$. Choose $\omega_K\in[\omega,1)$ such that no eigenvalue of $\cA_1$ has real part $-\omega_K$. By Corollary~\ref{cor:finite} such $\omega_K$ exist, also with $\sigma_c(\omega_K)=\sigma_c(\omega)$. \condref{C1} at $\omega_K$ means \condref{C1} with $\sigma_c(\omega_K)$ in place of $\sigma_c(\omega)$.

Let $\Pi_u$, $X_u$ and $X_s$ be as defined before \condref{C1}, with $\omega_K$ in place of $\omega$. Let $n_u=\dim X_u$, and set $K=0$ below if $n_u=0$. The space $\Ran(\Pi_u^*)\subset X_1$ has dimension $n_u$ and is invariant under $\cA_1^*$, see \cite[Chapter~III, Section~6.6]{Kato}. Let $(x_k^*)_{k\le n_u}$ be a basis of it. The slow modes are described by the coordinates $\ell(x)=[\ip{x}{x_k^*}_X]_{k=1}^{n_u}$. Define $A_u\in\cline^{n_u\times n_u}$ by $\cA_1^*x_k^*=\sum_j\overline{(A_u)_{kj}}\,x_j^*$ and $B_u\in\cline^{n_u\times m}$ by $B_uv=\ell(\mathcal Bv)$.

Let $\lambda^u_k$, $k\le n_u$, be the points of $\sigma_c(\omega_K)$ with multiplicity. If they are semisimple, the basis can be taken with $\cA^*x_k^*=\overline{\lambda^u_k}\,x_k^*$. Then $A_u=\operatorname{diag}(\lambda^u_k)$, and $x_k^*=(z_k^*,\varrho_{z_k^*}(\lambda^u_k))\in X_1$ with $z_k^*\in\ker(S(\lambda^u_k)^*)$ by Lemma~\ref{lem:schur}. So for $x=(\eta,\rho)$
\begin{equation}\label{eq:xi}
\ell_k(x)=\ip{\eta}{z_k^*}+\int_\Omega\frac{\rho\,(\beta^\top\overline{z_k^*})}{\lambda^u_k+a}\,\dd\xi,
\end{equation}
and, by \eqref{eq:BC}, $(B_u)_{kj}=\ell_k((0,b_j))$ is the integral of \condref{C1}.
\begin{framed}
\begin{lemma}\label{lem:modal}
For every mild solution $x$ of \eqref{eq:abs}, and of $\dot x=\cA_1x+\mathcal Bv$ on $X_1$, $\ell(x)$ is locally absolutely continuous with $\frac{\dd}{\dd t}\ell(x)=A_u\ell(x)+B_uv$ a.e. Moreover, $\ell$ maps $X_u$ onto $\cline^{n_u}$, $X_s=\ker(\ell)\cap X_1$, $\ell(x_\ph)=0$, $\sigma(A_u)=\sigma_c(\omega_K)$, and $(A_u,B_u)$ is controllable if and only if \condref{C1} holds at $\omega_K$.
\end{lemma}
\end{framed}
\begin{proof}
By Lemma~\ref{lem:riesz}, $\cA^*x_k^*=\cA_1^*x_k^*$, so \eqref{eq:weak} gives the first claim.
Indeed, for a.e.\ $t$, $\frac{\dd}{\dd t}\ell_k(x)=\ip{x}{\cA_1^*x_k^*}_X+\ip{\mathcal Bv}{x_k^*}_X=\sum_j(A_u)_{kj}\ell_j(x)+(B_uv)_k$. Let $x\in X_1$. As $\Pi_u^*x_k^*=x_k^*$, $\ell(x)=\ell(\Pi_ux)$, so $\ell$ vanishes on $X_s$. Conversely, if $\ell(x)=0$, then $\ip{\Pi_ux}{z}_X=\ip{x}{\Pi_u^*z}_X=0$ for $z\in X_1$, so $x\in X_s$. So $\ell$ is injective on $X_u$, hence onto $\cline^{n_u}$, and $\ell(x_\ph)=0$ as $x_k^*\in X_1$. By definition of $A_u$, $\ell(\cA_1x)=A_u\ell(x)$ on $X_u$, so $\sigma(A_u)=\sigma(\cA_1|_{X_u})=\sigma_c(\omega_K)$ by \cite[Chapter~III, Theorem~6.17]{Kato}.

The controllability is checked with the Hautus criterion. The equation $w^*A_u=\lambda w^*$ holds if and only if $x^*=\sum_kw_kx_k^*$ satisfies $\cA_1^*x^*=\overline\lambda x^*$, and then $w^*B_u=(\mathcal B^*x^*)^*$. For $\lambda\in\sigma_c(\omega_K)$, $\ker(\overline\lambda I-\cA_1^*)\subset\Ran(\Pi_u^*)$, see \cite[Chapter~III, Section~6.6]{Kato}. So the criterion for $(A_u,B_u)$ is $\ker(\overline\lambda I-\cA_1^*)\cap\ker(\mathcal B^*)=\{0\}$ for these $\lambda$, which is \condref{C1} at $\omega_K$ by the proof of Theorem~\ref{thm:stabilizability}. This proves the lemma.
\end{proof}

The next theorem constructs $K$ from $A_u$, $B_u$ and $\ell$. Let $F_K=A_u+\omega_KI$. The gain reflects the points of $\sigma_c(\omega_K)$ in the line $\Re\lambda=-\omega_K$ and keeps the rest of the spectrum.
\begin{framed}
\begin{theorem}\label{thm:mirror}
Let $\omega_K$ be as above and assume \condref{C1} at $\omega_K$. The Lyapunov equation $F_K\Sigma+\Sigma F_K^*=B_uB_u^*$ has a unique solution $\Sigma$, and $\Sigma$ is positive definite. If $A_u=\operatorname{diag}(\lambda^u_k)$, then $\Sigma_{jk}=(B_uB_u^*)_{jk}/(\lambda^u_j+\overline{\lambda^u_k}+2\omega_K)$. The gain $K\in\Lscr(X,\cline^m)$, $Kx=-B_u^*\Sigma^{-1}\ell(x)$, does not depend on the basis $(x_k^*)_{k\le n_u}$, is real and satisfies $Kx_\ph=0$.

(i) The spectrum of $\cA_1+\mathcal BK$ is
\begin{equation*}
\big(\sigma(\cA_1)\setminus\sigma_c(\omega_K)\big)\cup\{-\overline\lambda-2\omega_K\,|\,\lambda\in\sigma_c(\omega_K)\},
\end{equation*}
and $\cA_1+\omega_KI+\mathcal BK$ generates an exponentially stable semigroup on $X_1$.

(ii) For $\mathcal V\in\rline^{m\times m}$ with $\mathcal V+\mathcal V^\top-I>0$, $\cA_1+\omega_KI+\mathcal B\mathcal VK$ generates an exponentially stable semigroup on $X_1$.

(iii) Let $x_1$ be the mild solution of $\dot x_1=\cA_1x_1+\mathcal Bv$ with $x_1(0)=x_1^0\in X_1$ and $v\in L^2_{\rm loc}([0,\infty),\cline^m)$. If $e^{\omega_Kt}\ell(x_1(t))\to0$ as $t\to\infty$, then
\begin{equation}\label{eq:energy}
\int_0^\infty e^{2\omega_Kt}|v(t)|^2\,\dd t\ge\ell(x_1^0)^*\Sigma^{-1}\ell(x_1^0),
\end{equation}
with equality if and only if $v=Kx_1$.
\end{theorem}
\end{framed}
\begin{proof}
By Lemma~\ref{lem:modal} and the choice of $\omega_K$, $\sigma(F_K)\subset\Cp{0}$. So the integral $\Sigma=\int_0^\infty e^{-F_Kt}B_uB_u^*e^{-F_K^*t}\,\dd t$ exists and solves the Lyapunov equation.
Indeed, the integrand decays exponentially, and its derivative is $-F_Ke^{-F_Kt}B_uB_u^*e^{-F_K^*t}-e^{-F_Kt}B_uB_u^*e^{-F_K^*t}F_K^*$. The integral of this derivative over $[0,\infty)$ is $-B_uB_u^*$. If $F_KY+YF_K^*=0$, then $e^{-F_Kt}Ye^{-F_K^*t}$ is constant and tends to $0$, so $Y=0$ and $\Sigma$ is unique. If ${\mathsf a}^*\Sigma {\mathsf a}=\int_0^\infty|B_u^*e^{-F_K^*t}{\mathsf a}|^2\,\dd t$ vanishes, then $B_u^*(F_K^*)^k{\mathsf a}=0$ for all $k\ge0$, so ${\mathsf a}=0$ by the controllability in Lemma~\ref{lem:modal}.
Here the integrand is continuous, and the $k$th derivative of $B_u^*e^{-F_K^*t}{\mathsf a}$ at $t=0$ is $(-1)^kB_u^*(F_K^*)^k{\mathsf a}$. As $A_u=F_K-\omega_KI$, these conditions are ${\mathsf a}^*A_u^kB_u=0$ for all $k\ge0$. Hence $\Sigma>0$. For diagonal $A_u$ the entries of the Lyapunov equation give $\Sigma_{jk}$.

Another basis has the coordinates $\mathsf T\ell$ with an invertible matrix $\mathsf T$. It turns $A_u$, $B_u$ and $\Sigma$ into $\mathsf TA_u\mathsf T^{-1}$, $\mathsf TB_u$ and $\mathsf T\Sigma\mathsf T^*$, which leaves $K$ unchanged.
Indeed, $\mathsf T\Sigma\mathsf T^*$ solves the new Lyapunov equation, so it is the new solution by uniqueness, and $-(\mathsf TB_u)^*(\mathsf T\Sigma\mathsf T^*)^{-1}\mathsf T\ell(x)=Kx$. As $\cA_1$ is real and $\sigma_c(\omega_K)$ is invariant under conjugation, $(\overline{x_k^*})_{k\le n_u}$ is such a basis. It turns $A_u$, $B_u$, $\Sigma$ and, for real $x$, $\ell(x)$ into their conjugates, so $Kx$ is real for real $x$. Also $Kx_\ph=0$ as $\ell(x_\ph)=0$.

\pref{thm:mirror}{i} As $\ell(x)=\ell(\Pi_ux)$ on $X_1$, $K$ vanishes on $X_s$. So $\cA_1+\mathcal BK$ is lower triangular on $X_u\oplus X_s$, with the diagonal blocks $(\cA_1+\Pi_u\mathcal BK)|_{X_u}$ and $\cA_s=\cA_1|_{X_s}$.
Indeed, as $Kx=K\Pi_ux$, for $x\in D(\cA_1)$
\[
(\cA_1+\mathcal BK)x=\big(\cA_1\Pi_ux+\Pi_u\mathcal BK\Pi_ux\big)+\big((I-\Pi_u)\mathcal BK\Pi_ux+\cA_1(I-\Pi_u)x\big).
\]
The first bracket lies in $X_u$ and the second in $X_s$. In the coordinates $\ell$ the first block is $A_u-B_uB_u^*\Sigma^{-1}=-\Sigma F_K^*\Sigma^{-1}-\omega_KI$, by the Lyapunov equation, and its spectrum is the second set in \pref{thm:mirror}{i}.
Here $\ell(\mathcal BKx)=-B_uB_u^*\Sigma^{-1}\ell(x)$ for $x\in X_u$, and the Lyapunov equation gives $B_uB_u^*\Sigma^{-1}=F_K+\Sigma F_K^*\Sigma^{-1}$. For $\lambda$ in the second set, $\lambda I-\cA_1-\mathcal BK$ is not onto. For all other $\lambda$ it is invertible if and only if $\lambda I-\cA_s$ is. As in the proof of Theorem~\ref{thm:stabilizability}, $\sigma(\cA_s)=\sigma(\cA_1)\setminus\sigma_c(\omega_K)$, and for some $\omega'>\omega_K$ this set lies in $\{\Re\lambda<-\omega'\}$ and the growth bound of $\cA_s$ is below $-\omega'$. So the triangular form gives \pref{thm:mirror}{i}.
In detail, an orbit $x_1(t)$ of the semigroup of $\cA_1+\mathcal BK$ is the mild solution of $\dot x_1=\cA_1x_1+\mathcal Bv$ with $v=Kx_1$ by \cite[Chapter~III, Corollary~1.7]{EngelNagel}. So $\ell(x_1(t))=e^{(A_u-B_uB_u^*\Sigma^{-1})t}\ell(x_1(0))$ by Lemma~\ref{lem:modal}, and
\[
(I-\Pi_u)x_1(t)=\Tb_1(t)(I-\Pi_u)x_1(0)+\int_0^t\Tb_1(t-s)(I-\Pi_u)\mathcal BK\Pi_ux_1(s)\,\dd s.
\]
For $\gamma\in(\omega_K,\omega')$ close enough to $\omega_K$, both $\|\Pi_ux_1(t)\|_X$ and the norm of $\Tb_1(t)$ on $X_s$ decay like $e^{-\gamma t}$. So $\|x_1(t)\|_X$ is at most a constant times $(1+t)e^{-\gamma t}\|x_1(0)\|_X$, and $\gamma>\omega_K$ gives the stability.

\pref{thm:mirror}{ii} For $\mathcal VK$, the first block is $F_{\mathcal V}-\omega_KI$ with $F_{\mathcal V}=F_K-B_u\mathcal VB_u^*\Sigma^{-1}$. By the Lyapunov equation,
\begin{equation*}
F_{\mathcal V}^*\Sigma^{-1}+\Sigma^{-1}F_{\mathcal V}=-\Sigma^{-1}B_u(\mathcal V+\mathcal V^\top-I)B_u^*\Sigma^{-1}.
\end{equation*}
Let $F_{\mathcal V}{\mathsf a}=\lambda {\mathsf a}$ with ${\mathsf a}\neq0$. Then $2\Re\lambda\,{\mathsf a}^*\Sigma^{-1}{\mathsf a}\le0$.
To see this, multiply the display by ${\mathsf a}^*$ on the left and by ${\mathsf a}$ on the right, and use that $\mathcal V+\mathcal V^\top-I$ is real symmetric and positive definite. If $\Re\lambda=0$, then $B_u^*\Sigma^{-1}{\mathsf a}=0$ and $F_K{\mathsf a}=\lambda {\mathsf a}$, which is impossible as $\sigma(F_K)\subset\Cp{0}$. So $\Re\lambda<0$, and the proof of \pref{thm:mirror}{i} applies.

\pref{thm:mirror}{iii} Let $\tilde\ell=e^{\omega_Kt}\ell(x_1)$ and $\tilde v=e^{\omega_Kt}v$. Then $\dot{\tilde\ell}=F_K\tilde\ell+B_u\tilde v$ by Lemma~\ref{lem:modal}, so by the Lyapunov equation, a.e.,
\begin{equation*}
\tfrac{\dd}{\dd t}\big(\tilde\ell^*\Sigma^{-1}\tilde\ell\big)=|\tilde v+B_u^*\Sigma^{-1}\tilde\ell|^2-|\tilde v|^2.
\end{equation*}
Indeed, $F_K^*\Sigma^{-1}+\Sigma^{-1}F_K=\Sigma^{-1}B_uB_u^*\Sigma^{-1}$, so the left side is $|B_u^*\Sigma^{-1}\tilde\ell|^2+2\Re(\tilde v^*B_u^*\Sigma^{-1}\tilde\ell)$. As $\tilde\ell(0)=\ell(x_1^0)$, integration over $[0,T]$ gives
\[
\int_0^Te^{2\omega_Kt}|v|^2\,\dd t=\ell(x_1^0)^*\Sigma^{-1}\ell(x_1^0)-\tilde\ell(T)^*\Sigma^{-1}\tilde\ell(T)+\int_0^T|\tilde v+B_u^*\Sigma^{-1}\tilde\ell|^2\,\dd t.
\]
Now let $T\to\infty$. As $\tilde\ell(T)\to0$, this gives \eqref{eq:energy}, with equality if and only if $v=Kx_1$ a.e. This input meets the hypothesis by \pref{thm:mirror}{i}. This proves the theorem.
\end{proof}

As $\Sigma^{-1}$ solves the Riccati equation $F_K^*\Sigma^{-1}+\Sigma^{-1}F_K=\Sigma^{-1}B_uB_u^*\Sigma^{-1}$, $K$ minimizes the cost in \eqref{eq:energy} among all inputs that satisfy the decay condition of \pref{thm:mirror}{iii}. Theorem~\ref{thm:mirror}\pref{thm:mirror}{i} is a classical property of this gain, see \cite[Theorem~3.12]{KwakernaakSivan}, and \pref{thm:mirror}{ii} contains its classical stability margin, see \cite{SafonovAthans}. In \pref{thm:mirror}{ii}, $\mathcal V$ models pump errors, as the plant receives $\mathcal Vv$ for the input $v$. The condition $\mathcal V+\mathcal V^\top-I>0$ holds if each input arrives scaled by a factor above one half.


\section{Observer design and output feedback}\label{sec:est}
\ \ \ The compensator consists of the gain $K$, a copy of the reservoir and an observer for the field. By Lemma~\ref{lem:phase}, adding a multiple of $x_\ph$ to a solution of \eqref{eq:abs} gives a solution with the same input and output. So an observer can find the state only up to such a multiple.
\begin{definition}\label{def:obs}
Let $\omega>0$, and let $\dot z=F_zz+G_1y+G_2v$, $\hat x=H_zz$ be a system on a Hilbert space $Z$, where $F_z$ generates a strongly continuous semigroup and $G_1$, $G_2$ and $H_z$ are bounded. It is an observer with rate $\omega$ for \eqref{eq:abs} if there are $\mathsf M,\e>0$ with the following property. For all $x(0)\in X$, $z(0)\in Z$ and $v\in L^2_{\rm loc}([0,\infty),\cline^m)$, the mild solutions $x$ of \eqref{eq:abs} and $z$ of the observer with $y=\mathcal C_Ix$ satisfy
\[
\|\hat x(t)-x(t)-\theta_ex_\ph\|_X\le \mathsf Me^{-(\omega+\e)t}(\|x(0)\|_X+\|z(0)\|_Z)
\]
for $t\ge0$ and some $\theta_e\in\cline$ independent of $t$.
\end{definition}

\subsection{The reservoir observer}\label{sec:replica}
\begin{framed}
\begin{theorem}\label{thm:replica}
Let $\psi$ and $n$ be the solution of \eqref{eq:psi}--\eqref{eq:bc} given by Proposition~\ref{prop:wp}, with $n^0=n(0)$. Let the reservoir observer $\hat n$ solve $\hat n_t=P-(1+\mathcal I)\hat n$ with the image $\mathcal I$ in \eqref{eq:image}, the pump $P=\sum_jb_ju_j$ and a real $\hat n(0)=\hat n^0\in L^\infty(\Omega)$. Then for all $t\ge0$ and a.e.\ $\xi\in\Omega$
\begin{equation}\label{eq:replicaerr}
\hat n(\xi,t)-n(\xi,t)=\big(\hat n^0(\xi)-n^0(\xi)\big)e^{-t-\int_0^t\mathcal I(\xi,s)\,\dd s},
\end{equation}
so $\|\hat n(t)-n(t)\|_{L^p}\le e^{-t}\|\hat n^0-n^0\|_{L^p}$ for all $p\in[1,\infty]$, all inputs and all solutions. For \eqref{eq:abs} with $y=\mathcal C_Ix$, the observer
\begin{equation}\label{eq:linreplica}
\dot{\hat\rho}=-a\hat\rho-n_*\,y+\sum_jb_jv_j
\end{equation}
gives the error equation $\dot e_\rho=-ae_\rho$ for $e_\rho=\hat\rho-\rho$. Every observer with rate $\omega$, and every system as in Definition~\ref{def:obs} with $H_z\in\Lscr(Z,\Ltwo)$ that satisfies the bound there with $\|H_zz(t)-\rho(t)\|$ on its left side, has $\omega+\e\le1$, also when driven by $y=\mathcal C_\star x$ with $\mathcal C_\star\Pi_R^*$ compact. So the rate $1$ is optimal.
\end{theorem}
\end{framed}

\begin{proof}
\emph{Error.} By Proposition~\ref{prop:wp}, $n=\mathcal N(\psi)$ in \eqref{eq:Ndef}, and $\hat n$ is given by \eqref{eq:Ndef} with $\hat n^0$ in place of $n^0$. That is,
\[
n(t)=e^{-\Gamma_\psi(0,t)}n^0+\int_0^te^{-\Gamma_\psi(s,t)}P(s)\,\dd s,\qquad\hat n(t)=e^{-\Gamma_\psi(0,t)}\hat n^0+\int_0^te^{-\Gamma_\psi(s,t)}P(s)\,\dd s.
\]
So the integral terms cancel in $\hat n-n$. As $\Gamma_\psi(0,t)=t+\int_0^t\mathcal I\,\dd s$, this is \eqref{eq:replicaerr}. Only $\mathcal I$ and $P$ along the solution are used, so it also holds when $u$ is a feedback. As $\mathcal I\ge0$, the bound follows. In the linear case $M_{n_*}\mathcal C_F\eta=n_*y$, so \eqref{eq:linreplica} is \eqref{eq:lin2} for $\hat\rho$, and the error equation follows.

\emph{Optimality.} Suppose that $\omega+\e>1$, and fix $T>0$ with $\mathsf Me^{-(\omega+\e)T}<e^{-T}$. Let $x_k$ be as in the proof of Theorem~\ref{thm:ess} for $\lambda_0=-1$, so $x_k\rightharpoonup0$, $\|x_k\|_X\to1$ and $(\cA+I)x_k\to0$. Let $x(0)=x_k$, $z(0)=0$ and $v=0$. By \cite[Chapter~1, Theorem~2.4]{Pazy} for the semigroup $e^t\Tb(t)$, $x(t)-e^{-t}x_k=e^{-t}\int_0^te^s\Tb(s)(\cA+I)x_k\,\dd s\to0$ uniformly on $[0,T]$. Also $\mathcal C_\star x_k\to0$ as in the proof of Theorem~\ref{thm:limit}, so $y\to0$ uniformly and $\hat x(T)\to0$.
Indeed, $\hat x(T)=H_z\int_0^Te^{F_z(T-s)}G_1y(s)\,\dd s$, as $z(0)=0$ and $v=0$. As $\ip{x_k}{x_\ph}_X\to0$, $\liminf_k\|\Pi_1(\hat x(T)-x(T)-\theta_ex_\ph)\|_X\ge e^{-T}$. But Definition~\ref{def:obs} and $\|\Pi_1\|\le1$ bound this norm by $\mathsf Me^{-(\omega+\e)T}\|x_k\|_X$, whose limit is below $e^{-T}$. This contradiction gives $\omega+\e\le1$. If $H_zz$ estimates $\rho$, the same sequence works, as $\rho(T)-e^{-T}\rho_k\to0$ and $\|\rho_k\|=1$. This proves the theorem.
\end{proof}


\subsection{Observability and detectability of the field}\label{sec:obs}
\ \ \ For $L_F\in\Lscr(\Ltwo,\Ltwo^2)$ and $\hat\rho$ from \eqref{eq:linreplica}, the observer
\begin{equation}\label{eq:fieldobs}
\dot{\hat\eta}=A_F\hat\eta+\beta\hat\rho+L_F\big(\mathcal C_F\hat\eta-y\big)
\end{equation}
has the error $e_\eta=\hat\eta-\eta$ with $\dot e_\eta=(A_F+L_F\mathcal C_F)e_\eta+\beta e_\rho$, by \eqref{eq:lin1} and $y=\mathcal C_F\eta$. By Lemma~\ref{lem:phase}, $A_F\phi_\ph=0=\mathcal C_F\phi_\ph$, so no $L_F$ acts on $\phi_\ph$. The following condition concerns all other slow modes of the field.
\begin{condlist}
\item[{\raisebox{2\baselineskip}[0pt][0pt]{\hypertarget{cond:C2}{}}(C2)}] For every $\lambda\in\clCp{-\omega}$, every $w\in D(A_F)\cap\ker(\mathcal C_F)$ with $(\lambda I-A_F)w\in\operatorname{span}\{\phi_\ph\}$ is a multiple of $\phi_\ph$.
\end{condlist}
Let $\Pi_Y$ be the orthogonal projection of $\Ltwo^2$ onto $Y=\{\phi_\ph\}^\perp$. On $\operatorname{span}\{\phi_\ph\}\oplus Y$, $A_F=\sbm{0&\ell_F\\0&\bar A_F}$ and $\mathcal C_F=[0\ \ \bar{\mathcal C}_F]$. Here $\ell_Fw=\ip{w}{A_F^*\phi_\ph}/\|\phi_\ph\|^2$ is bounded, $\bar A_F=\Pi_YA_F$ on $D(A_F)\cap Y$ and $\bar{\mathcal C}_F=\mathcal C_F|_Y$. As in the proof of Lemma~\ref{lem:riesz}, $(\lambda I-\bar A_F)^{-1}=\Pi_Y(\lambda I-A_F)^{-1}|_Y$ on $\rho(A_F)$, so $\bar A_F$ has compact resolvent and generates the analytic semigroup $\Pi_Ye^{A_Ft}|_Y$. Thus \condref{C2} is $\ker(\lambda I-\bar A_F)\cap\ker(\bar{\mathcal C}_F)=\{0\}$ for $\lambda\in\clCp{-\omega}$, the Hautus criterion for $(\bar{\mathcal C}_F,\bar A_F)$. In words, the image sees every slow mode of the field except the phase shift.

The next result gives \condref{C2} at every rate if $c\neq0$ and at small rates in general. It uses a Poincar\'e inequality with the weight $|\phi|^2$, and its proof shows $\phi\in C^1(\overline\Omega)^2$. Write $\phi=\phi_1+i\phi_2$ and let $\Omega_\phi=\{\xi\in\Omega\mid\phi(\xi)\neq0\}$, $j_\phi=\phi_1\nabla\phi_2-\phi_2\nabla\phi_1$, and let $\mathcal S_\phi$ be the set of all $\varsigma\in L^\infty(\Omega_\phi)\cap H^1_{\rm loc}(\Omega_\phi)$ with $|\phi|\nabla \varsigma\in L^2(\Omega_\phi)$. Let $p_\phi$ be the infimum of $\int_{\Omega_\phi}|\phi|^2|\nabla \varsigma|^2\,\dd\xi$ over $\varsigma\in\mathcal S_\phi$ with $\int_{\Omega_\phi}|\phi|^2\varsigma\,\dd\xi=0$ and $\int_{\Omega_\phi}|\phi|^2|\varsigma|^2\,\dd\xi=1$.
\begin{framed}
\begin{proposition}\label{prop:C2}
Assume that $\phi$ has finitely many zeros in $\Omega$, that the Jacobian $[\nabla\phi_1\ \nabla\phi_2]^\top$ is invertible at each of them, and that the outward normal derivative $\partial_\nu\phi$ does not vanish on $\partial\Omega$. Let $\lambda,h\in\cline$ and $w\in D(A_F)\cap\ker(\mathcal C_F)$ satisfy $(\lambda I-A_F)w=h\phi_\ph$. Then $w=\varsigma\phi_\ph$ on $\Omega_\phi$ for some $\varsigma\in\mathcal S_\phi$, and a.e.\ in $\Omega_\phi$
\begin{align}
\nabla\cdot\big(|\phi|^2\nabla \varsigma\big)&=\frac{d}{c^2+d^2}\,(\lambda \varsigma-h)\,|\phi|^2,\label{eq:E1}\\
j_\phi\cdot\nabla \varsigma&=-\frac{c}{2(c^2+d^2)}\,(\lambda \varsigma-h)\,|\phi|^2.\label{eq:E2}
\end{align}
If $w$ is not a multiple of $\phi_\ph$, then $\lambda$ is real and $\lambda\le-(c^2+d^2)p_\phi/d$. So \condref{C2} holds for every $\omega<(c^2+d^2)p_\phi/d$, where $p_\phi>0$. If $c\neq0$, then \condref{C2} holds for every $\omega$.
\end{proposition}
\end{framed}
\begin{proof}
\emph{The quotient $\varsigma$.} By Lemma~\ref{lem:lin}\pref{lem:lin}{iv}, $w$ and $\phi$ are bounded, so
\[
\Delta w=\Dm^{-1}\big((\lambda-Q)w-h\phi_\ph\big)
\]
and $\Delta\phi$, by \eqref{eq:ss1}, lie in $L^\infty(\Omega)^2$. So $w$ and $\phi$ solve $-\Delta u+u=f$ in $\Hone^2$ with $f\in L^p(\Omega)^2$ for all $p\in(1,\infty)$. These solutions lie in $W^{2,p}(\Omega)^2$ by \cite[Theorem~9.32]{Brezis}, and $\nabla w$ and $\nabla\phi$ are continuous on $\overline\Omega$ by \cite[Corollary~9.14]{Brezis}. Since $\phi^\top w=0$ and $M_i\phi$ is orthogonal to $\phi$ with $|M_i\phi|=|\phi|$, it follows that $w=\varsigma\phi_\ph$ on $\Omega_\phi$ with $\varsigma=(M_i\phi)^\top w/|\phi|^2\in W^{2,p}_{\rm loc}(\Omega_\phi)$.

To see that $\varsigma$ is bounded, let $\xi_0$ be a zero of $\phi$ and $J_0$ the Jacobian of $\phi$ at $\xi_0$. For a unit vector $e$ and $t\to0$, $\phi(\xi_0+te)=tJ_0e+o(t)$, so $\phi^\top w=0$ gives $(J_0e)^\top w(\xi_0)=0$ for all $e$. As $J_0$ is invertible, $w(\xi_0)=0$ and $|w(\xi)|\le C|\xi-\xi_0|\le C'|\phi(\xi)|$ near $\xi_0$. Near $\partial\Omega$, $w=\phi=0$ on $\partial\Omega$ and $\partial_\nu\phi\neq0$ give $|w(\xi)|\le C\operatorname{dist}(\xi,\partial\Omega)\le C'|\phi(\xi)|$. Elsewhere $|\phi|$ is bounded below. So $|\varsigma|=|w|/|\phi|$ is bounded. By the product rule, also $|\phi||\nabla \varsigma|\le|\nabla w|+|\varsigma||\nabla\phi|$ is bounded, and $\varsigma\in\mathcal S_\phi$.

\emph{The equations for $\varsigma$.} As $A_F\phi_\ph=0$ and $M_i$ commutes with $\Dm$, the product rule gives, a.e.\ in $\Omega_\phi$,
\begin{equation*}
(\lambda I-A_F)(\varsigma\phi_\ph)=M_i\Big(\lambda \varsigma\phi-\Dm\big(\phi\Delta \varsigma+2\sum_k\partial_k\varsigma\,\partial_k\phi\big)\Big),
\end{equation*}
so the equation for $w$ is
\[
\Dm(\phi\Delta \varsigma+2\sum_k\partial_k\varsigma\,\partial_k\phi)=(\lambda \varsigma-h)\phi.
\]
Taking Euclidean products with $\phi$ and $M_i\phi$ and using $\Dm=dI+cM_i$, $M_i^\top M_i=I$, $\phi^\top M_i\phi=0$, $\phi^\top\partial_k\phi=\tfrac12\partial_k|\phi|^2$ and $(M_i\phi)^\top\partial_k\phi=(j_\phi)_k=-\phi^\top M_i\partial_k\phi$ gives
\begin{equation*}
\begin{aligned}
d\,\nabla\cdot(|\phi|^2\nabla \varsigma)-2c\,j_\phi\cdot\nabla \varsigma&=(\lambda \varsigma-h)|\phi|^2,\\
c\,\nabla\cdot(|\phi|^2\nabla \varsigma)+2d\,j_\phi\cdot\nabla \varsigma&=0,
\end{aligned}
\end{equation*}
and solving this system gives \eqref{eq:E1} and \eqref{eq:E2}.

\emph{Integral identities.} Now \eqref{eq:E1} is integrated with a cutoff near the zeros of $\phi$ and near $\partial\Omega$. For $\delta>0$ let ${\mathsf c}_\delta=\min\{1,\max\{0,|\phi|^2/\delta-1\}\}$ and $\Omega_\delta=\{\delta<|\phi|^2<2\delta\}$. Then ${\mathsf c}_\delta$ is Lipschitz, vanishes near the zeros of $\phi$ and near $\partial\Omega$, and $\nabla{\mathsf c}_\delta=\delta^{-1}\nabla|\phi|^2$ on $\Omega_\delta$. Multiplying \eqref{eq:E1} by ${\mathsf c}_\delta\bar \varsigma$ and integrating by parts gives
\[
\int_{\Omega_\phi}{\mathsf c}_\delta|\phi|^2|\nabla \varsigma|^2\,\dd\xi+\frac1\delta\int_{\Omega_\delta}|\phi|^2\,\bar \varsigma\,\nabla|\phi|^2\cdot\nabla \varsigma\,\dd\xi=-\frac{d}{c^2+d^2}\int_{\Omega_\phi}{\mathsf c}_\delta|\phi|^2\,\bar \varsigma\,(\lambda \varsigma-h)\,\dd\xi.
\]
As $|\phi|^2<2\delta$ on $\Omega_\delta$, the second integrand with its factor $1/\delta$ is bounded by
\[
4|\varsigma||\nabla\phi|\,|\phi||\nabla \varsigma|\in L^\infty,
\]
and the measure of $\Omega_\delta$ tends to $0$. So the second integral tends to $0$. As ${\mathsf c}_\delta$ increases to $1$ in $\Omega_\phi$ for $\delta\to0$, the first integral converges by monotone convergence and the third by dominated convergence. This gives
\begin{equation}\label{eq:I1}
\int_{\Omega_\phi}|\phi|^2|\nabla \varsigma|^2\,\dd\xi=-\frac{d}{c^2+d^2}\int_{\Omega_\phi}|\phi|^2\,\bar \varsigma\,(\lambda \varsigma-h)\,\dd\xi.
\end{equation}
In the same way, multiplying \eqref{eq:E1} by ${\mathsf c}_\delta$ alone gives the identity $\int_{\Omega_\phi}|\phi|^2(\lambda \varsigma-h)\,\dd\xi=0$.

\emph{The bound on $\lambda$.} The set $\Omega_\phi$ is connected, as $\Omega\subset\rline^2$ is and $\phi$ has finitely many zeros. If $\lambda=0$, then $h=0$ by the last identity, and \eqref{eq:I1} gives $\nabla \varsigma=0$ a.e.\ in $\Omega_\phi$. So $\varsigma$ is constant and $w$ is a multiple of $\phi_\ph$. If $\lambda\neq0$, let $\tilde \varsigma=\varsigma-h/\lambda$. Then $\int_{\Omega_\phi}|\phi|^2\tilde \varsigma\,\dd\xi=0$ by the same identity, so
\[
\int_{\Omega_\phi}|\phi|^2\bar \varsigma\tilde \varsigma\,\dd\xi=\int_{\Omega_\phi}|\phi|^2|\tilde \varsigma|^2\,\dd\xi.
\]
As $\bar \varsigma(\lambda \varsigma-h)=\lambda\bar \varsigma\tilde \varsigma$, \eqref{eq:I1} becomes
\begin{equation*}
\int_{\Omega_\phi}|\phi|^2|\nabla\tilde \varsigma|^2\,\dd\xi=-\frac{d\lambda}{c^2+d^2}\int_{\Omega_\phi}|\phi|^2|\tilde \varsigma|^2\,\dd\xi.
\end{equation*}
If $w$ is not a multiple of $\phi_\ph$, then $\tilde \varsigma\neq0$. So $\lambda$ is real and $-d\lambda/(c^2+d^2)\ge p_\phi$ by the definition of $p_\phi$. Hence no such $\lambda$ lies in $\clCp{-\omega}$ if $\omega<(c^2+d^2)p_\phi/d$.

\emph{The case $c\neq0$.} Let $c\neq0$, $\lambda\neq0$ and $\tilde \varsigma\neq0$, so $\lambda$ is real. By \eqref{eq:E2}, $j_\phi\cdot\nabla\tilde \varsigma=b|\phi|^2\tilde \varsigma$ with $b=-c\lambda/(2(c^2+d^2))$ real and nonzero, so $j_\phi\cdot\nabla|\tilde \varsigma|^p=pb|\phi|^2|\tilde \varsigma|^p$ for $p\ge2$.
Here $\tilde \varsigma$ is continuously differentiable in $\Omega_\phi$ by the first paragraph, and
\[
\nabla|\tilde \varsigma|^p=p|\tilde \varsigma|^{p-2}\Re(\overline{\tilde \varsigma}\,\nabla\tilde \varsigma).
\]
By \eqref{eq:ss1}, $\Delta\phi=(q_1I+q_2M_i)\phi$ with real bounded $q_1$, $q_2$, so $\nabla\cdot j_\phi=(M_i\phi)^\top\Delta\phi=q_2|\phi|^2$. This is multiplied by ${\mathsf c}_\delta$ and integrated by parts, and $\delta\to0$ as before, as $|j_\phi|\le|\phi||\nabla\phi|$ bounds the integrand on $\Omega_\delta$ by $4|\tilde \varsigma|^p|\nabla\phi|^2\in L^\infty$.
In detail, as $\nabla\cdot j_\phi=q_2|\phi|^2$, the integration by parts gives
\[
pb\int_{\Omega_\phi}{\mathsf c}_\delta|\phi|^2|\tilde \varsigma|^p\,\dd\xi=-\int_{\Omega_\phi}{\mathsf c}_\delta q_2|\phi|^2|\tilde \varsigma|^p\,\dd\xi-\frac1\delta\int_{\Omega_\delta}|\tilde \varsigma|^pj_\phi\cdot\nabla|\phi|^2\,\dd\xi.
\]
The last term tends to zero with the measure of $\Omega_\delta$. This gives $p|b|\,\mathsf I_p\le\|q_2\|_{L^\infty}\mathsf I_p$ for $\mathsf I_p=\int_{\Omega_\phi}|\phi|^2|\tilde \varsigma|^p\,\dd\xi$. For $p>\|q_2\|_{L^\infty}/|b|$ this gives $\mathsf I_p=0$, so $\tilde \varsigma=0$, a contradiction. So \condref{C2} holds for every $\omega$.

\emph{The constant $p_\phi$.} It remains to show that $p_\phi>0$. Let $\varsigma\in\mathcal S_\phi$. The identity $\phi^\top\Delta\phi=q_1|\phi|^2$ is multiplied by ${\mathsf c}_\delta|\varsigma|^2$ and integrated by parts, and $\delta\to0$ as before. This gives
\[
\int_{\Omega_\phi}|\nabla(\varsigma\phi)|^2\,\dd\xi=\int_{\Omega_\phi}|\phi|^2(|\nabla\varsigma|^2-q_1|\varsigma|^2)\,\dd\xi,
\]
and $\varsigma\phi\in\Hone^2$, as ${\mathsf c}_\delta\varsigma\phi$ is bounded there.
In detail, $\phi^\top\partial_k\phi=\tfrac12\partial_k|\phi|^2$, so the integration by parts gives
\[
\int_{\Omega_\phi}{\mathsf c}_\delta q_1|\phi|^2|\varsigma|^2\,\dd\xi=-\int_{\Omega_\phi}{\mathsf c}_\delta\big(|\varsigma|^2|\nabla\phi|^2+\Re(\bar \varsigma\,\nabla\varsigma)\cdot\nabla|\phi|^2\big)\,\dd\xi-\frac1{2\delta}\int_{\Omega_\delta}|\varsigma|^2\big|\nabla|\phi|^2\big|^2\,\dd\xi.
\]
The last integrand, with its factor, is at most $4|\varsigma|^2|\nabla\phi|^2$, so the last term tends to zero. This is added to the integral of ${\mathsf c}_\delta$ times
\[
|\nabla(\varsigma\phi)|^2=|\phi|^2|\nabla\varsigma|^2+|\varsigma|^2|\nabla\phi|^2+\Re(\bar \varsigma\,\nabla\varsigma)\cdot\nabla|\phi|^2.
\]
Then $\delta\to0$ gives the identity. Moreover $|\varsigma\phi|\,|\nabla{\mathsf c}_\delta|\le4|\varsigma||\nabla\phi|$ on $\Omega_\delta$. So the functions ${\mathsf c}_\delta\varsigma\phi$, which have compact support in $\Omega_\phi$, are bounded in $\Hone^2$. They converge to $\varsigma\phi$ in $\Ltwo^2$, so $\varsigma\phi$ is their weak limit in $\Hone^2$. Suppose that $p_\phi=0$. Then there are $\varsigma_k\in\mathcal S_\phi$ with $\int_{\Omega_\phi}|\phi|^2\varsigma_k\,\dd\xi=0$, $\|\varsigma_k\phi\|=1$ and $|\phi|\nabla\varsigma_k\to0$ in $L^2(\Omega_\phi)^2$. So $\varsigma_k\phi$ is bounded in $\Hone^2$, and a subsequence converges in $\Ltwo^2$ to some $\tilde u$ with $\|\tilde u\|=1$ by \cite[Theorem~9.16]{Brezis}. Here the identity bounds $\|\nabla(\varsigma_k\phi)\|^2$ by $\int_{\Omega_\phi}|\phi|^2|\nabla\varsigma_k|^2\,\dd\xi+\|q_1\|_{L^\infty}$. On every compact subset of $\Omega_\phi$, $|\phi|$ is bounded below and $\varsigma_k=\phi^\top(\varsigma_k\phi)/|\phi|^2$. So along the subsequence, $\varsigma_k$ converges and $\nabla\varsigma_k\to0$ in $L^2_{\rm loc}(\Omega_\phi)$. As $\Omega_\phi$ is connected, $\varsigma_k$ tends to a constant $\varsigma_0$, and $\tilde u=\varsigma_0\phi$. The zero means give
\[
\varsigma_0\|\phi\|^2=\int_\Omega\phi^\top\tilde u\,\dd\xi=\lim_{k\to\infty}\int_{\Omega_\phi}|\phi|^2\varsigma_k\,\dd\xi=0.
\]
So $\tilde u=0$, which contradicts $\|\tilde u\|=1$. This proves the proposition.
\end{proof}
Without diffraction, \condref{C2} can fail. Let $\mathsf e_1>0$ and $\mathsf e_2$ be eigenfunctions of $-\Delta$ with Dirichlet conditions for its first two eigenvalues $\lambda_1<\lambda_2$. If $c=\alpha_c=\alpha_R=\mu=0$, $W=0$ and $P_*=(1+\mathsf e_1^2)n_*$ with $n_*=1+2d\lambda_1/\kappa$, then $\phi=\mathsf e_1$ satisfies \eqref{eq:ss1}, and $w=(0,\mathsf e_2)$ satisfies $\phi^\top w=0$ and $A_Fw=-d(\lambda_2-\lambda_1)w$, so \condref{C2} fails for $\omega\ge d(\lambda_2-\lambda_1)$.

Now $L_F$ is constructed as $K$ in Section~\ref{sec:modal}. Let $\omega_L\in(0,1)$ be such that no eigenvalue of $\bar A_F$ has real part $-\omega_L$. Let $(w_k)_{k\le n_o}$ be a basis of the span $Y_u$ of the generalized eigenvectors of $\bar A_F$ at its eigenvalues in $\Cp{-\omega_L}$. Let $\bar A_Fw_k=\sum_j(A_o)_{jk}w_j$, $c_k=\mathcal C_Fw_k$ and $F_L=A_o+\omega_LI$.
\begin{framed}
\begin{corollary}\label{cor:est}
Let $\omega\in(0,1)$. An observer with rate $\omega$ exists if and only if \condref{C2} holds. In that case \condref{C2} holds at some $\omega_L\in[\omega,1)$ as above, that is, with $\omega_L$ in place of $\omega$. Then
$F_L^*\Sigma_o+\Sigma_oF_L=[\ip{c_k}{c_j}]_{j,k=1}^{n_o}$ has a unique positive definite solution $\Sigma_o$, with $(\Sigma_o)_{jk}=\ip{c_k}{c_j}/(\overline{\lambda^o_j}+\lambda^o_k+2\omega_L)$ if $\bar A_Fw_k=\lambda^o_kw_k$, and the reservoir observer \eqref{eq:linreplica} with the observer \eqref{eq:fieldobs} and
\[
L_Fy=-\sum_{k=1}^{n_o}\big(\Sigma_o^{-1}[\ip{y}{c_j}]_{j=1}^{n_o}\big)_kw_k
\]
is an observer with rate $\omega$, with $L_F=0$ if $n_o=0$. Here $L_F\in\Lscr(\Ltwo,Y)$ is real and basis independent, and $\sigma(A_F+L_F\mathcal C_F)$ consists of the algebraically simple eigenvalue $0$, the eigenvalues of $\bar A_F$ in $\{\Re\lambda<-\omega_L\}$ and the mirror images $-\overline\lambda-2\omega_L$ of those in $\Cp{-\omega_L}$.
\end{corollary}
\end{framed}
\begin{proof}
\emph{Necessity.} Suppose that \condref{C2} fails. Then some $\lambda\in\clCp{-\omega}$, $h\in\cline$ and $w\in D(A_F)$, not a multiple of $\phi_\ph$, satisfy $\mathcal C_Fw=0$ and $(\lambda I-A_F)w=h\,\phi_\ph$. For $\lambda\neq0$, replacing $w$ by $w-(h/\lambda)\phi_\ph$ gives $h=0$. Let $x_w=(w,0)$. Then $(\lambda I-\cA)x_w=h\,x_\ph$, $\mathcal C_Ix_w=0$ and $\Pi_1x_w\neq0$. After scaling $x_w$ and $h$ by a unimodular number, $\Re \Pi_1x_w\neq0$. Let
\[
x(t)=\Re\big(e^{\lambda t}x_w-h\,t\,x_\ph\big).
\]
As $\cA x_w=\lambda x_w-h\,x_\ph$ and $\cA x_\ph=0$, it follows that
\[
\cA\big(e^{\lambda t}x_w-h\,t\,x_\ph\big)=\lambda e^{\lambda t}x_w-h\,e^{\lambda t}x_\ph.
\]
The derivative of $e^{\lambda t}x_w-h\,t\,x_\ph$ is $\lambda e^{\lambda t}x_w-h\,x_\ph$. The two expressions agree, as $h=0$ or $\lambda=0$. As $\cA$ is real, $x$ is a solution with $v=0$. Its output is $y\equiv0$, as $\mathcal C_Ix_w=0$ and $\mathcal C_Ix_\ph=0$. So every observer with $z(0)=0$ gives $\hat x\equiv0$. As $\Pi_1x_\ph=0$ and $\|\Pi_1\|\le1$, the error $\|\hat x(t)-x(t)-\theta_ex_\ph\|_X$ is at least $\|\Pi_1x(t)\|_X$. This is $e^{\Re\lambda\,t}\|\Re \Pi_1x_w\|_X$ for all $t$ if $\lambda$ is real, and at $t_k=2\pi k/|\Im\lambda|$ otherwise. Definition~\ref{def:obs} bounds the same quantity by a constant times $e^{-(\omega+\e)t}$. As $\Re\lambda\ge-\omega$, this is a contradiction.

\emph{The gain $L_F$.} Now let \condref{C2} hold. As $\bar A_F$ has finitely many eigenvalues in $\clCp{-1}$, for some $\omega_L\in(\omega,1)$ none has real part in $[-\omega_L,-\omega)$. So \condref{C2} holds at $\omega_L$, as its Hautus form can fail only at eigenvalues of $\bar A_F$. As in the proof of Theorem~\ref{thm:stabilizability}, $Y=Y_u\oplus Y_s$, where $Y_s=\ker(\Pi_L)$ for the sum $\Pi_L$ of the Riesz projections of $\bar A_F$ at its eigenvalues in $\Cp{-\omega_L}$, and $\bar A_s=\bar A_F|_{Y_s}$ has growth bound below $-\omega_L$. Let $\Xi {\mathsf a}=\sum_k{\mathsf a}_kw_k$ and $C_o{\mathsf a}=\sum_k{\mathsf a}_kc_k$. So $\Xi$ maps $\cline^{n_o}$ bijectively onto $Y_u$, and $\bar A_F\Xi=\Xi A_o$ by the definition of $A_o$. Moreover $C_o^*y=[\ip{y}{c_j}]_{j=1}^{n_o}$, so $[\ip{c_k}{c_j}]_{j,k}=C_o^*C_o$ and $L_F=-\Xi\Sigma_o^{-1}C_o^*$. The equation for $\Sigma_o$ is $F_L^*\Sigma_o+\Sigma_oF_L=C_o^*C_o$. If $A_o{\mathsf a}=\lambda {\mathsf a}$, $C_o{\mathsf a}=0$ and ${\mathsf a}\neq0$, then $w=\Xi {\mathsf a}\in Y$ is not zero, $\bar A_Fw=\lambda w$ and $\mathcal C_Fw=0$, which violates \condref{C2} at $\omega_L$. So $(C_o,A_o)$ is observable. The proof of Theorem~\ref{thm:mirror}, with $F_L^*$, $C_o^*$ and $\Xi^*$ in place of $F_K$, $B_u$ and $\ell$, gives $\Sigma_o$ and the claims on $L_F$.

\emph{Spectrum and decay.} As $\Ran(L_F)\subset Y_u$, $\bar A_F+L_F\bar{\mathcal C}_F$ is upper triangular on $Y_u\oplus Y_s$, with diagonal blocks
\begin{equation*}
\Xi(A_o-\Sigma_o^{-1}C_o^*C_o)\Xi^{-1}=-\Xi\Sigma_o^{-1}(F_L^*+\omega_LI)\Sigma_o\Xi^{-1}
\end{equation*}
and $\bar A_s$.
This uses $\Sigma_o^{-1}C_o^*C_o=F_L+\Sigma_o^{-1}F_L^*\Sigma_o$, which is the equation for $\Sigma_o$ multiplied by $\Sigma_o^{-1}$. So, as in the proof of Theorem~\ref{thm:mirror}\pref{thm:mirror}{i}, the spectrum of $\bar A_F+L_F\bar{\mathcal C}_F$ is as stated, and its semigroup decays at a rate above $\omega_L$. As $L_F\mathcal C_F\phi_\ph=0$ and $\Ran(L_F)\subset Y$, $A_F+L_F\mathcal C_F=\sbm{0&\ell_F\\0&\bar A_F+L_F\bar{\mathcal C}_F}$, and $0$ is algebraically simple. The error equations are triangular.
Indeed, write $e_\eta=\theta_o\phi_\ph+w$ with $w=\Pi_Ye_\eta$. Then
\[
\dot w=(\bar A_F+L_F\bar{\mathcal C}_F)w+\Pi_Y\beta e_\rho,\qquad\dot\theta_o=\ell_Fw+\ip{\beta e_\rho}{\phi_\ph}/\|\phi_\ph\|^2,\qquad\dot e_\rho=-ae_\rho.
\]
So $e_\rho$ decays at rate $1>\omega$ and $\Pi_Ye_\eta$ at a rate above $\omega$. The component of $e_\eta$ along $\phi_\ph$ converges at such a rate, as its derivative decays at such a rate. This is the bound of Definition~\ref{def:obs} and proves the corollary.
\end{proof}

\subsection{Separation principle}\label{sec:sep}
\begin{framed}
\begin{theorem}\label{thm:sep}
Let $\omega\in(0,1)$, let $K\in\Lscr(X,\cline^m)$ be real with $Kx_\ph=0$ such that $\cA_{\omega,1}+\mathcal BK$ generates an exponentially stable semigroup on $X_1$, and let $L_F$ be real such that $A_F+L_F\mathcal C_F$ has the algebraically simple eigenvalue $0$ and its other eigenvalues in $\{\Re\lambda<-\omega\}$. Then the reservoir observer \eqref{eq:linreplica}, the observer \eqref{eq:fieldobs} and $v=K(\hat\eta,\hat\rho)$, of the form \eqref{eq:gencomp}, solve Problem~\ref{prob:stab}. In the coordinates $(x,e_\eta,e_\rho)$ the closed loop generator is block triangular with diagonal blocks $\cA+\mathcal BK$, $A_F+L_F\mathcal C_F$ and $-M_a$. Problem~\ref{prob:stab} is solvable by some compensator \eqref{eq:gencomp} if and only if \condref{C1} and \condref{C2} hold, and then $K$ and $L_F$ as above exist.
\end{theorem}
\end{framed}

\begin{proof}
\emph{Triangular form.} Let $e=(e_\eta,e_\rho)$, so $(\hat\eta,\hat\rho)=x+e$ and $v=Kx+Ke$. By \eqref{eq:linreplica}, \eqref{eq:fieldobs} and \eqref{eq:abs},
\begin{align*}
\dot x&=(\cA+\mathcal BK)x+\mathcal BKe,\\
\dot e_\eta&=(A_F+L_F\mathcal C_F)e_\eta+\beta e_\rho,\\
\dot e_\rho&=-ae_\rho.
\end{align*}
This is the triangular structure.
The computation is for classical solutions. The change of coordinates is bounded with a bounded inverse, so the general case follows by density.

\emph{Decay of the error.} Let $\mathcal G=A_F+L_F\mathcal C_F$, and let $\Pi_0$ be its Riesz projection at $0$. Its range is $\operatorname{span}\{\phi_\ph\}$, as $0$ is simple and $\mathcal G\phi_\ph=0$. Write $e_\eta=\theta_o(t)\phi_\ph+e_{\eta,1}$ with $e_{\eta,1}=(I-\Pi_0)e_\eta$. By Lemma~\ref{lem:AF} and \cite[Chapter~3, Corollary~2.2]{Pazy}, $\mathcal G$ has compact resolvent and generates an analytic semigroup. So finitely many of its eigenvalues lie in $\clCp{-\omega-1}$, as in the proof of Corollary~\ref{cor:finite}. Hence the part of $\mathcal G$ in $\Ran(I-\Pi_0)$ has its growth bound below $-\omega$ by \cite[Chapter~IV, Corollary~3.12]{EngelNagel}. Moreover $e_\rho(t)=e^{-M_at}e_\rho(0)$ with $\|e^{-M_at}\|\le e^{-t}$, and
\[
e_{\eta,1}(t)=e^{\mathcal Gt}(I-\Pi_0)e_\eta(0)+\int_0^te^{\mathcal G(t-s)}(I-\Pi_0)\beta e_\rho(s)\,\dd s.
\]
So $e_{\eta,1}$ decays at a rate above $\omega$. As $\mathcal G\Pi_0=0$, $\dot\theta_o\phi_\ph=\Pi_0\beta e_\rho$, so $\theta_o$ converges to some $\theta_{o,\infty}$ at rate $1$.

\emph{Decay of the state.} As $Kx_\ph=0$, $Ke=K(e_{\eta,1},e_\rho)$ decays at a rate above $\omega$. By Lemma~\ref{lem:riesz}, $x_1=\Pi_1x$ solves $\dot x_1=(\cA_1+\mathcal BK)x_1+\mathcal BKe$. The semigroup of $\cA_1+\mathcal BK$ decays at a rate above $\omega$ by the choice of $K$. So $x_1$ decays at such a rate by the variation of constants formula. By \eqref{eq:reduced}, $\theta=\ip{x}{x_\ph}_X/\|x_\ph\|_X^2$ satisfies $\dot\theta=\ell_\ph x_1$ and converges to some $\theta_\infty$ at the same rate. Let $\hat x=x+e$. Then $x(t)-\theta_\infty x_\ph$ and $\hat x(t)-(\theta_\infty+\theta_{o,\infty})x_\ph$ decay at a rate above $\omega$, with bounds linear in the data, which is \eqref{eq:goal}.

\emph{Necessity.} If \condref{C1} fails, $x^*$ from the proof of Theorem~\ref{thm:stabilizability} satisfies $\cA^*x^*=\overline\lambda x^*$, $\mathcal B^*x^*=0$ and $\ip{x_\ph}{x^*}_X=0$. Along a closed loop solution of any compensator, $x$ is the mild solution of \eqref{eq:abs} with the continuous input $v=Hx_c+H_0\mathcal C_Ix$.
This follows from \cite[Chapter~III, Corollary~1.7]{EngelNagel}, as \eqref{eq:genAcl} is a bounded perturbation of $\operatorname{diag}(\cA,F)$. So by \eqref{eq:weak}, ${\mathsf q}(t)=\ip{x(t)}{x^*}_X$ satisfies $\dot {\mathsf q}=\lambda {\mathsf q}$. As $\ip{x_\ph}{x^*}_X=0$, a real $x(0)$ with ${\mathsf q}(0)\neq0$ gives
\[
|\ip{x(t)-\theta_\infty x_\ph}{x^*}_X|=|{\mathsf q}(t)|=e^{\Re\lambda\,t}|{\mathsf q}(0)|.
\]
By \eqref{eq:goal}, the left side is at most a constant times $e^{-(\omega+\e)t}$. This is a contradiction, since $\Re\lambda\ge-\omega$. If \condref{C2} fails, let $x$ be the solution with $y\equiv0$ of the proof of Corollary~\ref{cor:est}. With $x_c\equiv0$ it is a closed loop solution of every compensator \eqref{eq:gencomp}, as then $v\equiv0$. Moreover $\|x(t)-\theta_\infty x_\ph\|_X\ge\|\Pi_1x(t)\|_X$, which at the times used there does not decay at a rate above $\omega$. Conversely, let \condref{C1} and \condref{C2} hold. Theorem~\ref{thm:mirror} with $\omega_K$ such that $\sigma_c(\omega_K)=\sigma_c(\omega)$ gives $K$, and Corollary~\ref{cor:est} gives $L_F$. This proves the theorem.
\end{proof}

The observer \eqref{eq:fieldobs} is infinite dimensional. It is now replaced by a Galerkin approximation of sufficiently large order. Let $(\lambda_k)_{k\in\nline}$ be the eigenvalues of $-\Delta$ with Dirichlet conditions and $(\mathsf e_k)_{k\in\nline}$ a real orthonormal basis of eigenfunctions. Let $\Pi_N$ be the orthogonal projection of $\Ltwo^2$ onto $F_N=\{\sum_{k\le N}{\mathsf a}_k\mathsf e_k\,|\,{\mathsf a}_k\in\cline^2\}$, a real subspace of dimension $2N$. It commutes with $\Dm\Delta$, and $\|(I-\Pi_N)z\|\le\lambda_{N+1}^{-1}\|\Delta z\|$ for $z\in(\Htwo)^2$ by the proof of Lemma~\ref{lem:lin}.

Let $K$ and $L_F$ be as in Theorem~\ref{thm:sep}, and write $K(\eta,\rho)=K_F\eta+K_R\rho$. Let $\mathcal J=Q+L_F\mathcal C_F$ and $\mathcal G=A_F+L_F\mathcal C_F=\Dm\Delta+\mathcal J$, and let $\mathcal G_N=\Pi_N\mathcal G|_{F_N}$ be the Galerkin approximation of $\mathcal G$. For $\kappa_o>\omega$ fix $\omega'\in(\omega,\min\{1,\kappa_o\})$ such that the nonzero points of $\sigma(\cA+\mathcal BK)$ and $\sigma(\mathcal G)$ have real parts below $-\omega'$. Such $\omega'$ exist by \eqref{eq:block}, the choice of $K$ and $L_F$ and the proof of Theorem~\ref{thm:sep}. Suppose that $\mathcal G_N$ has exactly one eigenvalue $\nu_N$ in $\clCp{-\omega'}$ and that it is algebraically simple. As $\mathcal G_N$ is real, so are $\nu_N$ and its Riesz projection. Here $\nu_N$ approximates the eigenvalue $0$, and the observer moves it to $-\kappa_o$. Let $\phi_{\ph,N}$ and $\phi_{\ph,N}^*$ be eigenvectors of $\mathcal G_N$ and $\mathcal G_N^*$ at $\nu_N$ with $\ip{\phi_{\ph,N}}{\phi_{\ph,N}^*}=1$, and let
\begin{align*}
\tilde{\mathcal G}_N&=\mathcal G_N-(\nu_N+\kappa_o)\,\phi_{\ph,N}\ip{\cdot}{\phi_{\ph,N}^*},\\
\mathcal J_N&=\Pi_N\mathcal J(I-\Pi_N)+(\nu_N+\kappa_o)\,\phi_{\ph,N}\ip{\cdot}{\phi_{\ph,N}^*},\\
\Theta_N(\lambda)&=-K_F\big[I-\Pi_N+(\lambda I-\tilde{\mathcal G}_N)^{-1}\mathcal J_N\big]\Pi_FR_K(\lambda)\mathcal B,
\end{align*}
where $R_K(\lambda)=(\lambda I-\cA-\mathcal BK)^{-1}$. The $m\times m$ matrix $\Theta_N(\lambda)$ measures the effect of the truncation on the closed loop.

\begin{framed}
\begin{theorem}\label{thm:fd}
Let $K$ and $L_F$ be as in Theorem~\ref{thm:sep} and $\kappa_o$ and $\omega'$ as above. Suppose that (a)~$\mathcal G_N$ has exactly one eigenvalue in $\clCp{-\omega'}$, it is algebraically simple, and (b)~$\|\Theta_N(\lambda)\|<1$ if $\Re\lambda=-\omega'$. Then the reservoir observer \eqref{eq:linreplica}, the observer
\begin{equation}\label{eq:fdobs}
\dot{\hat\eta}_N=\tilde{\mathcal G}_N\hat\eta_N+\Pi_N(\beta\hat\rho-L_Fy)
\end{equation}
on $F_N$ and $v=K_F\hat\eta_N+K_R\hat\rho$ solve Problem~\ref{prob:stab} with $x_{c,\infty}=0$. Moreover (a) and (b) hold for all sufficiently large $N$.
\end{theorem}
\end{framed}
\begin{proof}
\emph{Error coordinates.} Let (a) and (b) hold. The compensator has the form \eqref{eq:gencomp} with the state $(\hat\eta_N,\hat\rho)$ and $H_0=0$. It is real, as $\phi_{\ph,N}\ip{\cdot}{\phi_{\ph,N}^*}$ is the Riesz projection of the real matrix $\mathcal G_N$ at the real point $\nu_N$. Let $e_N=\hat\eta_N-\Pi_N\eta$ and $e_\rho=\hat\rho-\rho$. The map from $(x,\hat\eta_N,\hat\rho)$ to $(e_N,x,e_\rho)$ is bounded with a bounded inverse, and it respects the domains of the generators. So it suffices to compute with classical solutions, and the general case follows by density. By \eqref{eq:lin1}, $\Pi_N\eta_t=\Dm\Delta\Pi_N\eta+\Pi_N(Q\eta+\beta\rho)$. By the definition of $\tilde{\mathcal G}_N$,
\[
\tilde{\mathcal G}_N\Pi_N\eta=\Dm\Delta\Pi_N\eta+\Pi_N\mathcal J\Pi_N\eta-(\nu_N+\kappa_o)\,\phi_{\ph,N}\ip{\Pi_N\eta}{\phi_{\ph,N}^*}.
\]
As $\phi_{\ph,N}^*\in F_N$, $\ip{\Pi_N\eta}{\phi_{\ph,N}^*}=\ip{\eta}{\phi_{\ph,N}^*}$. So by the definition of $\mathcal J_N$,
\[
\tilde{\mathcal G}_N\Pi_N\eta=\Dm\Delta\Pi_N\eta+\Pi_N\mathcal J\eta-\mathcal J_N\eta.
\]
The equation for $\Pi_N\eta$ is subtracted from \eqref{eq:fdobs} with $y=\mathcal C_F\eta$. With $\mathcal J=Q+L_F\mathcal C_F$ this gives
\[
\dot e_N=\tilde{\mathcal G}_Ne_N+\tilde{\mathcal G}_N\Pi_N\eta-\Dm\Delta\Pi_N\eta-\Pi_N\mathcal J\eta+\Pi_N\beta e_\rho=\tilde{\mathcal G}_Ne_N-\mathcal J_N\eta+\Pi_N\beta e_\rho.
\]
In the plant, $v-Kx=K_F(\hat\eta_N-\eta)+K_Re_\rho$ and $\hat\eta_N-\eta=e_N-(I-\Pi_N)\eta$. Altogether
\begin{align*}
\dot e_N&=\tilde{\mathcal G}_Ne_N-\mathcal J_N\eta+\Pi_N\beta e_\rho,\qquad\dot e_\rho=-ae_\rho,\\
\dot x&=(\cA+\mathcal BK)x+\mathcal B\big(K_Fe_N-K_F(I-\Pi_N)\eta+K_Re_\rho\big).
\end{align*}
The error $e_\rho$ decays at the rate $1>\omega'$ and only drives the other two equations. Without $e_\rho$, $(e_N,x)$ evolves on $F_N\times X$ with the generator $\mathcal M=\mathcal M_0+\mathcal B_e\mathcal C_e$, where
\[
\mathcal M_0=\bbm{\tilde{\mathcal G}_N&-\mathcal J_N\Pi_F\\0&\cA+\mathcal BK},\qquad\mathcal B_ev=\bbm{0\\\mathcal Bv},\qquad\mathcal C_e\bbm{e\\x}=K_Fe-K_F(I-\Pi_N)\Pi_Fx.
\]
As $\mathcal M_0$ is triangular, $(\lambda I-\mathcal M_0)^{-1}\mathcal B_ev=(e,x)$ with
\[
x=R_K(\lambda)\mathcal Bv,\qquad e=-(\lambda I-\tilde{\mathcal G}_N)^{-1}\mathcal J_N\Pi_Fx.
\]
So $\mathcal C_e(\lambda I-\mathcal M_0)^{-1}\mathcal B_e=\Theta_N(\lambda)$.

\emph{The eigenvalue $0$.} The eigenvalues of $\tilde{\mathcal G}_N$ are $-\kappa_o$ and those of $\mathcal G_N$ except $\nu_N$. So by (a) and the choice of $\omega'$, the only point of $\sigma(\mathcal M_0)$ in $\clCp{-\omega'}$ is $0$. By the choice of $K$, $0\in\rho(\cA_1+\mathcal BK)$. As $Kx_\ph=0$, \eqref{eq:block} shows that $0$ is an algebraically simple eigenvalue of $\cA+\mathcal BK$. As $0\in\rho(\tilde{\mathcal G}_N)$ and $\mathcal M_0$ is triangular, it is also an algebraically simple eigenvalue of $\mathcal M_0$. Let $z_0=(-\Pi_N\phi_\ph,x_\ph)$. By Lemma~\ref{lem:phase}, $x=x_\ph$, $\hat\eta_N=0$, $\hat\rho=0$ is a stationary closed loop solution, with $y=0$ and $v=0$. Its error coordinates are $e_N=-\Pi_N\phi_\ph$ and $e_\rho=0$, so $\mathcal Mz_0=0$. Moreover
\[
\mathcal C_ez_0=-K_F\Pi_N\phi_\ph-K_F(I-\Pi_N)\phi_\ph=-K_F\phi_\ph=-Kx_\ph=0.
\]
So also $\mathcal M_0z_0=\mathcal Mz_0-\mathcal B_e\mathcal C_ez_0=0$. Hence the Riesz projection $\mathcal P_0$ of $\mathcal M_0$ at $0$ has the range $\operatorname{span}\{z_0\}$, and $\mathcal C_e\mathcal P_0=0$. Near $0$, $R_0(\lambda)=(\lambda I-\mathcal M_0)^{-1}$ is $\lambda^{-1}\mathcal P_0$ plus a holomorphic function.
This is the Laurent expansion at a simple pole, see \cite[Chapter~III, Section~6.5]{Kato}. So $\mathcal C_eR_0$ and $\Theta_N$ are holomorphic near every point of $\clCp{-\omega'}$.

\emph{Small gain.} By Theorem~\ref{thm:semigroup} and \cite[Chapter~3, Corollary~2.2]{Pazy}, $\mathcal M_0$ and $\mathcal M$ generate analytic semigroups, as bounded perturbations of $\operatorname{diag}(\tilde{\mathcal G}_N,\cA)$. So $\Theta_N(\lambda)\to0$ as $|\lambda|\to\infty$ in $\clCp{-\omega'}$.
Indeed, the resolvent of the generator of an analytic semigroup is at most a constant times $1/|\lambda|$ for large $|\lambda|$ in this half plane, see \cite[Chapter~2, Theorem~5.2]{Pazy}. By (b), continuity and this decay, $\mathsf g=\sup_{\Re\lambda=-\omega'}\|\Theta_N(\lambda)\|<1$. For unit vectors $\mathsf a,\mathsf b\in\cline^m$, the function $\mathsf a^*\Theta_N\mathsf b$ is holomorphic near $\clCp{-\omega'}$. The maximum modulus principle on half disks around $-\omega'$ of growing radius gives $|\mathsf a^*\Theta_N(\lambda)\mathsf b|\le\mathsf g$ on $\clCp{-\omega'}$. So $\|\Theta_N\|\le\mathsf g<1$ there. So $I-\Theta_N$ is invertible, and for $\lambda\neq0$
\begin{equation*}
(\lambda I-\mathcal M)^{-1}=R_0(\lambda)+R_0(\lambda)\mathcal B_e\big(I-\Theta_N(\lambda)\big)^{-1}\mathcal C_eR_0(\lambda).
\end{equation*}
To check this, write $\lambda I-\mathcal M=(\lambda I-\mathcal M_0)-\mathcal B_e\mathcal C_e$ and $\Theta_N=\mathcal C_eR_0\mathcal B_e$. Then $\lambda I-\mathcal M$ times the right side is
\[
I+\mathcal B_e\big[(I-\Theta_N)^{-1}-I-\Theta_N(I-\Theta_N)^{-1}\big]\mathcal C_eR_0=I,
\]
as the bracket vanishes. The product in the other order is computed in the same way.
Hence $\sigma(\mathcal M)\cap\clCp{-\omega'}\subset\{0\}$. Near $0$, $(I-\Theta_N)^{-1}\mathcal C_eR_0$ is holomorphic, as $\mathcal C_eR_0$ is. So in each term on the right side only the factor $R_0(\lambda)$ on the left has a pole at $0$. This pole is simple, and its residue is $\mathcal P_0$ times a bounded operator. So $0$ is at most a simple pole of $(\lambda I-\mathcal M)^{-1}$, and its residue, the Riesz projection $\mathcal P$ of $\mathcal M$ at $0$, has its range in $\Ran(\mathcal P_0)=\operatorname{span}\{z_0\}$. As $\mathcal Mz_0=0$, $(\lambda I-\mathcal M)^{-1}z_0=\lambda^{-1}z_0$, so $\mathcal Pz_0=z_0$. Hence $\mathcal P$ has rank one, and $0$ is an algebraically simple eigenvalue of $\mathcal M$. On the complementary spectral subspace the growth bound of $\mathcal M$ is at most $-\omega'$ by \cite[Chapter~IV, Corollary~3.12]{EngelNagel}.

\emph{Convergence.} Now the input $e_\rho$ is added. It enters through a bounded operator and decays at the rate $1$. Fix $\alpha\in(\omega,\omega')$. On the complementary subspace the semigroup of $\mathcal M$ is bounded by a constant times $e^{-\alpha t}$, and $\int_0^te^{-\alpha(t-s)}e^{-s}\,\dd s\le e^{-\alpha t}/(1-\alpha)$. So by variation of constants the component of $(e_N,x)$ in this subspace decays at the rate $\alpha$. The derivative of the component along $z_0$ depends only on $e_\rho$, so it converges to some $\theta_\infty z_0$ at the rate $1$.
Indeed, as $\mathcal M\mathcal P=0$, $\mathcal P(e_N,x)$ is the integral of a bounded linear function of $e_\rho$, and $\|e_\rho(t)\|\le e^{-t}\|e_\rho(0)\|$. Hence $x-\theta_\infty x_\ph$, $\hat\eta_N=e_N+\Pi_N\eta$ and $\hat\rho=\rho+e_\rho$ decay at a rate above $\omega$, with bounds linear in the data. This is \eqref{eq:goal} with $x_{c,\infty}=0$.

\emph{Large $N$.} It remains to show that (a) and (b) hold for large $N$. Let $r\in(0,\omega')$ and $\Omega_r=\{\Re\lambda\ge-\omega',\ |\lambda|\ge r\}\subset\rho(\mathcal G)$. By Lemma~\ref{lem:galerkin} with $U=\Omega_r$ and $\mathcal H=\mathcal J$, for $N$ large, $\Omega_r\subset\rho(\mathcal G_N)$, $(\lambda I-\mathcal G_N)^{-1}$ is bounded on $\Omega_r$ uniformly in $N$, and $(\lambda I-\mathcal G_N)^{-1}\Pi_N\to(\lambda I-\mathcal G)^{-1}$ uniformly on $\Omega_r$.
The lemma applies, as $\mathcal S(\lambda)=\lambda I-\mathcal G$ is invertible on $\Omega_r$ by the choice of $\omega'$. So the Riesz projection $\Pi_{0,N}$ of $\mathcal G_N$ in $\{|\lambda|<r\}$, composed with $\Pi_N$, converges in norm to the rank one Riesz projection of $\mathcal G$ at $0$, with range $\operatorname{span}\{\phi_\ph\}$.
Indeed, these projections are integrals of the resolvents over the circle $|\lambda|=r$, which lies in $\Omega_r$. For $N$ large the two projections differ in norm by less than one. So $\Pi_{0,N}\Pi_N$, and hence $\Pi_{0,N}$, has rank one by \cite[Chapter~I, Section~4.6]{Kato}. As $\Omega_r\subset\rho(\mathcal G_N)$, this is (a).

For (b), one may take $\phi_{\ph,N}=\Pi_{0,N}\Pi_N\phi_\ph\to\phi_\ph$, as $\Theta_N$ does not depend on the scaling of $\phi_{\ph,N}$. Then $\|\phi_{\ph,N}^*\|=\|\Pi_{0,N}\Pi_N\|/\|\phi_{\ph,N}\|$ is bounded in $N$, as $\Pi_{0,N}\Pi_N=\phi_{\ph,N}\ip{\cdot}{\phi_{\ph,N}^*}$. Let $\Re\lambda=-\omega'$. Then $(\lambda I-\tilde{\mathcal G}_N)^{-1}$ is $(\lambda+\kappa_o)^{-1}$ on $\phi_{\ph,N}$, with $|\lambda+\kappa_o|\ge\kappa_o-\omega'>0$, and $(\lambda I-\mathcal G_N)^{-1}$ on $\Ran(I-\Pi_{0,N})$. So it is bounded uniformly in $N$ and $\lambda$. The operator $\mathcal J_N$ has two parts. The first one is $\Pi_N\mathcal J(I-\Pi_N)$. The second one maps into $\operatorname{span}\{\phi_{\ph,N}\}$, where $(\lambda I-\tilde{\mathcal G}_N)^{-1}$ is the factor $(\lambda+\kappa_o)^{-1}$. It is bounded uniformly in $N$, as $|\nu_N|<r$ and $\|\phi_{\ph,N}^*\|$ is bounded. So for a constant $\mathsf C_{13}$
\[
\|\Theta_N(\lambda)\|\le\mathsf C_{13}\|(I-\Pi_N)\Pi_FR_K(\lambda)\mathcal B\|+\mathsf C_{13}|K_F\phi_{\ph,N}|\,\|R_K(\lambda)\mathcal B\|.
\]
As $\cA+\mathcal BK$ generates an analytic semigroup, $\lambda R_K(\lambda)$ is bounded on the line $\Re\lambda=-\omega'$, and so is $\Delta\Pi_FR_K(\lambda)$, by the equivalence of norms in Lemma~\ref{lem:AF}. So the first term is at most a constant times $\lambda_{N+1}^{-1}$.
Indeed, $\|(I-\Pi_N)z\|\le\lambda_{N+1}^{-1}\|\Delta z\|$ for $z=\Pi_FR_K(\lambda)\mathcal Bv$. Also $K_F\phi_{\ph,N}\to K_F\phi_\ph=Kx_\ph=0$. Hence $\sup_{\Re\lambda=-\omega'}\|\Theta_N(\lambda)\|\to0$ as $N\to\infty$, and (b) holds for $N$ large. This proves the theorem.
\end{proof}

For a given $N$, the supremum in (b) can be estimated by a frequency sweep of an $m\times m$ matrix, see Section~\ref{sec:num}. Such an estimate is not a proof of (b). Condition (b) is sufficient but not necessary. The field equation has no input, so only the reservoir observer needs the pump. If it uses the measured pump, pump errors do not disturb the estimates.

\noindent\refstepcounter{algo}\label{alg:design}\textbf{Algorithm~\thealgo.} Steps 1 to 4 are done offline on a discretization, with adjoints in the discrete $L^2$ inner products.

\emph{Step~1, slow modes.} Compute a stationary state and check \condref{H1}. Form $\cA_1=\Pi_1\cA$ and $\bar A_F=\Pi_YA_F$. The projections remove $x_\ph$ and $\phi_\ph$. Do not delete the eigenvalue closest to $0$ instead, as it can belong to another mode. Choose $\omega_K$ and $\omega_L$ in $[\omega,1)$ so that $-\omega_K$ and $-\omega_L$ lie in gaps between the real parts of the eigenvalues of $\cA_1$ and of $\bar A_F$, respectively.

\emph{Step 2, gain.} Compute a basis of $\Ran(\Pi_u^*)$, the invariant subspace of $\cA_1^*$ for the $n_u$ eigenvalues in $\Cp{-\omega_K}$, for instance from an ordered real Schur form. Compute $A_u$, $\ell$ and $B_u$, and then $\Sigma$ and $K$ by Theorem~\ref{thm:mirror}.

\emph{Step 3, observer.} Compute a basis $(w_k)$ of $Y_u$, the invariant subspace of $\bar A_F$ for the $n_o$ eigenvalues in $\Cp{-\omega_L}$, and then $A_o$, $c_k$, $\Sigma_o$ and $L_F$ by Corollary~\ref{cor:est}. For the discrete model, $\Sigma>0$ is \condref{C1} at $\omega_K$ and $\Sigma_o>0$ is \condref{C2} at $\omega_L$. If $\Sigma$ or $\Sigma_o$ is nearly singular, the pump acts on, or the image shows, some combination of slow modes only weakly, or the basis is badly scaled. Then rescale the basis, change the pump shapes or reduce $\omega$.

\emph{Step 4, order.} Choose $\kappa_o$ and $\omega'$ as in Theorem~\ref{thm:fd}, and $N$ such that (a) holds and the estimated supremum in (b) is clearly below one. Check that the closed loop spectrum without the simple eigenvalue $0$ lies in $\{\Re\lambda<-\omega\}$.

\emph{Online.} Run the reservoir observer of Theorem~\ref{thm:replica} with the image and the measured pump, and \eqref{eq:fdobs} with $\hat\rho=\hat n-n_*$ and $y=\mathcal I-|\phi|^2$. Apply $u=u_*+K_F\hat\eta_N+K_R\hat\rho$.


\subsection{The nonlinear closed loop}\label{sec:nl}
\ \ \ Consider the compensator of Theorem~\ref{thm:fd} with the nonlinear model. Let $\chi(t)=e^{i\mu t}\psi(t)$, $\hat\rho=\hat n-n_*$ and $v=K_F\hat\eta_N+K_R\hat\rho$. With $u=u_*+v$ the plant and the reservoir observer read
\begin{equation}\label{eq:nlcl}
\begin{aligned}
\chi_t&=(d+ic)\Delta\chi+\tfrac\kappa2(n-1)\chi+i\mu\chi-i\big(W+\alpha_c|\chi|^2+\alpha_Rn\big)\chi,\\
n_t&=P-(1+|\chi|^2)n,\\
\hat n_t&=P-(1+|\chi|^2)\hat n,
\end{aligned}
\end{equation}
with $\chi=0$ on $\partial\Omega$, since $\mathcal I=|\psi|^2=|\chi|^2$. The closed loop consists of \eqref{eq:nlcl} and the observer \eqref{eq:fdobs} driven by $\hat\rho$ and $y=|\chi|^2-|\phi|^2$. Its state is $\mathbf z=(\chi,n,\hat n,\hat\eta_N)$. By \eqref{eq:ss1} and $P_*=an_*$, $\mathbf z_0=(\phi,n_*,n_*,0)$ is an equilibrium. By the phase invariance, so is $\mathbf z_\theta=(e^{i\theta}\phi,n_*,n_*,0)$ for every $\theta\in\rline$.

As the nonlinear terms are not differentiable on $\Ltwo\times\Ltwo$, a stronger topology is used. Fix $p\in(2,\infty)$. Let $\mathsf E_0$ and $\mathsf E_1$ consist of the $\mathbf z$ in $\Ltwo\times\Ltwo\times\Ltwo\times F_N$ and in $(\Htwo)\times\Ltwo\times\Ltwo\times F_N$, respectively, with real $n$, $\hat n$ and $\hat\eta_N$, regarded as real Banach spaces. Let $\mathcal Z_p=(\mathsf E_0,\mathsf E_1)_{1-1/p,p}$ be the real interpolation space, the set of $\mathbf z$ in $\mathcal W_p\times\Ltwo\times\Ltwo\times F_N$ with the same real components, where $\mathcal W_p=(\Ltwo,\Htwo)_{1-1/p,p}$.

\begin{framed}
\begin{theorem}\label{thm:nl}
Let $K$, $L_F$, $\kappa_o$ and $\omega'$ be as in Theorem~\ref{thm:fd} and let $N$ satisfy (a) and (b). There are $r_1>0$, $\e>0$ and $\mathsf M\ge1$, depending on $N$ and $p$, such that for every initial state with $\|\mathbf z(0)-\mathbf z_0\|_{\mathcal Z_p}\le r_1$ the nonlinear closed loop has a unique solution
\[
\mathbf z\in W^{1,p}_{\rm loc}([0,\infty),\mathsf E_0)\cap L^p_{\rm loc}([0,\infty),\mathsf E_1),
\]
and there is $\theta_\infty\in\rline$ with
\[
\|\mathbf z(t)-\mathbf z_{\theta_\infty}\|_{\mathcal Z_p}\le \mathsf Me^{-(\omega+\e)t}\|\mathbf z(0)-\mathbf z_0\|_{\mathcal Z_p}
\]
for all $t\ge0$. In particular, $\psi(t)-e^{i(\theta_\infty-\mu t)}\phi\to0$ uniformly on $\overline\Omega$ at a rate larger than $\omega$.
\end{theorem}
\end{framed}
\begin{proof}
\emph{Embedding.} First, $\mathcal W_p\hookrightarrow C(\overline\Omega)\cap\Hone$ is shown. For $f\in\mathcal W_p$ and $t>0$, the $K$-method gives $f=f_0(t)+f_1(t)$ with $\|f_0(t)\|+t\|f_1(t)\|_{H^2}\le\mathsf C_{14}t^{1-1/p}\|f\|_{\mathcal W_p}$. Let $\mathsf d_k=f_1(2^{-k-1})-f_1(2^{-k})\in\Htwo$. Then, for a constant $\mathsf C_{15}$,
\[
\|\mathsf d_k\|_{L^\infty}+\|\nabla\mathsf d_k\|\le\mathsf C_{15}2^{-k(1/2-1/p)}\|f\|_{\mathcal W_p}.
\]
Indeed, $\mathsf d_k=f_0(2^{-k})-f_0(2^{-k-1})$ as well, and $\|f_1(t)\|_{H^2}\le\mathsf C_{14}t^{-1/p}\|f\|_{\mathcal W_p}$, so
\[
\|\mathsf d_k\|\le2\mathsf C_{14}2^{-k(1-1/p)}\|f\|_{\mathcal W_p},\qquad\|\mathsf d_k\|_{H^2}\le4\mathsf C_{14}2^{k/p}\|f\|_{\mathcal W_p}.
\]
By \cite[Lemma~13.2]{Agmon}, $\|\mathsf d_k\|_{L^\infty}^2$ is at most a constant times $\|\mathsf d_k\|\,\|\mathsf d_k\|_{H^2}$, and so is $\|\nabla\mathsf d_k\|^2=-\Re\ip{\Delta\mathsf d_k}{\mathsf d_k}$, by Green's formula. This product is at most $8\mathsf C_{14}^22^{-k(1-2/p)}\|f\|_{\mathcal W_p}^2$, and $1-2/p>0$ as $p>2$. Hence $f_1(2^{-k})$ converges uniformly and in $H^1(\Omega)$. Its limit is $f$, since $f_0(2^{-k})\to0$.
In detail, $f_1(2^{-k})=f_1(1)+\sum_{j<k}\mathsf d_j$ with all terms in $\Htwo\subset C(\overline\Omega)$ by Lemma~\ref{lem:lin}\pref{lem:lin}{iv}. So the geometric bound makes the partial sums Cauchy in $C(\overline\Omega)$ and in $\Hone$. The bound $\|f-f_1(2^{-k})\|=\|f_0(2^{-k})\|\le\mathsf C_{14}2^{-k(1-1/p)}\|f\|_{\mathcal W_p}$ identifies both limits with $f$. This is the embedding.

\emph{Smoothness.} The next steps verify the hypotheses of \cite[Theorem~2.1]{PrussSimonettZacher}. Fix $k_1>0$ and write the closed loop as $\dot{\mathbf z}+\mathfrak A\mathbf z=\mathcal F(\mathbf z)$ with
\[
\mathfrak A=\operatorname{diag}(k_1-(d+ic)\Delta,k_1,k_1,k_1)\in\Lscr(\mathsf E_1,\mathsf E_0).
\]
As $\mathsf E_0$ is a Hilbert space, $\mathfrak A$ has maximal $L^p$ regularity by \cite{deSimon} and Lemma~\ref{lem:lin}\pref{lem:lin}{i}.
In detail, $(d+ic)\Delta$ is diagonal in $(\mathsf e_k)_{k\in\nline}$ with the eigenvalues $-(d+ic)\lambda_k$ by the proof of Lemma~\ref{lem:lin}. So $\|\Delta(k_1-(d+ic)\Delta)^{-1}\|_{\Lscr(\Ltwo)}\le d^{-1}$, and with $\|z\|_{H^2}\le\mathsf C_1\|\Delta z\|$ this gives $\mathfrak A^{-1}\in\Lscr(\mathsf E_0,\mathsf E_1)$. Also $-\mathfrak A$ generates an analytic semigroup on the real Hilbert space $\mathsf E_0$. So by \cite{deSimon}, applied to the complexification, for $T>0$ and $\mathbf f\in L^p((0,T),\mathsf E_0)$ the function
\[
\mathbf z(t)=\int_0^te^{-\mathfrak A(t-s)}\mathbf f(s)\,\dd s
\]
lies in $W^{1,p}((0,T),\mathsf E_0)\cap L^p((0,T),\mathsf E_1)$ and solves $\dot{\mathbf z}+\mathfrak A\mathbf z=\mathbf f$, $\mathbf z(0)=0$. Any other solution in this class is a strong solution and hence equal to it by \cite[Chapter~4, Section~2]{Pazy}. Here $\mathcal F(\mathbf z)-k_1\mathbf z$ is the right side of \eqref{eq:nlcl} and \eqref{eq:fdobs} without $(d+ic)\Delta\chi$. It is a sum of constant terms, bounded linear terms and the products $|\chi|^2\chi$, $n\chi$, $|\chi|^2n$, $|\chi|^2\hat n$ and $|\chi|^2$. These products are bounded and multilinear, as at most one factor lies in $\Ltwo$ and the others lie in $\mathcal W_p\subset L^\infty(\Omega)$. So $\mathcal F\in C^\infty(\mathcal Z_p,\mathsf E_0)$.

\emph{Spectrum.} Linearizing the reservoir observer at $(\phi,n_*)$ gives \eqref{eq:linreplica}, and $y$ linearizes to $\mathcal C_F\eta$ by \eqref{eq:imageexp}. So with $\mathfrak A_0=\mathfrak A-\mathcal F'(\mathbf z_0)$, $-\mathfrak A_0$ is the closed loop generator of Theorem~\ref{thm:fd}. In the coordinates $(e_\rho,e_N,x)$ of its proof, it is block triangular with the diagonal blocks $-M_a$ and $\mathcal M$. So $0$ is an algebraically simple eigenvalue of $\mathfrak A_0$ and $\sigma(\mathfrak A_0)\setminus\{0\}\subset\{\Re\lambda>\omega'\}$, which are hypotheses (iii) and (iv). The eigenvector at $0$ is $e_0=\frac{\dd}{\dd\theta}\mathbf z_\theta|_{\theta=0}=(i\phi,0,0,0)$.
Here $\mathfrak A_0e_0=0$ follows by differentiating $\mathfrak A\mathbf z_\theta=\mathcal F(\mathbf z_\theta)$ at $\theta=0$. By \cite[Chapter~III, Theorem~6.17]{Kato}, $\mathsf E_0$ is the direct sum of $\operatorname{span}\{e_0\}$, the range of the Riesz projection of $\mathfrak A_0$ at $0$, and of its kernel, on which $\mathfrak A_0$ is invertible. So $\ker(\mathfrak A_0)\oplus\Ran(\mathfrak A_0)=\mathsf E_0$, which is the semisimplicity in (iii).

\emph{Equilibria.} Let $\Pi_c$ be the rank one Riesz projection of $\mathfrak A_0$ at $0$ and $\Pi_s=I-\Pi_c$. Then $\mathfrak A_0$ maps $\Pi_s\mathsf E_1$ isomorphically onto $\Pi_s\mathsf E_0$. By the implicit function theorem, the solutions of $\Pi_s(\mathfrak A\mathbf z-\mathcal F(\mathbf z))=0$ near $\mathbf z_0$ in $\mathsf E_1$ form a $C^1$ curve $\varpi\mapsto\mathbf z_0+\varpi e_0+\mathbf g(\varpi)$ with $\mathbf g(\varpi)\in\Pi_s\mathsf E_1$, and all equilibria near $\mathbf z_0$ lie on it.
In detail, $\Pi_c$ is bounded on $\mathsf E_1$ as its range is spanned by $e_0\in\mathsf E_1$, and the inverse of $\mathfrak A_0$ from $\Pi_s\mathsf E_0$ onto $\Pi_s\mathsf E_1$ is bounded by the open mapping theorem. With $\mathbf z=\mathbf z_0+\varpi e_0+\mathbf h$, the map $(\varpi,\mathbf h)\mapsto\Pi_s(\mathfrak A\mathbf z-\mathcal F(\mathbf z))$ is $C^1$ from $\rline\times\Pi_s\mathsf E_1$ to $\Pi_s\mathsf E_0$, vanishes at $(0,0)$ and has the derivative $\mathfrak A_0$ in $\mathbf h$ there. The $\mathbf z_\theta$ are equilibria with $\Pi_c(\mathbf z_\theta-\mathbf z_0)=\varpi(\theta)e_0$ and $\varpi'(0)=1$.
Indeed, $\varpi'(0)e_0=\Pi_ce_0=e_0$. So $\varpi$ is invertible near $0$, and the uniqueness in the implicit function theorem gives $\mathbf z_\theta=\mathbf z_0+\varpi(\theta)e_0+\mathbf g(\varpi(\theta))$ for small $|\theta|$. So the curve consists of the $\mathbf z_\theta$ near $\mathbf z_0$, and its tangent space at $\mathbf z_0$ is $\ker(\mathfrak A_0)$, which are hypotheses (i) and (ii). Now \cite[Theorem~2.1]{PrussSimonettZacher} gives $r_1$, the global solution, the stability of $\mathbf z_0$, and the convergence of $\mathbf z(t)$ in $\mathcal Z_p$ at some rate $\omega_0>0$ to an equilibrium. An equilibrium satisfies $\mathbf z-\mathbf z_0=\mathfrak A^{-1}(\mathcal F(\mathbf z)-\mathcal F(\mathbf z_0))$ with $\mathfrak A^{-1}\in\Lscr(\mathsf E_0,\mathsf E_1)$. So if it is near $\mathbf z_0$ in $\mathcal Z_p$, it is near $\mathbf z_0$ in $\mathsf E_1$. So the limit is some $\mathbf z_\theta$.

\emph{Rate.} It remains to improve the rate $\omega_0$. Fix $\omega<\omega_1<\omega_2<\omega'$. The map $\chi\mapsto e^{i\theta}\chi$ is an isometry of $\mathsf E_0$, $\mathsf E_1$ and $\mathcal Z_p$, commutes with the closed loop and maps $\mathbf z_0$ to $\mathbf z_\theta$. So $\mathfrak A_\theta=\mathfrak A-\mathcal F'(\mathbf z_\theta)$ is conjugate to $\mathfrak A_0$, with spectral projections $\Pi_c^\theta$ and $\Pi_s^\theta$, and the constants $\mathsf C$ below do not depend on $\theta$. Then $\mathbf w=\mathbf z-\mathbf z_\theta$ solves $\dot{\mathbf w}+\mathfrak A_\theta \mathbf w=\mathcal R(\mathbf w)$ with $\|\mathcal R(\mathbf w)\|_{\mathsf E_0}\le\mathsf C\|\mathbf w\|_{\mathcal Z_p}^2$ for $\|\mathbf w\|_{\mathcal Z_p}\le1$.
Here
\[
\mathcal R(\mathbf w)=\mathcal F(\mathbf z_\theta+\mathbf w)-\mathcal F(\mathbf z_\theta)-\mathcal F'(\mathbf z_\theta)\mathbf w,
\]
as $\mathfrak A\mathbf z_\theta=\mathcal F(\mathbf z_\theta)$. The bound follows from Taylor's formula, since $\mathcal F''$ is bounded on bounded sets of $\mathcal Z_p$. Analyticity and $\|z\|_{\mathcal Z_p}\le\mathsf C\|z\|_{\mathsf E_0}^{1/p}\|z\|_{\mathsf E_1}^{1-1/p}$ give
\[
\|e^{-\mathfrak A_\theta t}\Pi_s^\theta\|_{\Lscr(\mathcal Z_p)}\le\mathsf Ce^{-\omega_2t},\qquad\|e^{-\mathfrak A_\theta t}\Pi_s^\theta\|_{\Lscr(\mathsf E_0,\mathcal Z_p)}\le\mathsf Ct^{-1+1/p}e^{-\omega_2t}.
\]
In detail, $\mathcal F'(\mathbf z_\theta)$ extends to a bounded operator on $\mathsf E_0$, as $\phi$ and $n_*$ are bounded. So $-\mathfrak A_\theta$ generates an analytic semigroup by \cite[Chapter~3, Corollary~2.2]{Pazy}, with growth bound at most $-\omega'$ on $\Pi_s^\theta\mathsf E_0$ by \cite[Chapter~IV, Corollary~3.12]{EngelNagel}. Let $\bar\omega=(\omega_2+\omega')/2$. In $\Lscr(\mathsf E_0)$ and in $\Lscr(\mathsf E_1)$ the norm of $e^{-\mathfrak A_\theta t}\Pi_s^\theta$ is at most $\mathsf Ce^{-\bar\omega t}$. Then \cite[Chapter~2, Theorem~5.2]{Pazy} gives
\[
\|\mathfrak A_\theta e^{-\mathfrak A_\theta t}\Pi_s^\theta\|_{\Lscr(\mathsf E_0)}\le\mathsf C(1+t^{-1})e^{-\bar\omega t}.
\]
As $\mathfrak A=\mathfrak A_\theta+\mathcal F'(\mathbf z_\theta)$ and $\mathcal F'(\mathbf z_\theta)$ is bounded on $\mathsf E_0$, the same bound holds with $\mathfrak A$ in place of the first factor $\mathfrak A_\theta$. As $\mathfrak A^{-1}\in\Lscr(\mathsf E_0,\mathsf E_1)$, this gives $\|e^{-\mathfrak A_\theta t}\Pi_s^\theta\|_{\Lscr(\mathsf E_0,\mathsf E_1)}\le\mathsf C(1+t^{-1})e^{-\bar\omega t}$. The interpolation inequality follows from the $K$-method. At $s>0$ the infimum there is at most $\min\{\|z\|_{\mathsf E_0},s\|z\|_{\mathsf E_1}\}$, and the integral is split at $s=\|z\|_{\mathsf E_0}/\|z\|_{\mathsf E_1}$. This gives
\[
\|e^{-\mathfrak A_\theta t}\Pi_s^\theta\|_{\Lscr(\mathsf E_0,\mathcal Z_p)}\le\mathsf C(1+t^{-1})^{1-1/p}e^{-\bar\omega t}\le\mathsf Ct^{-1+1/p}e^{-\omega_2t}.
\]
The bound in $\Lscr(\mathcal Z_p)$ follows by interpolating the bounds $\mathsf Ce^{-\bar\omega t}$ in $\Lscr(\mathsf E_0)$ and in $\Lscr(\mathsf E_1)$. Also $\Pi_c^\theta\mathfrak A_\theta=0$ and $\mathbf w(t)\to0$ give $\Pi_c^\theta \mathbf w(t)=-\int_t^\infty\Pi_c^\theta\mathcal R(\mathbf w(s))\,\dd s$.
This integral converges, as $\|\mathcal R(\mathbf w(s))\|_{\mathsf E_0}$ decays at the rate $2\omega_0$. If $\mathbf w$ decays at a rate $\omega_3$, then this formula and variation of constants for $\Pi_s^\theta \mathbf w$ give decay at every rate below $\min\{\omega_2,2\omega_3\}$.
In detail, $\Pi_s^\theta\mathbf w$ is a strong solution, so by \cite[Chapter~4, Section~2]{Pazy}
\[
\Pi_s^\theta\mathbf w(t)=e^{-\mathfrak A_\theta t}\Pi_s^\theta\mathbf w(0)+\int_0^te^{-\mathfrak A_\theta(t-s)}\Pi_s^\theta\mathcal R(\mathbf w(s))\,\dd s.
\]
Let $\|\mathbf w(t)\|_{\mathcal Z_p}\le\mathsf Ce^{-\omega_3t}$ and $\omega_4<\min\{\omega_2,2\omega_3\}$. Then $\|\mathcal R(\mathbf w(s))\|_{\mathsf E_0}\le\mathsf Ce^{-2\omega_3s}$, so $\|\Pi_c^\theta\mathbf w(t)\|_{\mathcal Z_p}\le\mathsf Ce^{-2\omega_3t}$, and $e^{\omega_4t}\|\Pi_s^\theta\mathbf w(t)\|_{\mathcal Z_p}$ is at most
\[
\mathsf C+\mathsf C\int_0^t(t-s)^{-1+1/p}e^{-(\omega_2-\omega_4)(t-s)}\,\dd s\le\mathsf C+\mathsf C\int_0^\infty s^{-1+1/p}e^{-(\omega_2-\omega_4)s}\,\dd s.
\]
This is repeated $k$ times from $\omega_0$ on, with $2^k\omega_0>\omega_1$. This gives
\[
\mathfrak m=\sup_{t\ge0}e^{\omega_1t}\|\mathbf w(t)\|_{\mathcal Z_p}<\infty.
\]
With $\e_1=\sup_{t\ge0}\|\mathbf w(t)\|_{\mathcal Z_p}$, the same formulas give
\[
\mathfrak m\le\mathsf C\|\Pi_s^\theta \mathbf w(0)\|_{\mathcal Z_p}+\mathsf C\e_1\mathfrak m.
\]
Indeed, $\|\mathcal R(\mathbf w(s))\|_{\mathsf E_0}\le\mathsf C\e_1\mathfrak me^{-\omega_1s}$ for $\e_1\le1$, and the bounds above are used with $\omega_1$ in place of $\omega_4$. By stability $\e_1$ is small for small $r_1$, so $\mathfrak m\le2\mathsf C\|\Pi_s^\theta \mathbf w(0)\|_{\mathcal Z_p}$.

\emph{Asymptotic phase.} It remains to bound $\Pi_s^\theta\mathbf w(0)$ by the initial distance to $\mathbf z_0$. Here $\partial_\sigma\mathbf z_\sigma=(ie^{i\sigma}\phi,0,0,0)$, so $\Pi_s^\theta\partial_\sigma\mathbf z_\sigma|_{\sigma=\theta}=0$ and
\[
\|\partial_\sigma\mathbf z_\sigma-\partial_\sigma\mathbf z_\sigma|_{\sigma=\theta}\|_{\mathcal Z_p}\le|\sigma-\theta|\,\|\phi\|_{\mathcal W_p}.
\]
Integration in $\sigma$ gives $\|\Pi_s^\theta(\mathbf z_0-\mathbf z_\theta)\|_{\mathcal Z_p}\le\mathsf C\theta^2$.
In detail, $\partial_\sigma\mathbf z_\sigma|_{\sigma=\theta}$ spans $\ker(\mathfrak A_\theta)=\Ran(\Pi_c^\theta)$, so
\[
\Pi_s^\theta(\mathbf z_0-\mathbf z_\theta)=-\int_0^\theta\Pi_s^\theta\big(\partial_\sigma\mathbf z_\sigma-\partial_\sigma\mathbf z_\sigma|_{\sigma=\theta}\big)\,\dd\sigma.
\]
The angle can be taken with $|\theta|\le\pi$, and then $|e^{i\theta}-1|\ge2|\theta|/\pi$. Also
\[
\|\mathbf z_\theta-\mathbf z_0\|_{\mathcal Z_p}\le\|\mathbf w(0)\|_{\mathcal Z_p}+\|\mathbf z(0)-\mathbf z_0\|_{\mathcal Z_p}
\]
with $\|\mathbf w(0)\|_{\mathcal Z_p}\le\mathfrak m$. Moreover
\[
|\theta|\le\mathsf C\|\mathbf z_\theta-\mathbf z_0\|_{\mathcal Z_p}\le\mathsf C(\mathfrak m+\|\mathbf z(0)-\mathbf z_0\|_{\mathcal Z_p}).
\]
So
\[
\mathfrak m\le\mathsf C\|\mathbf z(0)-\mathbf z_0\|_{\mathcal Z_p}+\mathsf C|\theta|(\mathfrak m+\|\mathbf z(0)-\mathbf z_0\|_{\mathcal Z_p}).
\]
As $|\theta|$ is small for small $r_1$, $\mathfrak m\le \mathsf M\|\mathbf z(0)-\mathbf z_0\|_{\mathcal Z_p}$. This is the bound of the theorem with $\theta_\infty=\theta$ and $\omega+\e=\omega_1$, and $\mathcal W_p\subset C(\overline\Omega)$ gives the uniform convergence. This proves the theorem.
\end{proof}
The theorem is local, and its proof does not give a value of $r_1$. Let moreover $n(0)$ and $\hat n(0)$ lie in $L^\infty(\Omega)$. Then $\psi=e^{-i\mu t}\chi$ and $n$ are the solution of Proposition~\ref{prop:wp} with $u=u_*+v$ by uniqueness, so \eqref{eq:replicaerr} holds along the closed loop. If also $b_j\ge0$, $u_{*,j}>0$ and $n(0)\ge0$, as in Section~\ref{sec:num}, then for small $r_1$ the pump $P$ and $n$ stay nonnegative, as $|v(t)|$ is at most a constant times $r_1$.


\subsection{Errors of the pump and of the gains}\label{sec:errors}
\ \ \ The reservoir observer needs the pump. If it uses the measured pump, pump errors do not disturb the estimates. If it uses the computed input $v$ instead, its error is driven by $\sum_jb_j((I-\mathcal V)v)_j$, and the triangular form of Theorem~\ref{thm:sep} is lost.
\begin{framed}
\begin{corollary}\label{cor:pump}
Let $\omega$, $K$ and $L_F$ be as in Theorem~\ref{thm:sep}, let the plant receive $\sum_jb_j(\mathcal Vv)_j$ for the input $v$, with $\mathcal V\in\rline^{m\times m}$, and let the reservoir observer \eqref{eq:linreplica} use $\mathcal Vv$. If $\cA_{\omega,1}+\mathcal B\mathcal VK$ generates an exponentially stable semigroup on $X_1$, as in Theorem~\ref{thm:mirror}\pref{thm:mirror}{ii}, then the compensator of Theorem~\ref{thm:sep} solves Problem~\ref{prob:stab}, and so does that of Theorem~\ref{thm:fd} for $N$ large enough.
\end{corollary}
\end{framed}
\begin{proof}
The plant reservoir and the reservoir observer receive the same pump, and \eqref{eq:lin1}, \eqref{eq:fieldobs} and \eqref{eq:fdobs} contain no input. So Theorems~\ref{thm:sep} and \ref{thm:fd} apply with the real gain $\mathcal VK$ in place of $K$, as $\mathcal VKx_\ph=0$. This proves the corollary.
\end{proof}

The gains of Algorithm~\ref{alg:design} come from a discretization. By the next result, small errors of the gains are harmless. It does not bound the error of a given discretization.
\begin{framed}
\begin{corollary}\label{cor:robust}
Assume \condref{C1} at $\omega_K$ and \condref{C2}, and let $K$ and $L_F$ be the gains of Theorem~\ref{thm:mirror} and Corollary~\ref{cor:est}. Theorems~\ref{thm:sep} and \ref{thm:fd} apply to all real $K'$ and $L_F'$ with $K'x_\ph=0$, $\Ran(L_F')\subset Y$ and $\|K'-K\|$, $\|L_F'-L_F\|$ small enough.
\end{corollary}
\end{framed}
\begin{proof}
By Theorem~\ref{thm:mirror}\pref{thm:mirror}{i} and the proof of Corollary~\ref{cor:est}, $\cA_{\omega,1}+\mathcal BK$ and $\bar A_F+\omega I+L_F\bar{\mathcal C}_F$ generate exponentially stable semigroups. By \cite[Chapter~III, Theorem~1.3]{EngelNagel}, this remains true for $K'$ and $L_F'$ if $\|K'-K\|$ and $\|L_F'-L_F\|$ are small enough. As $\Ran(L_F')\subset Y$, $A_F+L_F'\mathcal C_F=\sbm{0&\ell_F\\0&\bar A_F+L_F'\bar{\mathcal C}_F}$. So it has the algebraically simple eigenvalue $0$ and its other eigenvalues in $\{\Re\lambda<-\omega\}$. Hence Theorems~\ref{thm:sep} and \ref{thm:fd} apply to $K'$ and $L_F'$. This proves the corollary.
\end{proof}

\subsection{Finitely many photodetectors}\label{sec:detect}
\ \ \ Now finitely many photodetectors replace the camera. Each of them records a weighted average of the image, at GHz rates. For real $g_1,\dots,g_{m_{\rm p}}\in L^\infty(\Omega)$ let $\mathsf A_{\rm p}y=[\ip{y}{g_k}]_{k=1}^{m_{\rm p}}$ and $\mathcal C_{\rm p}=\mathsf A_{\rm p}\mathcal C_I$. Consider compensators \eqref{eq:gencomp} with $\dim X_c<\infty$, $G=G_{\rm p}\mathsf A_{\rm p}$ and $H_0=H_{0\rm p}\mathsf A_{\rm p}$ for real matrices $G_{\rm p}$ and $H_{0\rm p}$.
\begin{condlist}
\item[{\raisebox{2\baselineskip}[0pt][0pt]{\hypertarget{cond:C3}{}}(C3)}] No eigenvector of $\cA_1$ at any $\lambda\in\sigma_c(\omega)$ lies in $\ker(\mathcal C_{\rm p})$. In words, the detectors see every mode to be moved.
\end{condlist}
\begin{framed}
\begin{theorem}\label{thm:detect}
Let $\omega\in(0,1)$. Problem~\ref{prob:stab} is solvable by such a compensator if and only if \condref{C1} and \condref{C3} hold.
\end{theorem}
\end{framed}
\begin{proof}
\emph{Necessity.} \condref{C1} is necessary by Theorem~\ref{thm:sep}. Suppose that \condref{C3} fails for $\lambda$ and the eigenvector $z$, with $\Re z\neq0$, as $z$ can be replaced by $-iz$. As $\cA_1$ and $\mathcal C_{\rm p}$ are real, \eqref{eq:block} shows that $x=\Re(e^{\lambda t}z)+\theta x_\ph$ with $\dot\theta=\ell_\ph\Re(e^{\lambda t}z)$ solves \eqref{eq:abs} with $v=0$ and $\mathcal C_{\rm p}x=0$. With $x_c=0$ it violates \eqref{eq:goal}, as in the proof of Corollary~\ref{cor:est}.

\emph{Sufficiency.} An observer estimates the slow modes, and a small stable system models the other modes, as in \cite[Theorem~9.3.17]{CurtainZwart}. By Corollary~\ref{cor:finite}, fix $\omega'\in(\omega,1)$ with $\sigma_c(\omega')=\sigma_c(\omega)$. On $X_1=X_u\oplus X_s$, defined before \condref{C1}, let $\cA_{\rm u}$ and $\cA_{\rm s}$ be the parts of $\cA_1$, $\mathcal B_{\rm u}$ and $\mathcal B_{\rm s}$ the components of $\mathcal B$, and $\mathcal C_{\rm u}$ and $\mathcal C_{\rm s}$ the restrictions of $\mathcal C_{\rm p}$. All are real. By \condref{C1}, \condref{C3} and the Hautus criterion, $(\cA_{\rm u},\mathcal B_{\rm u})$ is controllable and $(\mathcal C_{\rm u},\cA_{\rm u})$ is observable. So for some real $K_{\rm u}$ and $L_{\rm u}$ the eigenvalues of $\cA_{\rm u}+\mathcal B_{\rm u}K_{\rm u}$ and $\cA_{\rm u}+L_{\rm u}\mathcal C_{\rm u}$ lie in $\{\Re\lambda<-\omega'\}$.

By the proof of Theorem~\ref{thm:stabilizability}, $\mathcal C_{\rm s}e^{\cA_{\rm s}t}\mathcal B_{\rm s}$ decays at a rate above $\omega'$. Its Laplace transform is
\[
\mathsf G_{\rm s}(\lambda)=\mathcal C_{\rm s}(\lambda I-\cA_{\rm s})^{-1}\mathcal B_{\rm s}.
\]
The growth bound of $\cA_{\rm s}$ is indeed below $-\omega'$, as $\sigma_c(\omega')=\sigma_c(\omega)$ and only finitely many points of $\sigma(\cA_1)$ lie to the right of a line $\Re\lambda=-\omega''$ with $\omega''\in(\omega',1)$. The theorem \cite[Theorem~A.7.56]{CurtainZwart} is stated for the right half plane and for Laplace transforms of functions in $L^1(0,\infty)$. It is applied here to each entry of $e^{\omega't}\mathcal C_{\rm s}e^{\cA_{\rm s}t}\mathcal B_{\rm s}$, whose Laplace transform is $\mathsf G_{\rm s}(\lambda-\omega')$. So for every $\e>0$ there is a rational function $\mathsf G_{\rm f}(\lambda)=C_{\rm f}(\lambda I-A_{\rm f})^{-1}B_{\rm f}+D_{\rm f}$ with $\sigma(A_{\rm f})\subset\{\Re\lambda<-\omega'\}$ and $\|\mathsf G_{\rm s}-\mathsf G_{\rm f}\|\le\e$ on $\clCp{-\omega'}$. Its matrices can be taken real, as $(\mathsf G_{\rm f}(\lambda)+\overline{\mathsf G_{\rm f}(\bar\lambda)})/2$ has the same error. With $y_{\rm p}=\mathcal C_{\rm p}x$, the compensator is
\begin{align*}
\dot{\hat x}_{\rm u}&=\cA_{\rm u}\hat x_{\rm u}+\mathcal B_{\rm u}v-L_{\rm u}(y_{\rm p}-\mathcal C_{\rm u}\hat x_{\rm u}-C_{\rm f}x_{\rm f}-D_{\rm f}v),\\
\dot x_{\rm f}&=A_{\rm f}x_{\rm f}+B_{\rm f}v,\qquad v=K_{\rm u}\hat x_{\rm u}.
\end{align*}

Let $x_{\rm u}$ and $x_{\rm s}$ be the components of $x_1=\Pi_1x$, let $e_{\rm u}=\hat x_{\rm u}-x_{\rm u}$ and $w=\mathcal C_{\rm s}x_{\rm s}-C_{\rm f}x_{\rm f}-D_{\rm f}v$. By Lemma~\ref{lem:riesz},
\begin{align*}
\dot e_{\rm u}&=(\cA_{\rm u}+L_{\rm u}\mathcal C_{\rm u})e_{\rm u}-L_{\rm u}w,\\
\dot x_{\rm u}&=(\cA_{\rm u}+\mathcal B_{\rm u}K_{\rm u})x_{\rm u}+\mathcal B_{\rm u}K_{\rm u}e_{\rm u},\\
\dot x_{\rm s}&=\cA_{\rm s}x_{\rm s}+\mathcal B_{\rm s}v
\end{align*}
with $v=K_{\rm u}(x_{\rm u}+e_{\rm u})$. Without $w$, the equations for $(e_{\rm u},x_{\rm u},x_{\rm s},x_{\rm f})$ are triangular, and the spectrum of their generator lies in $\{\Re\lambda<-\omega'\}$. The transfer matrix $\mathsf T$ from $w$ to $v$ is then bounded on $\clCp{-\omega'}$ and does not depend on $\e$.
Explicitly,
\[
\mathsf T(\lambda)=-K_{\rm u}\big[I+(\lambda I-\cA_{\rm u}-\mathcal B_{\rm u}K_{\rm u})^{-1}\mathcal B_{\rm u}K_{\rm u}\big](\lambda I-\cA_{\rm u}-L_{\rm u}\mathcal C_{\rm u})^{-1}L_{\rm u}.
\]
From $v$ back to $w$, the states $x_{\rm s}$ and $x_{\rm f}$ give the transfer matrix $\mathsf G_{\rm s}-\mathsf G_{\rm f}$. The loop closes through $w$ with the transfer matrix $(\mathsf G_{\rm s}-\mathsf G_{\rm f})\mathsf T$, whose norm is below $1$ on $\clCp{-\omega'}$ for $\e$ small enough. So the resolvent identity in the proof of Theorem~\ref{thm:fd}, here without the eigenvalue $0$, shows that the spectrum of the whole closed loop on $(x_1,\hat x_{\rm u},x_{\rm f})$ lies in $\{\Re\lambda<-\omega'\}$. This includes the states of the compensator. The generator of this closed loop is a bounded perturbation of $\operatorname{diag}(\cA_1,0,0)$, so its semigroup is analytic by \cite[Chapter~3, Corollary~2.2]{Pazy}. Hence it decays at a rate above $\omega$, and \eqref{eq:reduced} gives \eqref{eq:goal} with $x_{c,\infty}=0$. This proves the theorem.
\end{proof}

\section{Numerical example}\label{sec:num}
\ \ \ Consider \eqref{eq:physicalfield}--\eqref{eq:physicalreservoir} for a polariton condensate in a GaAs microcavity mesa of radius $L=14\,\mu$m with six pump spots as in \cite{Dall}. Sensing and actuation are assumed to be continuous and instantaneous. The parameters are the polariton mass $10^{-4}m_e$, with the free electron mass $m_e$, $\hbar g_c=6\,\mu$eV$\,\mu$m$^2$, $g_R=2g_c$ and $R=0.01\,\mu$m$^2$/ps of \cite{Dall}, the lifetimes $1/\gamma=200$\,ps and $1/\gamma_R=1$\,ns of \cite{Estrecho}, $\Upsilon=\hbar/(2\cdot10^{-4}m_e)$, $V=0$ and the chosen value $\Lambda=0.003\,\Upsilon$. With the scaling of Section~\ref{sec:normalized}, $\Omega$ is the unit disk, the unit of $t$ is $1$\,ns, $W=0$, $d=0.00886$, $c=2.953$, $\kappa=5$, $\alpha_c=0.912$ and $\alpha_R=9.12$. The spots are $b_j(\xi)=2.5\,e^{-2|\xi-\xi_j|^2/0.35^2}$ with $|\xi_j|=0.5$ at the angles $5^\circ$, $62^\circ$, $118^\circ$, $183^\circ$, $236^\circ$ and $301^\circ$, and $u_*=(1,\ldots,1)$, so $v_j$ is the relative modulation of spot $j$.

The computations use the points with $|\xi|<1$ of the square grids with spacing $h=2/(N_g+1)$ for $N_g=19$, $31$ and $37$, that is, $305$, $793$ and $1125$ points. The five-point Dirichlet Laplacian, these points as camera pixels and $h^2$ times sums for integrals give $\cA_h$. All quantities below are computed for these discrete models. Unless stated otherwise, the gains are designed anew on each grid, so the three grids give a consistency check and not a convergence proof.
\begin{figure}[ht]
\centering
\includegraphics[width=\textwidth]{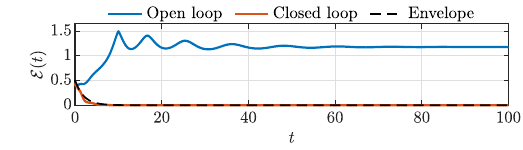}
\caption{Error $\mathcal E$ in \eqref{eq:orbit} for $N_g=31$ and the envelope $\widehat{\mathsf M}\mathcal E(0)e^{-0.5t}$ with $\widehat{\mathsf M}=1.153$.}
\label{fig:errors}
\end{figure}

\begin{figure}[ht]
\centering
\includegraphics[width=\textwidth]{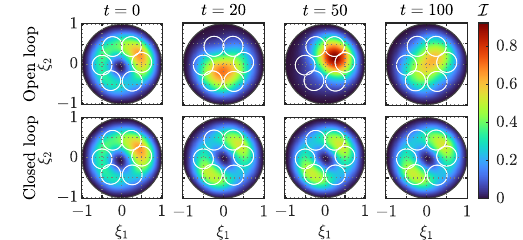}
\caption{The image $\mathcal I=|\psi|^2$ at $t=0$, $20$, $50$ and $100$ on one color scale, with the pump spots drawn as white circles. In open loop the pattern keeps moving, in closed loop it stays on the vortex.}
\label{fig:images}
\end{figure}

Newton's method gives a vortex of charge $-1$ on every grid. Its residual in \eqref{eq:ss1}, in the discrete $L^2$ norm relative to that of $(d+ic)\Delta\phi$, is below $10^{-14}$. So the discrete models satisfy \condref{H1} to this accuracy, which is no proof of \condref{H1} for the continuum model. On every grid, $0$ is an algebraically simple eigenvalue of $\cA_h$ and of the discrete $A_F$, so $0\notin\sigma_c(\omega)$. For $N_g=31$, $\sigma_c(0.5)$ consists of the unstable pairs $0.443\pm1.126i$ and $0.206\pm25.09i$ and the pair $-0.406\pm32.70i$. On every grid, these six eigenvalues are algebraically simple, and $\ker(S(\lambda)^*)$ is spanned by the first component $z^*$ of a unit eigenvector of $\cA^*$ at $\overline\lambda$. The six integrals in \condref{C1} for $z^*$ form a vector of norm at least $0.61\|\mathcal B\|$, $0.11\|\mathcal B\|$ and $0.074\|\mathcal B\|$ for the three pairs in the order above. So \condref{C1} holds for the discrete models, and Theorem~\ref{thm:stabilizability} applies to them.

Algorithm~\ref{alg:design} is run with $\omega=0.5$, $\omega_K=0.63$ and $\omega_L=0.64$. On every grid, $\Sigma>0$ and $\Sigma_o>0$, so \condref{C1} holds at $\omega_K$ and \condref{C2} at $\omega_L$ for the discrete models. For $N_g=31$, the algorithm moves $n_u=12$ eigenvalues of $\cA_1$ and $n_o=13$ eigenvalues of $\bar A_F$, and for unit vectors $x_k^*$ and $w_k$ the condition numbers of $\Sigma$ and $\Sigma_o$ are $173$ and $14$. Then $\cA+\mathcal BK$ has spectral abscissa $-0.661$ without $0$, and $A_F+L_F\mathcal C_F$ has the algebraically simple eigenvalue $0$ and spectral abscissa $-0.694$ without it. So $K$ and $L_F$ satisfy the hypotheses of Theorem~\ref{thm:sep} for the discrete model.

Step 4 uses $\kappa_o=1$ and $\omega'=0.51$. Condition (a) of Theorem~\ref{thm:fd} holds for all computed $N\ge4$. For $N_g=31$, a sweep over $0\le s\le1200$, refined near every local maximum above half the largest value, estimates the supremum of $\|\Theta_N(-\omega'+is)\|$ in (b) as $1.73$, $0.78$ and $0.19$ for $N=4$, $6$ and $20$. Negative $s$ give the same values, as all operators are real. So (b) fails for $N=4$. For $N=6$ and $N=20$ the estimates support (b) but do not prove it. The closed loop spectrum agrees. Its abscissa without $0$ is $-0.379$ for $N=4$, which misses the rate, and at most $-0.584$ for $N=6,8,10,15,20,30,40,61$. For $N_g=19$ and $N=10$, the estimate $1.40$ violates (b), yet the abscissa $-0.574$ meets the rate. So (b) is not necessary. From now on $N=20$. For $N_g=19$, $31$ and $37$, the estimated supremum in (b) is then $0.34$, $0.19$ and $0.15$, and the abscissa is $-0.627$, $-0.630$ and $-0.627$. If instead the compensator for $N_g=31$ is kept fixed, with the image interpolated to its grid, the abscissa for the three plants is $-0.459$, $-0.630$ and $-0.595$. So it stabilizes all three plants, but misses the rate $0.5$ on the coarsest grid.

For the nonlinear closed loop of Theorem~\ref{thm:nl} with $N_g=31$, let $\chi(0)=\phi+\eta^0$ and $n(0)=n_*+\rho^0$. Here $(\eta^0,\rho^0)$ is a smooth nonradial state plus real parts of eigenvectors of the two unstable pairs, each of field norm $0.2\|\phi\|$. Initially $\hat n=n_*$ and $\hat\eta_N=0$. Exponential time differencing of order four with step $2$\,ps gives Figure~\ref{fig:errors} for
\begin{equation}\label{eq:orbit}
\mathcal E(t)=\min_\theta\frac{\|\chi(t)-e^{i\theta}\phi\|}{\|\phi\|}+\frac{\|n(t)-n_*\|}{\|n_*\|},
\end{equation}
with $\mathcal E(0)=0.44$. In open loop the vortex core fills in, see Figure~\ref{fig:images}, and the winding number of $\chi$ on $|\xi|=0.25$, $0.5$ and $0.75$ is $0$ at $t=20$, $50$ and $100$. In closed loop it stays $-1$. The error $\mathcal E$ decreases to the numerical accuracy $1.7\times10^{-12}$ at $t\approx40$, and the stored samples above $100$ times this value satisfy $\mathcal E(t)\le\widehat{\mathsf M}\mathcal E(0)e^{-\omega t}$ with $\widehat{\mathsf M}=1.153$. This envelope is fitted, and $\mathcal E$ is an $L^2$ error. So the run does not give $\mathsf M$ or $r_1$ of Theorem~\ref{thm:nl}, and it does not show that the initial state lies in the ball of that theorem. The error $\hat n-n$ follows \eqref{eq:replicaerr} to a relative error below $10^{-4}$, and $|v_j|<0.91$ at the stored times, so $u_j=1+v_j>0$ there for all $j$.

Six detectors with $g_k=b_k/\ip{1}{b_k}$ satisfy \condref{C3} for the discrete model with $N_g=31$. Indeed, $|\mathcal C_{\rm p}x|\ge0.39\|\mathcal C_{\rm p}\|\|x\|_X$ for the eigenvectors $x$ of $\cA_1$ at the points of $\sigma_c(0.5)$. The compensator in the proof of Theorem~\ref{thm:detect}, with $\omega'=0.55$, has order $43$, that is, $6$ for $\hat x_{\rm u}$ and $37$ for $x_{\rm f}$. The closed loop abscissa without $0$ is $-0.584$.

\section*{Appendix}
\renewcommand{\thetheorem}{A.\arabic{theorem}}\renewcommand{\theHtheorem}{A.\arabic{theorem}}\setcounter{theorem}{0}%
\renewcommand{\theequation}{A.\arabic{equation}}\renewcommand{\theHequation}{A.\arabic{equation}}\setcounter{equation}{0}%
For $T>0$ let
\begin{align*}
Z_T&=H^1\big((0,T),\Ltwo\big)\cap L^2\big((0,T),\Htwo\big),\\
\mathsf V_T&=C\big([0,T],\Hone\big)\cap L^2\big((0,T),\Htwo\big).
\end{align*}
The space $Z_T$ carries the sum of its two norms. Let $L^p_t(L^p)=L^p(\Omega\times(0,t))$ for $t>0$ and $p\in\{2,\infty\}$, and for $\psi\in\mathsf V_T$ and $t\le T$ let
\[
|||\psi|||_t=\max_{s\in[0,t]}\|\nabla\psi(s)\|+\|\Delta\psi\|_{L^2_t(L^2)}.
\]
\begin{framed}
\begin{lemma}\label{lem:lin}
Let $A_0=(d+ic)\Delta$ on $D(A_0)=\Htwo$ and $T>0$. Below, $\mathsf C_1$, $\mathsf C_3$ and $\mathsf C_4$ depend only on $\Omega$. (i)~$\|\nabla z\|^2\ge\lambda_1\|z\|^2$ for $z\in\Hone$ and $\|z\|_{H^2}\le\mathsf C_1\|\Delta z\|$ for $z\in\Htwo$, where $\lambda_1>0$ is the first Dirichlet eigenvalue of $-\Delta$. $\mathsf V_T$ is a Banach space with the norm $|||\cdot|||_T$, and $A_0$ is normal with $A_0^*=(d-ic)\Delta$ on $D(A_0)$ and generates an analytic contraction semigroup on $\Ltwo$. (ii)~$Z_T\subset C([0,T],\Hone)$, and for $\psi\in Z_T$, $\|\nabla\psi\|^2$ is absolutely continuous with $\frac{\dd}{\dd t}\|\nabla\psi\|^2=-2\Re\ip{\psi_t}{\Delta\psi}$ for a.e.\ $t\in(0,T)$. (iii)~For $\psi^0\in\Hone$ and $f\in L^2_T(L^2)$ there is a unique $\psi\in Z_T$ with $\psi_t=A_0\psi+f$ and $\psi(0)=\psi^0$, and, with $\mathsf C_2=(1+d^{-1/2})^2$,
\begin{equation}\label{eq:maxreg}
|||\psi|||_T\le\mathsf C_2\big(\|\nabla\psi^0\|+\|f\|_{L^2_T(L^2)}\big).
\end{equation}
(iv)~$H^2(\Omega)\hookrightarrow C(\overline\Omega)$, $\|\psi\|_{L^2((0,T),L^\infty)}\le\mathsf C_3|||\psi|||_T$ for all $\psi\in \mathsf V_T$, and
\[
\|\,|z|^2z-|\tilde z|^2\tilde z\|\le\mathsf C_4(\|\nabla z\|^2+\|\nabla\tilde z\|^2)\|\nabla(z-\tilde z)\|
\]
for all $z,\tilde z\in\Hone$.
\end{lemma}
\end{framed}
\begin{proof}
\pref{lem:lin}{i} By \cite[Theorem~9.31 and Chapter~9, Remark~28]{Brezis}, $\Ltwo$ has a real orthonormal basis $(\mathsf e_k)_{k\in\nline}$ with $\mathsf e_k\in\Hone$, $0<\lambda_1\le\lambda_2\le\cdots\to\infty$ and $\ip{\nabla v}{\nabla\mathsf e_k}=\lambda_k\ip{v}{\mathsf e_k}$ for all $v\in\Hone$ and $k\in\nline$. Moreover $(\lambda_k^{-1/2}\mathsf e_k)_{k\in\nline}$ is an orthonormal basis of $\Hone$ for the inner product $\ip{\nabla\cdot}{\nabla\cdot}$. Let $\psi_k=\ip{\psi}{\mathsf e_k}$, and likewise $f_k$ and $\psi^0_k$ below. Then $\|\nabla\psi\|^2=\sum_k\lambda_k|\psi_k|^2\ge\lambda_1\|\psi\|^2$ for $\psi\in\Hone$, and Green's formula gives $\|\Delta\psi\|^2=\sum_k\lambda_k^2|\psi_k|^2$ for $\psi\in\Htwo$.
Indeed, the coefficients of $\psi$ in the basis $(\lambda_k^{-1/2}\mathsf e_k)_{k\in\nline}$ of $\Hone$ are $\lambda_k^{1/2}\psi_k$, and Green's formula gives
\[
\ip{\Delta\psi}{\mathsf e_k}=-\ip{\nabla\psi}{\nabla\mathsf e_k}=-\lambda_k\psi_k.
\]
Conversely, let $\psi\in\Ltwo$ with $\sum_k\lambda_k^2|\psi_k|^2<\infty$. Then $\psi\in\Hone$, as $\lambda_k\le\lambda_k^2/\lambda_1$, and $-\Delta\psi+\psi=h$ weakly with $h=\sum_k(\lambda_k+1)\psi_k\mathsf e_k\in\Ltwo$.
In detail, $\sum_k\psi_k\mathsf e_k$ converges in $\Hone$, and its limit is $\psi$. For $\varphi\in\Hone$, Parseval's identities in $\Hone$ and $\Ltwo$ give
\[
\ip{\nabla\psi}{\nabla\varphi}+\ip{\psi}{\varphi}=\sum_k(\lambda_k+1)\psi_k\overline{\ip{\varphi}{\mathsf e_k}}=\ip{h}{\varphi}.
\]
By \cite[Theorem~9.25]{Brezis}, $\psi\in H^2(\Omega)$ with $\|\psi\|_{H^2}\le\mathsf C_0\|h\|\le\mathsf C_1\|\Delta\psi\|$ for a constant $\mathsf C_0$ and $\mathsf C_1=\mathsf C_0(1+\lambda_1^{-1})$.
That theorem is applied to the real and imaginary parts of $\psi$ and $h$. The second inequality holds as $\lambda_k+1\le(1+\lambda_1^{-1})\lambda_k$, so $\|h\|\le(1+\lambda_1^{-1})\|\Delta\psi\|$. So $\Htwo$ consists of these $\psi$, $\mathsf V_T$ is complete, and $A_0$ is diagonal in $(\mathsf e_k)_{k\in\nline}$ with the eigenvalues $-(d+ic)\lambda_k$. Hence $A_0$ is normal with $A_0^*=(d-ic)\Delta$ on $D(A_0)$. Its spectrum lies in a closed sector of half angle $\arctan(|c|/d)<\pi/2$ around the negative real axis, so it generates an analytic contraction semigroup by \cite[Chapter~1, Theorem~3.1 and Chapter~2, Theorem~5.2]{Pazy}.
In detail, let $\mu_k=-(d+ic)\lambda_k$. If $\inf_k|\lambda-\mu_k|>0$, then $(\lambda I-A_0)^{-1}$ is diagonal with the entries $(\lambda-\mu_k)^{-1}$, so
\[
\|(\lambda I-A_0)^{-1}\|\le\frac1{\inf_k|\lambda-\mu_k|}.
\]
For $\lambda>0$ this infimum is at least $\lambda$. Let $2\vartheta=\frac\pi2-\arctan(|c|/d)$. For $\lambda\neq0$ with $|\arg\lambda|<\frac\pi2+\vartheta$, the angle between $\lambda$ and each $\mu_k$ is at least $\vartheta$, so the infimum is at least $|\lambda|\sin\vartheta$. Moreover $0$ lies in the resolvent set of $A_0$.

\pref{lem:lin}{ii} Let $\psi\in Z_T$. Then $\psi_k\in H^1(0,T)$ with $\psi_k'=\ip{\psi_t}{\mathsf e_k}$ and $\lambda_k\psi_k=-\ip{\Delta\psi}{\mathsf e_k}$ a.e.\ in $(0,T)$, and $\sum_k\lambda_k|\psi_k'\psi_k|\le\|\psi_t\|\,\|\Delta\psi\|$ is integrable.
The first identity follows by taking the inner product of the weak derivative identity for $\psi$ with $\mathsf e_k$. The bound follows from these identities, the Cauchy-Schwarz inequality in $\ell^2$ and Parseval's identity. Moreover $\psi(s)\in\Htwo$ for a.e.\ $s$. From such an $s$ on, $(\lambda_k|\psi_k|^2)'=2\lambda_k\Re(\psi_k'\overline{\psi_k})$ is integrated and summed over $k$ under this majorant. By dominated convergence and Parseval's identity this gives
\[
\|\nabla\psi(t)\|^2=\|\nabla\psi(s)\|^2-2\int_s^t\Re\ip{\psi_t}{\Delta\psi}\,\dd t'.
\]
So $\|\nabla\psi(t)\|^2=\sum_k\lambda_k|\psi_k(t)|^2$ is absolutely continuous. The series converges uniformly in $t$. Indeed, for every $t$ the tail $\sum_{k>J}\lambda_k|\psi_k(t)|^2$ is at most the tail of the series for $\|\nabla\psi(s)\|^2$ plus $\int_0^T\sum_{k>J}2\lambda_k|\psi_k'\psi_k|\,\dd t'$, and both tend to zero as $J\to\infty$. As each $\psi_k$ is continuous, $\psi\in C([0,T],\Hone)$. This gives \pref{lem:lin}{ii}.

\pref{lem:lin}{iii} A $\psi\in Z_T$ solves $\psi_t=A_0\psi+f$, $\psi(0)=\psi^0$ if and only if $\psi_k'=-(d+ic)\lambda_k\psi_k+f_k$ a.e.\ in $(0,T)$ and $\psi_k(0)=\psi^0_k$ for all~$k$. So there is at most one such $\psi$.
Indeed, the difference $\delta_k$ of two solutions of the scalar problem for $k$ satisfies $(e^{(d+ic)\lambda_kt}\delta_k)'=0$ a.e.\ and $\delta_k(0)=0$. For this $\psi$, \pref{lem:lin}{ii} gives
\[
\tfrac{\dd}{\dd t}\|\nabla\psi\|^2=-2d\|\Delta\psi\|^2-2\Re\ip{f}{\Delta\psi}\le-d\|\Delta\psi\|^2+\frac{\|f\|^2}{d}
\]
for a.e.\ $t\in(0,T)$. Here the equality follows by inserting $\psi_t=(d+ic)\Delta\psi+f$ in $-2\Re\ip{\psi_t}{\Delta\psi}$, and the inequality follows from $2\|f\|\,\|\Delta\psi\|\le d\|\Delta\psi\|^2+\|f\|^2/d$. Integration gives, for $t\in[0,T]$,
\[
\|\nabla\psi(t)\|^2+d\,\|\Delta\psi\|_{L^2_t(L^2)}^2\le\|\nabla\psi^0\|^2+\frac1d\,\|f\|_{L^2_T(L^2)}^2.
\]
Then $\|\nabla\psi(t)\|$ and $d^{1/2}\|\Delta\psi\|_{L^2_T(L^2)}$ are at most $\|\nabla\psi^0\|+d^{-1/2}\|f\|_{L^2_T(L^2)}$, which gives \eqref{eq:maxreg}. The equation also gives $\|\psi_t\|_{L^2_T(L^2)}\le|d+ic|\,\|\Delta\psi\|_{L^2_T(L^2)}+\|f\|_{L^2_T(L^2)}$. For existence, let $\psi_k\in H^1(0,T)$ solve the scalar problems above, that is,
\[
\psi_k(t)=e^{-(d+ic)\lambda_kt}\psi^0_k+\int_0^te^{-(d+ic)\lambda_k(t-s)}f_k(s)\,\dd s.
\]
The partial sums of $\sum_k\psi_k\mathsf e_k$ lie in $Z_T$ and solve the problem with truncated $\psi^0$ and $f$. For $J<K$, the difference of the partial sums up to $K$ and up to $J$ solves the problem with the data $\sum_{J<k\le K}\psi^0_k\mathsf e_k$ and $\sum_{J<k\le K}f_k\mathsf e_k$. The norms of these data are tails of the series for $\|\nabla\psi^0\|^2$ and $\|f\|_{L^2_T(L^2)}^2$. So by the two bounds the partial sums are Cauchy in $Z_T$. Both sides of the equation converge in $L^2_T(L^2)$, so the limit is the solution.

\pref{lem:lin}{iv} By \cite[Corollary~9.14]{Brezis}, $H^1(\Omega)\hookrightarrow L^p(\Omega)$ for $p<\infty$ and $W^{1,p}(\Omega)\hookrightarrow C(\overline\Omega)$ for $p>2$. For $z\in H^2(\Omega)$, the functions $z$, $\partial_1z$ and $\partial_2z$ lie in $H^1(\Omega)\subset L^4(\Omega)$. So $H^2(\Omega)\hookrightarrow W^{1,4}(\Omega)\hookrightarrow C(\overline\Omega)$. By \pref{lem:lin}{i}, $\|\psi(t)\|_{H^2}\le\mathsf C_1\|\Delta\psi(t)\|$ for a.e.\ $t$, so $\|\psi\|_{L^2((0,T),L^\infty)}\le\mathsf C_3|||\psi|||_T$. The same bound holds on $(0,t)$ with $|||\psi|||_t$ for $t\le T$. The cubic bound starts from the identity, for $z,\tilde z\in\cline$,
\[
|z|^2z-|\tilde z|^2\tilde z=|z|^2(z-\tilde z)+(|z|^2-|\tilde z|^2)\tilde z.
\]
As $|z||\tilde z|\le\frac12(|z|^2+|\tilde z|^2)$, this gives
\[
\big||z|^2z-|\tilde z|^2\tilde z\big|\le\tfrac32\big(|z|^2+|\tilde z|^2\big)|z-\tilde z|.
\]
Now H\"older's inequality is used with exponents $3$ and $6$. As $\||z|^2\|_{L^3}=\|z\|_{L^6}^2$ and $\Hone\hookrightarrow L^6(\Omega)$, this gives the cubic bound. This proves the lemma.
\end{proof}

For a real $n^0\in L^\infty(\Omega)$, $\psi\in L^2((0,T),\Ltwo)$ and $0\le s\le t\le T$ let $P=\sum_jb_ju_j$, $a_\psi=1+|\psi|^2$, $\Gamma_\psi(s,t)=\int_s^ta_\psi(t')\,\dd t'$ and
\begin{equation}\label{eq:Ndef}
\mathcal N(\psi)(t)=e^{-\Gamma_\psi(0,t)}n^0+\int_0^te^{-\Gamma_\psi(s,t)}P(s)\,\dd s.
\end{equation}
By Fubini's theorem, $\mathcal N(\psi)$ is measurable, and for a.e.\ $\xi\in\Omega$, $\mathcal N(\psi)(\xi,\cdot)$ is the only absolutely continuous function with initial value $n^0(\xi)$ that satisfies \eqref{eq:n} a.e.\ in $(0,T)$. For $\psi^0\in\Hone$, a solution on $[0,T]$ is a $\psi\in Z_T$ with $\psi(0)=\psi^0$ such that \eqref{eq:psi} holds a.e.\ in $\Omega\times(0,T)$ with $n=\mathcal N(\psi)$. Here $\psi(t)\in\Hone$ expresses \eqref{eq:bc}.

\begin{framed}
\begin{proposition}\label{prop:wp}
Let $\psi^0\in\Hone$, let $n^0\in L^\infty(\Omega)$ be real and let $u\in L^2_{\rm loc}([0,\infty),\rline^m)$. For every $T>0$ there is exactly one solution on $[0,T]$, and these solutions are the restrictions of one function $\psi$ on $[0,\infty)$. Moreover $\psi\in C([0,\infty),\Hone)$, and $n=\mathcal N(\psi)$ in \eqref{eq:Ndef} is real, lies in $C([0,\infty),L^\infty(\Omega))$ and satisfies, for all $t\ge0$ and a.e.\ in $\Omega$,
\begin{equation}\label{eq:nbound}
|n(t)|\le e^{-t}|n^0|+\sum_j|b_j|\int_0^te^{-(t-s)}|u_j(s)|\,\dd s,
\end{equation}
and $n\ge0$ if $n^0\ge0$ and $P\ge0$ a.e.\ in $\Omega\times(0,\infty)$.
\end{proposition}
\end{framed}

\begin{proof}
\emph{The reservoir.} As $a_\psi\ge1$, \eqref{eq:Ndef} gives $|\mathcal N(\psi)|\le\bar n_T$ a.e., where
\[
\bar n_T=\|n^0\|_{L^\infty}+\sum_j\|b_j\|_{L^\infty}\int_0^T|u_j|\,\dd s.
\]
Indeed, $\Gamma_\psi(s,t)\ge t-s\ge0$, so the exponentials in \eqref{eq:Ndef} are at most $1$, and $|P|\le\sum_j\|b_j\|_{L^\infty}|u_j|$. For $\psi\in \mathsf V_T$ and $0\le s\le t\le T$, \eqref{eq:Ndef} gives
\begin{equation}\label{eq:Nsplit}
\mathcal N(\psi)(t)=e^{-\Gamma_\psi(s,t)}\mathcal N(\psi)(s)+\int_s^te^{-\Gamma_\psi(t',t)}P(t')\,\dd t'.
\end{equation}
This follows by splitting the integral in \eqref{eq:Ndef} at $s$ and using $\Gamma_\psi(t',t)=\Gamma_\psi(t',s)+\Gamma_\psi(s,t)$ for $t'\le s$. As $0\le1-e^{-x}\le x$ for $x\ge0$, this gives
\[
\|\mathcal N(\psi)(t)-\mathcal N(\psi)(s)\|_{L^\infty}\le\bar n_T\|\Gamma_\psi(s,t)\|_{L^\infty}+\sum_j\|b_j\|_{L^\infty}\int_s^t|u_j|\,\dd t'.
\]
By Lemma~\ref{lem:lin}\pref{lem:lin}{iv}, $\|\Gamma_\psi(s,t)\|_{L^\infty}\le t-s+\int_s^t\|\psi\|_{L^\infty}^2\,\dd t'$. This bound and $\int_s^t|u_j|\,\dd t'$ tend to zero as $t-s\to0$, so the real function $\mathcal N(\psi)$ lies in $C([0,T],L^\infty(\Omega))$. As $a_\psi\ge1$, $e^{-\Gamma_\psi(s,t)}\le e^{-(t-s)}$ in \eqref{eq:Ndef}. So $\mathcal N(\psi)$ satisfies \eqref{eq:nbound} for $t\in[0,T]$. If $n^0,P\ge0$, then both terms of \eqref{eq:Ndef} are nonnegative, and $\mathcal N(\psi)\ge0$. Let $\psi_1,\psi_2\in \mathsf V_T$ with $|||\psi_1|||_T,|||\psi_2|||_T\le r$. For $z_1,z_2\in\cline$, $\big||z_1|^2-|z_2|^2\big|\le|z_1-z_2|(|z_1|+|z_2|)$. By Lemma~\ref{lem:lin}\pref{lem:lin}{iv} on $[0,t]$ and the Cauchy-Schwarz inequality,
\[
|\Gamma_{\psi_1}(s,t)-\Gamma_{\psi_2}(s,t)|\le\int_0^t\|\psi_1-\psi_2\|_{L^\infty}\big(\|\psi_1\|_{L^\infty}+\|\psi_2\|_{L^\infty}\big)\,\dd t'\le2\mathsf C_3^2r|||\psi_1-\psi_2|||_t.
\]
As $|e^{-x}-e^{-y}|\le|x-y|$ for $x,y\ge0$, the exponentials in \eqref{eq:Ndef} differ by at most the same bound. So, for $t\in(0,T]$,
\begin{equation}\label{eq:Nlip}
\|\mathcal N(\psi_1)-\mathcal N(\psi_2)\|_{L^\infty_t(L^\infty)}\le2\bar n_T\mathsf C_3^2r|||\psi_1-\psi_2|||_t.
\end{equation}

\emph{Local existence.} Fix $r_0,\nu\ge0$, let $\|\nabla\psi^0\|\le r_0$, $\bar n_1\le\nu$, $T\le1$, $r=2\mathsf C_2r_0+1$ and
\[
\mathsf B_r=\{\tilde\psi\in \mathsf V_T\,|\,\tilde\psi(0)=\psi^0,\ |||\tilde\psi|||_T\le r\}.
\]
This set is closed and, by \eqref{eq:maxreg} with $f=0$, nonempty.
Indeed, a limit in $\mathsf V_T$ of elements of $\mathsf B_r$ starts at $\psi^0$, as $\|\nabla\tilde\psi(0)\|\le|||\tilde\psi|||_T$, and the solution with $f=0$ has norm at most $\mathsf C_2r_0\le r$. For $\psi\in \mathsf V_T$ and real $n\in C([0,T],L^\infty(\Omega))$ let $\mathsf F(\psi,n)=g(n)\psi-i\alpha_c|\psi|^2\psi$ with $g(n)=\frac\kappa2(n-1)-i(W+\alpha_Rn)$, so \eqref{eq:psi} reads $\psi_t=A_0\psi+\mathsf F(\psi,n)$. For $\tilde\psi_\ell\in\mathsf B_r$, $\ell=1,2$, let $n_\ell=\mathcal N(\tilde\psi_\ell)$, $\mathsf F_\ell=\mathsf F(\tilde\psi_\ell,n_\ell)$ and $\tilde w=\tilde\psi_1-\tilde\psi_2$. Then
\[
\mathsf F_1-\mathsf F_2=g(n_1)\tilde w+(g(n_1)-g(n_2))\tilde\psi_2-i\alpha_c(|\tilde\psi_1|^2\tilde\psi_1-|\tilde\psi_2|^2\tilde\psi_2).
\]
On $[0,T]$,
\[
|g(n_\ell)|\le g_\nu=\tfrac\kappa2(\nu+1)+\|W\|_{L^\infty}+|\alpha_R|\nu,
\]
as ${\bar n_T\le\bar n_1\le\nu}$. Also $|g(n_1)-g(n_2)|\le(\frac\kappa2+|\alpha_R|)|n_1-n_2|$ and $\|\tilde\psi_\ell(t)\|\le\lambda_1^{-1/2}r$ by Lemma~\ref{lem:lin}\pref{lem:lin}{i}. The triangle inequality and the cubic bound with $\tilde z=0$ give
\[
\|\mathsf F_\ell(t)\|\le\lambda_1^{-1/2}g_\nu r+\alpha_c\mathsf C_4r^3.
\]
Likewise, as $\|\tilde w(t)\|\le\lambda_1^{-1/2}|||\tilde w|||_t$, $\|\mathsf F_1(t)-\mathsf F_2(t)\|$ is at most
\[
\lambda_1^{-1/2}g_\nu|||\tilde w|||_t+\big(\tfrac\kappa2+|\alpha_R|\big)\|n_1(t)-n_2(t)\|_{L^\infty}\lambda_1^{-1/2}r+2\alpha_c\mathsf C_4r^2|||\tilde w|||_t.
\]
By \eqref{eq:Nlip}, $\|n_1(t)-n_2(t)\|_{L^\infty}\le2\nu\mathsf C_3^2r|||\tilde w|||_t$. So, as $r\ge1$, with
\[
\mathsf C_5=\lambda_1^{-1/2}\big(g_\nu+(\kappa+2|\alpha_R|)\nu\mathsf C_3^2r\big)r+2\alpha_c\mathsf C_4r^3
\]
it follows that
\begin{equation}\label{eq:Fbound}
\|\mathsf F_\ell(t)\|\le\mathsf C_5,\quad\|\mathsf F_1(t)-\mathsf F_2(t)\|\le\mathsf C_5|||\tilde\psi_1-\tilde\psi_2|||_t
\end{equation}
on $[0,T]$, and $\mathsf F_\ell\in C([0,T],\Ltwo)$ by continuity of $n_\ell$, $\tilde\psi_\ell$ and the cubic map. For $\tilde\psi\in\mathsf B_r$ let $\Phi(\tilde\psi)\in Z_T$ be the solution of $\psi_t=A_0\psi+\mathsf F(\tilde\psi,\mathcal N(\tilde\psi))$, $\psi(0)=\psi^0$ of Lemma~\ref{lem:lin}\pref{lem:lin}{iii}. By \eqref{eq:maxreg},
\[
|||\Phi(\tilde\psi)|||_T\le\mathsf C_2(r_0+\mathsf C_5T^{1/2}),\qquad|||\Phi(\tilde\psi_1)-\Phi(\tilde\psi_2)|||_T\le\mathsf C_2\mathsf C_5T^{1/2}|||\tilde\psi_1-\tilde\psi_2|||_T
\]
on $\mathsf B_r$. For the second bound, $\Phi(\tilde\psi_1)-\Phi(\tilde\psi_2)$ is the solution with the initial value $0$ and the forcing $\mathsf F_1-\mathsf F_2$.
For $T=T_*(r_0,\nu)=\min\{1,(2\mathsf C_2\mathsf C_5)^{-2}\}$, $\Phi$ maps $\mathsf B_r$ into itself, since $\mathsf C_2r_0+\frac12\le r$, and is a contraction.
Indeed, $\mathsf C_5$ does not depend on $T\le1$, and $\mathsf C_2\mathsf C_5T^{1/2}\le\frac12$ for this $T$. The fixed point $\psi=\Phi(\psi)$ of $\Phi$ is a solution on $[0,T_*(r_0,\nu)]$.

\emph{Uniqueness.} For solutions $\psi$, $\check\psi$ on $[0,T]$ let $n=\mathcal N(\psi)$, $\check n=\mathcal N(\check\psi)$, $w=\psi-\check\psi$ and ${\mathsf w}(t)=|||w|||_t$, which is nondecreasing and finite by Lemma~\ref{lem:lin}\pref{lem:lin}{ii}. The proof of \eqref{eq:Fbound} applies with $r=\max\{1,|||\psi|||_T,|||\check\psi|||_T\}$ and $\nu=\bar n_T$, without using $T\le1$. It gives $\|\mathsf F(\psi,n)(s)-\mathsf F(\check\psi,\check n)(s)\|\le\mathsf C_6{\mathsf w}(s)$ for $s\in[0,T]$, with $\mathsf C_6$ depending on $T$, $\psi$ and $\check\psi$. The restriction of $w$ to $[0,t]$ lies in $Z_t$ and solves $w_t=A_0w+\mathsf F(\psi,n)-\mathsf F(\check\psi,\check n)$ there. As $w(0)=0$, \eqref{eq:maxreg} on $(0,t)$ gives
\[
{\mathsf w}(t)^2\le\mathsf C_2^2\mathsf C_6^2\int_0^t{\mathsf w}(s)^2\,\dd s\qquad\text{for }t\in[0,T].
\]
So ${\mathsf w}=0$ by Gronwall's inequality. Then $\nabla w=0$ on $[0,T]$, and $w=0$ by Lemma~\ref{lem:lin}\pref{lem:lin}{i}.

\emph{Continuation.} By uniqueness, the solutions on $[0,T]$ define one solution on $[0,T_{\max})$, where $T_{\max}>0$ is the supremum of all $T$ with a solution on $[0,T]$.
This uses that the restriction of a solution on $[0,T]$ to $[0,T']$ with $T'<T$ is a solution on $[0,T']$, as $\mathcal N(\psi)$ on $[0,T']$ depends only on $\psi$ on $[0,T']$. Suppose that $T_{\max}<\infty$ and that $\|\nabla\psi\|\le\bar r$ on $[0,T_{\max})$. By \eqref{eq:nbound},
\[
\|n(t)\|_{L^\infty}+\sum_j\|b_j\|_{L^\infty}\int_t^{t+1}|u_j|\,\dd s\le\bar\nu=\bar n_{T_{\max}+1}
\]
for $t<T_{\max}$. Let $t_0\in[0,T_{\max})$ with $t_0>T_{\max}-T_*(\bar r,\bar\nu)$. The local existence for the initial data $\psi(t_0)$, $n(t_0)$ and the input $u(t_0+\cdot)$ gives a solution on $[0,T_*(\bar r,\bar\nu)]$. It is shifted by $t_0$ and joined to $\psi$ on $[0,t_0]$. The two pieces agree at $t_0$, and each is the integral of its time derivative, so the joined function is $H^1$ in time. By \eqref{eq:Nsplit} with $s=t_0$, the reservoirs fit together as well. Indeed, shifting the integration variable $t'$ by $t_0$ turns the right side of \eqref{eq:Nsplit} into \eqref{eq:Ndef} for the shifted data at the time $t-t_0$. This gives a solution beyond $T_{\max}$, a contradiction. It remains to bound $\mathsf Y=\|\nabla\psi\|^2$ on $J_T=[0,\min\{T,T_{\max}\})$ for every $T>0$.

\emph{Bounds.} Fix $T$. By \eqref{eq:nbound}, $|n|\le\bar n_T$ a.e.\ in $\Omega\times J_T$, so $|g(n)|\le g_T=g_{\bar n_T}$. As $W$ and $n$ are real, the terms with $W$, $\alpha_c$ and $\alpha_R$ do not contribute to $\frac{\dd}{\dd t}\|\psi\|^2=2\Re\ip{\psi_t}{\psi}$. In detail, Green's formula gives $2\Re\ip{(d+ic)\Delta\psi}{\psi}=-2d\mathsf Y$, the real part of $g(n)$ is $\frac\kappa2(n-1)$, and $\ip{i\alpha_c|\psi|^2\psi}{\psi}=i\alpha_c\int_\Omega|\psi|^4\,\dd\xi$ is imaginary. So
\[
\tfrac{\dd}{\dd t}\|\psi\|^2+2d\mathsf Y=\kappa\int_\Omega(n-1)|\psi|^2\,\dd\xi\le\kappa\bar n_T\|\psi\|^2
\]
for a.e.\ $t\in J_T$. Hence $e^{-\kappa\bar n_Tt}\|\psi(t)\|^2$ is nonincreasing, and $\|\psi(t)\|^2\le\mathsf M_T=e^{\kappa\bar n_TT}\|\psi^0\|^2$ for $t\in J_T$. Integrating the display over $(0,t)$ gives
\[
2d\int_0^t\mathsf Y\,\dd s\le\|\psi^0\|^2+\kappa\bar n_T\int_0^t\|\psi\|^2\,\dd s\le(1+\kappa\bar n_TT)\mathsf M_T.
\]

The bound uses the identity of Lemma~\ref{lem:lin}\pref{lem:lin}{ii} for $\mathsf Y'$. With \eqref{eq:psi} in the form $\psi_t=A_0\psi+\mathsf F(\psi,n)$ it reads
\[
\mathsf Y'=-2d\|\Delta\psi\|^2-2\Re\ip{g(n)\psi}{\Delta\psi}+2\alpha_c\Re\big(i\ip{|\psi|^2\psi}{\Delta\psi}\big).
\]
By the Cauchy-Schwarz inequality, the term with $g(n)$ is at most $2g_T\|\psi\|\,\|\Delta\psi\|$. For a.e.\ $t$, $|\psi|^2\psi$ is in $H^1(\Omega)\cap C(\overline\Omega)$ by \cite[Proposition~9.4]{Brezis} and vanishes on $\partial\Omega$, so it lies in $\Hone$ by \cite[Theorem~9.17]{Brezis}. By Green's formula,
\[
\ip{|\psi|^2\psi}{\Delta\psi}=\int_\Omega|\psi|^2\psi\,\Delta\overline\psi\,\dd\xi=-\int_\Omega|\psi|^2|\nabla\psi|^2\,\dd\xi-\int_\Omega\psi\,(\nabla\overline\psi)^\top\nabla|\psi|^2\,\dd\xi.
\]
The first term on the right is real, so it does not contribute to $\mathsf Y'$. As $|\nabla|\psi|^2|\le2|\psi||\nabla\psi|$, the term $-i\alpha_c|\psi|^2\psi$ contributes at most
\[
4\alpha_c\int_\Omega|\psi|^2|\nabla\psi|^2\,\dd\xi\le4\alpha_c\|\psi\|_{L^\infty}^2\mathsf Y.
\]
By \cite[Lemma~13.2]{Agmon}, $\|z\|_{L^\infty}^2\le\mathsf C_A\|z\|\,\|z\|_{H^2}$ for $z\in H^2(\Omega)$. With Lemma~\ref{lem:lin}\pref{lem:lin}{i} and $\mathsf C_7=4\alpha_c\mathsf C_A\mathsf C_1$, this contribution is at most $\mathsf C_7\|\psi\|\,\mathsf Y\,\|\Delta\psi\|$. Young's inequality gives
\[
2g_T\|\psi\|\,\|\Delta\psi\|\le\tfrac d2\|\Delta\psi\|^2+\tfrac2dg_T^2\|\psi\|^2,\qquad\mathsf C_7\|\psi\|\,\mathsf Y\,\|\Delta\psi\|\le\tfrac d2\|\Delta\psi\|^2+\tfrac1{2d}\mathsf C_7^2\|\psi\|^2\mathsf Y^2.
\]
As $\|\psi\|^2\le\mathsf M_T$, this gives
\[
\mathsf Y'+d\|\Delta\psi\|^2\le\frac{2g_T^2\mathsf M_T}d+\frac{\mathsf C_7^2\mathsf M_T}{2d}\,\mathsf Y^2\qquad\text{a.e.\ on }J_T.
\]
Without the term $d\|\Delta\psi\|^2$ this is a linear differential inequality for $\mathsf Y$ with the coefficient $\mathsf C_7^2\mathsf M_T\mathsf Y/(2d)$ of $\mathsf Y$. This coefficient is nonnegative and integrable on $[0,t]$. So Gronwall's inequality gives
\[
\mathsf Y(t)\le\Big(\mathsf Y(0)+\frac{2g_T^2\mathsf M_Tt}{d}\Big)\exp\Big(\frac{\mathsf C_7^2\mathsf M_T}{2d}\int_0^t\mathsf Y\,\dd s\Big).
\]
With the bound on $\int_0^t\mathsf Y\,\dd s$ this is
\[
\mathsf Y(t)\le\Big(\|\nabla\psi^0\|^2+\frac{2g_T^2\mathsf M_TT}{d}\Big)\exp\Big(\frac{\mathsf C_7^2(1+\kappa\bar n_TT)\mathsf M_T^2}{4d^2}\Big)\qquad\text{for }t\in J_T.
\]
So $T_{\max}=\infty$. The other claims were shown in the first step and in Lemma~\ref{lem:lin}\pref{lem:lin}{ii}. This proves the proposition.
\end{proof}

\begin{framed}
\begin{lemma}\label{lem:galerkin}
Let $\omega'\in(0,1)$, let $U\subset\clCp{-\omega'}$ be closed, and let $\mathcal H\in\Lscr(\Ltwo^2)$ be such that $\mathcal S(\lambda)=\lambda I-\Dm\Delta-\mathcal H$, with domain $(\Htwo)^2$, is invertible for $\lambda\in U$. Let
\[
\mathcal S_N(\lambda)=\big(\lambda I-\Dm\Delta-\Pi_N\mathcal H\big)|_{F_N}\in\Lscr(F_N).
\]
There are $N_1\in\nline$ and $\mathsf C_{10}$ such that for $N\ge N_1$ and $\lambda\in U$, $\mathcal S_N(\lambda)$ is invertible and $\|\mathcal S_N(\lambda)^{-1}\Pi_N\|\le\mathsf C_{10}/(1+|\lambda|)$, and $\sup_{\lambda\in U}\|\mathcal S_N(\lambda)^{-1}\Pi_N-\mathcal S(\lambda)^{-1}\|\to0$ as $N\to\infty$.
\end{lemma}
\end{framed}
\begin{proof}
Fix $k_1>\omega'$ and let $R_1(\lambda)=((\lambda+k_1)I-\Dm\Delta)^{-1}$ for $\Re\lambda\ge-\omega'$. The operator $\Dm\Delta$ is normal, and its eigenvalues $-(d\pm ic)\lambda_k$ lie in a sector $\{|\arg(-\lambda)|\le\vartheta_0\}$ with $\vartheta_0<\pi/2$. So $\|R_1(\lambda)\|\le\mathsf C_{11}/(1+|\lambda|)$ for a constant $\mathsf C_{11}$. In detail, $\Dm\Delta$ and $\Pi_N$ are diagonal in one orthonormal basis of $\Ltwo^2$, so $R_1(\lambda)$ is diagonal with the entries $(\lambda+k_1+(d\pm ic)\lambda_k)^{-1}$. With $\lambda+k_1=p+iq$, the squared modulus of a denominator is
\[
(p+d\lambda_k)^2+(q\pm c\lambda_k)^2.
\]
It is at least $(k_1-\omega')^2$. It is also at least $(p^2+q^2)/4$ if $|q\pm c\lambda_k|\ge|q|/2$, and at least $p^2+d^2q^2/(4c^2)$ if $|c|\lambda_k>|q|/2$. One of these two cases always holds. As $\Dm\Delta$ commutes with $\Pi_N$, $\|(I-\Pi_N)R_1(\lambda)\|\le(d\lambda_{N+1}+k_1-\omega')^{-1}$.

Let $\mathcal K(\lambda)=I-R_1(\lambda)(\mathcal H+k_1I)$, so $\mathcal S(\lambda)=((\lambda+k_1)I-\Dm\Delta)\mathcal K(\lambda)$. If $\lambda\in U$ and $\mathcal K(\lambda)x=0$, then $x\in(\Htwo)^2$ and $\mathcal S(\lambda)x=0$, so $x=0$. As $R_1(\lambda)$ is compact, $\mathcal K(\lambda)$ is invertible on $U$ by the Fredholm alternative. Here $R_1(\lambda)$ is compact as the norm limit of $\Pi_NR_1(\lambda)$. Moreover $\|\mathcal K(\lambda)^{-1}\|\le\mathsf C_{12}$ on $U$, by a Neumann series for large $|\lambda|$ and by continuity otherwise. Indeed, the Neumann series applies for $|\lambda|\ge2\mathsf C_{11}\|\mathcal H+k_1I\|$. The rest of $U$ is compact, and there $\mathcal K(\lambda)^{-1}$ is norm continuous in $\lambda$, as $\|R_1(\lambda)-R_1(\tilde\lambda)\|\le\mathsf C_{11}^2|\lambda-\tilde\lambda|$ by the resolvent identity. Let $\mathcal K_N(\lambda)=I-\Pi_NR_1(\lambda)(\mathcal H+k_1I)$, so $\mathcal S_N(\lambda)=((\lambda+k_1)I-\Dm\Delta)\mathcal K_N(\lambda)|_{F_N}$ and $\|\mathcal K_N-\mathcal K\|\le\|\mathcal H+k_1I\|\,(d\lambda_{N+1}+k_1-\omega')^{-1}$. So for $N$ large, $\|\mathcal K_N^{-1}\|\le2\mathsf C_{12}$ on $U$. This follows from a Neumann series for
\[
\mathcal K_N=\mathcal K\big(I-\mathcal K^{-1}(\mathcal K-\mathcal K_N)\big),
\]
once $\mathsf C_{12}\|\mathcal H+k_1I\|(d\lambda_{N+1}+k_1-\omega')^{-1}\le\frac12$. As $\mathcal K_N$ is block upper triangular on $F_N\oplus F_N^\perp$ with lower right block $I$, $\mathcal S_N(\lambda)$ is invertible with $\mathcal S_N^{-1}\Pi_N=\mathcal K_N^{-1}R_1\Pi_N$. This gives the bound with $\mathsf C_{10}=2\mathsf C_{11}\mathsf C_{12}$. Finally
\[
\mathcal S_N^{-1}\Pi_N-\mathcal S^{-1}=\mathcal K_N^{-1}R_1(\Pi_N-I)+(\mathcal K_N^{-1}-\mathcal K^{-1})R_1,
\]
where $\mathcal K_N^{-1}-\mathcal K^{-1}=\mathcal K_N^{-1}(\mathcal K-\mathcal K_N)\mathcal K^{-1}$. Both terms are bounded by multiples of $(d\lambda_{N+1}+k_1-\omega')^{-1}$ that do not depend on $\lambda\in U$, so they tend to zero uniformly. This proves the lemma.
\end{proof}

\section*{Acknowledgment}
\ \ \ Claude (Anthropic) was used for language editing. The MATLAB code for the simulations in Section~\ref{sec:num} was written with the help of Claude. Claude also helped with the proofs of Theorems~\ref{thm:fd} and~\ref{thm:nl}. The author takes full responsibility for the content.

\end{document}